\documentclass[a4paper,12pt]{article}
\usepackage{jheppub,esint,psfrag,bm}
\usepackage{booktabs,array,graphicx,blkarray}
\usepackage{xcolor,tikz}
\usetikzlibrary{decorations.pathmorphing,calc}
\usepackage{longtable,pdflscape,url}
\usepackage[hypcap=false]{caption}
\usepackage[utf8]{inputenc}
\usepackage{epsfig,amssymb,amsmath,psfrag,subfigure,rotate,color,wasysym,xcolor}
\usepackage[bbgreekl]{mathbbol}

\allowdisplaybreaks

\DeclareSymbolFontAlphabet{\mathbbm}{bbold}
\DeclareSymbolFontAlphabet{\mathbb}{AMSb}%

\def\XXint#1#2#3{{\setbox0=\hbox{$#1{#2#3}{\int}$ }
\vcenter{\hbox{$#2#3$ }}\kern-.6\wd0}}

\def \sech {{\rm sech}}

\def \be  {\begin{equation}}
\def \ee  {\end{equation}}
\def \ba  {\begin{eqnarray}}
\def \ea  {\end{eqnarray}}
\def \baa {\begin{eqnarray*}}
\def \eaa {\end{eqnarray*}}

\def \lab #1 {\label{#1}}

\newcommand\re[1]{(\ref{#1})}
\def\d{\hbox{{d}\kern-.20em\hbox{l}}}

\def \matrix #1 {\left(\begin{array}{cc} #1 \end{array}\right)}

\def \e  {\mathop{\rm e}\nolimits}

\def\1{\mathbbm{1}}

\usepackage{amsthm,enumitem}
\renewcommand{\emph}[1]{\textsl{#1}}
\newtheoremstyle{slplain}{\topsep}{\topsep}{\slshape}{}{\bfseries}{.}{.5em}{}
\theoremstyle{slplain}

\theoremstyle{definition}

\theoremstyle{remark}

\numberwithin{equation}{section}
\providecommand{\e}{{\rm e}}
\newcommand{\Gc}{\Gamma_{\rm cusp}}
\newcommand{\Go}{\Gamma_{\rm oct}}
\newcommand{\Gv}{\Gamma_{\rm virt}}
\newcommand{\K}{\mathbb K}
\newcommand{\Rp}[1]{{\rm Re}\,\psi^{(#1)}}
\newcommand{\Cov}{\operatorname{Cov}}
\newcommand{\Var}{\operatorname{Var}}
\newcommand{\diag}{\operatorname{diag}}

\title{Null octagon as hole gas}

\author{A.V.~Belitsky}
\affiliation{Department of Physics, Arizona State University,  Tempe, AZ 85287-1504, USA}  

\abstract{The null limit of the simplest four-point correlator of heavy half-BPS operators in planar $\mathcal N=4$ super-Yang--Mills theory, 
the null octagon, is known exactly and is governed by the octagon anomalous dimension. The same limit is dominated by large-spin exchanges, 
i.e., by the GKP flux tube. The energy density of the GKP string is the cusp anomalous dimension, its natural scale. We resolve this dichotomy 
by developing the flux-tube picture of null correlators, based on crossing and flux-tube dynamics, to all orders in the 't~Hooft coupling. On a heavy 
bridge, the gas of GKP hole excitations is an exactly solvable Gaussian ensemble, whose two-point function is the Gram matrix of Bessel functions 
with respect to the Bose--Einstein measure. The octagon is described by two such flux tubes, in the $s$ and $t$ channels, coupled through the 
flux-tube kernel. The variances of the symmetric and antisymmetric energy modes are given exactly by linear combinations of the octagon and 
the cusp. They generate the double logarithm of the null octagon at any coupling; the Gaussian normalization produces the determinant structure 
of its constant term. The single logarithms are reduced to a non-perturbative gauge-fixing principle for the flux-tube crossing bootstrap. This yields four-loop 
predictions for other heavy correlators.}

\begin{document}

\maketitle
\flushbottom
\renewcommand{\floatpagefraction}{0.8}
\setcounter{footnote} 0

\section{Introduction}
\label{sec:intro}

Four-point correlation functions of heavy half-BPS operators in planar $\mathcal N=4$ super-Yang--Mills theory have become a laboratory 
for non-perturbative methods. Through hexagonalization \cite{Basso:2015zoa,Fleury:2016ykk,Eden:2016xvg}, a 
correlator is cut into hexagon form factors glued along the \emph{bridges} of propagators connecting the operators. The gluing is a sum over 
magnons crossing propagator bridges. When all bridges are long, the simplest such correlator factorizes into two copies of a single building 
block, the \emph{octagon} \cite{Coronado:2018ypq,Coronado:2018cxj}.  In this description, the octagon is obtained by gluing two hexagons 
along a mirror cut: one starts from the BMN vacuum and sums over mirror magnons crossing the bridge between the two hexagons, which for 
the simplest correlator is the diagonal bridge of zero length. The octagon has been resummed to all orders in the 't~Hooft coupling 
as a Fredholm determinant of a Bessel kernel \cite{Kostov:2019auq,Belitsky:2019fan,Belitsky:2020oct}, and its asymptotic regimes were 
analyzed with the strong Szeg\H{o} limit theorem and the Deift--Zhou steepest descent \cite{Belitsky:2020szego,Belitsky:2020qzm}.

In a double light-cone (null) limit, the octagon simplifies dramatically, and its functional form is known exactly in both the 't~Hooft coupling 
\begin{align}
g^2=\frac{g_{\rm YM}^2N_c}{(4\pi)^2}
\end{align}
and the cross ratios \cite{Coronado:2018ypq,Belitsky:2019fan}:
\begin{equation}
\log\mathbb O=-\frac1{16}\Go\,\log^2(z/\bar z)+\frac{g^2}4\log^2(z\bar z)-\frac18\log \frac{\sinh(4\pi g)}{4\pi g}+\dots,
\label{eq:octnull}
\end{equation}
with $z\to0$, $\bar z\to\infty$. The double-logarithmic exponent is governed by the \emph{octagon anomalous dimension}
\begin{equation}
\label{eq:GammaOct}
\Go(g)=\frac2{\pi^2}\log\cosh(2\pi g)=4g^2-\frac{8\pi^2}3g^4+\frac{128\pi^4}{45}g^6-\frac{1088\pi^6}{315}g^8+\dots,
\end{equation}
one of the few observables of the theory known in closed form at any coupling. The same function has since surfaced well beyond 
the octagon: it governs the infrared logarithms of off-shell, i.e., Coulomb-branch, form factors and amplitudes
\cite{Caron-Huot:2021usw,Bork:2022vat,Belitsky:2022itf,Belitsky:2023ssv,Belitsky:2024agy,Belitsky:2024dcf,Belitsky:2025bgb,Alday:2026cpk,Belitsky:2026five,Calisto:2026def}. This is a manifestation of the 
duality between heavy correlators and Coulomb-branch amplitudes, which follows from the ten-dimensional symmetry of the correlators 
\cite{Caron-Huot:2021usw,Bargheer:2025tcw}. It was recently demonstrated for the five-leg W-boson amplitude and the near-null decagon 
\cite{Belitsky:2025bgb}. For null polygons, it is the $\alpha=0$ member of the tilted cusp anomalous dimensions $\Gamma_\alpha$ of 
\cite{Basso:2020xts}, with $\Gc=\Gamma_{\pi/4}$, and these tilts have been conjectured to govern the null limit of all large-charge polygon 
correlators \cite{Basso:2026null}.

The null limit has a second, complementary and physically very different interpretation. The double light-cone limit of a four-point function is 
dominated by the exchange of operators with large spin $S$ in both OPE channels. Large-spin operators can be viewed as a flux tube: a 
long Gubser--Klebanov--Polyakov (GKP) string  \cite{Gubser:2002tv} stretched between two fast-moving light-like Wilson lines, whose 
excitations above the GKP vacuum are the so-called \emph{holes}. For twist-$K$ operators, their anomalous dimensions in the vicinity of 
the bottom of the band of eigenvalues take the form \cite{Braun:1999te,Belitsky:1999ru}
\begin{equation}
\gamma_{K,I}(S)=2\Gc\log(S \e^{\gamma_{\rm E}})+\Gv+\Gamma_{K-2,I},
\label{eq:twistKad}
\end{equation}
up to terms suppressed at large spin, with $I$ enumerating the states in the band. The cusp anomalous dimension defines the energy density of the
GKP string of length $2\log(S \e^{\gamma_{\rm E}})$,
\begin{equation}
\Gc=4g^2-\frac{4\pi^2}3g^4+\frac{44\pi^4}{45}g^6 - \left(\frac{292\pi^6}{315}+32\zeta_3^2 \right)g^8+\dots
\, .
\end{equation}
The twist-dependent term $\Gamma_{K-2,I}$ in \re{eq:twistKad} is a sum of energies of $K-2$ holes, and $I$ is traded for their rapidities $u$. 
In \cite{Belitsky:2019fan}, it was hinted that the null octagon can be viewed from this GKP perspective since the octagon anomalous dimension 
was shown to obey a flux-tube equation. This raises a puzzle. In the GKP picture, the coefficient of the double logarithm is controlled by the 
\emph{cusp} anomalous dimension $\Gc$, the energy density of the GKP vacuum, which knows about odd zeta values ($\zeta_3^2$ first 
appears at four loops). The octagon, however, is governed by $\Go$, a different function with no odd zeta values at all. How can a description 
built on the GKP vacuum produce $\Go$ rather than $\Gc$?

In Ref.~\cite{Belitsky:2026flux}, we introduced a framework, based on crossing and flux-tube dynamics, for four-point correlators of half-BPS 
operators in the null limit. In the planar limit, the null frame of the correlator sources a stable gauge-field flux, and the sums over towers of 
high-twist, large-spin operators, degenerate at the level of bare dimensions, become averages over the GKP vacuum. The new ingredients 
introduced in the formalism are the measures and form factors governing the creation and absorption of flux-tube excitations by the operator 
sources: a one-hole measure $\mu(u)$ and a two-hole form factor $F(u_1,u_2)$, computed perturbatively and constrained by crossing up to 
a residual gauge freedom. In that description the coefficient of the double logarithm is $\Gc$ plus an infinite tower of corrections from cumulants 
of the hole energies. The analysis of \cite{Belitsky:2026flux} was restricted to correlators with at least one dimension-two operator, so that a single 
R-symmetry representation propagates in each OPE channel. The octagon lies beyond this limitation: both of its channels carry heavy exchanges. 
It requires the tower of cumulants to \emph{resum} into $\Go$. In the present paper we develop the flux-tube picture to all orders in the 't~Hooft 
coupling and show how this resummation actually happens.

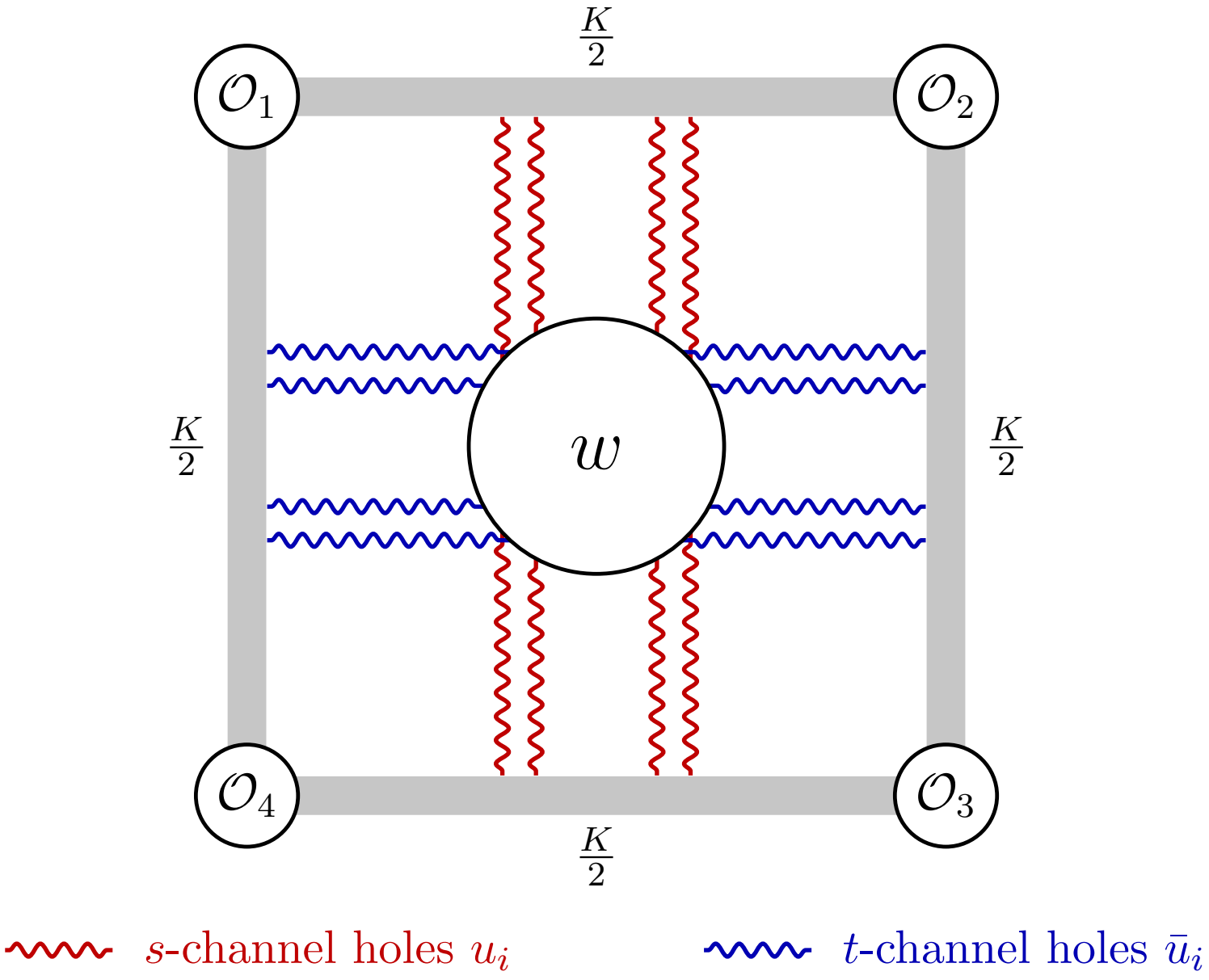
\begin{figure}[t]
\centering
\begin{tikzpicture}[scale=1.1,
  sline/.style={red!75!black,line width=1.0pt,decorate,decoration={snake,amplitude=1.5pt,segment length=5.5pt,post length=1pt,pre length=1pt}},
  tline/.style={blue!70!black,line width=1.0pt,decorate,decoration={snake,amplitude=1.5pt,segment length=5.5pt,post length=1pt,pre length=1pt}}]
\def\R{0.95}
\coordinate (O1) at (-2.6, 2.6);
\coordinate (O2) at ( 2.6, 2.6);
\coordinate (O3) at ( 2.6,-2.6);
\coordinate (O4) at (-2.6,-2.6);
\draw[gray!45,line width=9pt,line cap=round] (O1) -- (O2) -- (O3) -- (O4) -- cycle;
\foreach \x in {-0.7,-0.45,0.45,0.7}{
  \pgfmathsetmacro{\yb}{sqrt(\R*\R-\x*\x)}
  \draw[sline] (\x, 2.45) -- (\x,\yb);
  \draw[sline] (\x,-2.45) -- (\x,-\yb);}
\foreach \y in {-0.7,-0.45,0.45,0.7}{
  \pgfmathsetmacro{\xb}{sqrt(\R*\R-\y*\y)}
  \draw[tline] (-2.45,\y) -- (-\xb,\y);
  \draw[tline] ( 2.45,\y) -- ( \xb,\y);}
\draw[line width=0.9pt,fill=white] (0,0) circle (\R);
\node at (0,-0.05) {\Large $w$};
\foreach \p/\l in {O1/1,O2/2,O3/3,O4/4}{
  \draw[line width=0.9pt,fill=white] (\p) circle (0.38);
  \node at (\p) {$\mathcal O_{\l}$};}
\node at (0,3.05) {\small $\tfrac K2$};
\node at (0,-3.05) {\small $\tfrac K2$};
\node at (-3.05,0) {\small $\tfrac K2$};
\node at (3.05,0) {\small $\tfrac K2$};
\draw[sline] (-4.4,-3.75) -- (-3.6,-3.75); \node[anchor=west,red!75!black] at (-3.5,-3.75) {\small $s$-channel holes $u_i$};
\draw[tline] (0.8,-3.75) -- (1.6,-3.75); \node[anchor=west,blue!70!black] at (1.7,-3.75) {\small $t$-channel holes $\bar u_i$};
\end{tikzpicture}
\caption{The null octagon as two interacting flux tubes. Four heavy operators (cyclically ordered) are connected by four bridges of 
length $\frac K2$ (grey strips), forming the null frame. In the double light-cone limit, each OPE channel is a flux tube carrying a gas 
of GKP holes. The $s$-channel holes $u_i$ (red) are created in the OPE of $\mathcal O_1$ and $\mathcal O_2$ at the top and 
absorbed by $\mathcal O_3$ and $\mathcal O_4$ at the bottom. They are excitations of the flux tube sourced by the two bridges 
crossed by the $s$-channel cut, $\mathcal O_4\mathcal O_1$ and $\mathcal O_2\mathcal O_3$, which also set their number; the 
two bunches of red lines are the holes of these two bridges. The $t$-channel holes $\bar u_i$ (blue) propagate from left to right and
belong to the bridges $\mathcal O_1\mathcal O_2$ and $\mathcal O_3\mathcal O_4$. The blob $w$ couples the two channels. 
As $K\to\infty$, each bridge carries infinitely many holes. Each wiggly line stands for an excitation of the flux tube, cf.\ Fig.~\ref{fig:fluxtube}.}
\label{fig:octagon}
\end{figure}

The picture that emerges is summarized in Fig.~\ref{fig:octagon}. The octagon enters through a polarized component of the four-point 
function of heavy half-BPS operators. 
{\sl At leading power in the null limit} this component reduces to a single \emph{null frame} of the general correlator: a square of four 
bridges of length $\frac K2$. Each OPE channel is crossed by two opposite bridges, which set the twist of the exchanged operators and 
hence the number of holes on the corresponding flux tube. Within the null frame all R-symmetry representations of a heavy exchange 
are accompanied by the \emph{same} function of conformal cross ratios, so each channel is described by a single, representation-blind 
flux tube. In the null limit, this lifts the restriction of \cite{Belitsky:2026flux} to a single R-symmetry representation per channel.

Each OPE channel is a GKP flux tube sourced by \emph{two} heavy bridges. In the null 
limit, a bridge of $\ell$ propagators is a bunch of fast scalars moving along a light-like edge: roughly speaking, one of them frames 
the Wilson line, the other $\ell-1$ appear on the flux tube as holes, and the bridge as a whole recoils against the flux it sources. In the 
correlators studied in \cite{Belitsky:2026flux}, one of the two bridges of a channel always has a single propagator. It is a bare Wilson line 
without holes, and all holes sit on the other bridge. The measure and form factors determined there describe the holes of one such bridge. 
In the octagon, both bridges of a channel are heavy, of length $\frac K2$. Since the OPE only sees the total twist $K$ of the channel, it is 
tempting to lump the two bridges into one of length $K$ and apply the description of \cite{Belitsky:2026flux} to the combined flux of $K-2$ 
holes. This is, however, wrong, and visibly so already at two loops. Each bridge must be described separately, with its own holes and its 
own recoil, and the two bridges of a channel fluctuate independently. The channel then fluctuates twice as much as a single bridge, and 
this doubling is what the octagon demands (see Sect.~\ref{sec:budget}).

Each flux tube carries the gases of GKP holes of its two bridges, red ($s$ channel) and blue ($t$ channel) in 
Fig.~\ref{fig:octagon}. For heavy operators the number of holes is large, and the gas reaches a \emph{plateau} on which its fluctuations 
become Gaussian. This is a direct consequence of integrability. The Born-level measure and two-particle form factor coincide with the 
separation-of-variables measure of the closed SL(2) spin magnet \cite{Derkachov:2001yn}, which is given by the modulus squared of 
the corresponding quantities for open SL(2) spin chains \cite{Belitsky:2011nn,Belitsky:2014rba}. They turn the gas into an exactly 
solvable biorthogonal ensemble whose recurrence is a Toeplitz matrix, so that the strong Szeg\H{o} limit theorem, used for the octagon 
in a different guise in \cite{Belitsky:2020szego}, applies. Its two-point function is the flux-tube Gram matrix
\begin{align}
\mathbb I_{ij}=\int_0^\infty \frac{dt}t\frac{\mathsf J_i(2gt)\mathsf J_j(2gt)}{\e^t-1}
\, , 
\label{eq:Imatrix}
\end{align}
from which the flux-tube kernel is built. \emph{The flux-tube Gram matrix is the two-point function of the GKP hole gas.}

Loop corrections to the measure and form factor tilt the gas by a Gaussian in the even Bessel charges of the holes, again built from the 
flux-tube kernel, at the special \emph{octagon tilt}. Of the entire perturbative dressing for finite twist the octagon sees remarkably little: for 
instance, at two loops, a single number in a functional ansatz.

The two flux tubes are not independent. The integrals over the spins of the exchanged operators produce 
a Sudakov factor that correlates the recoil-dressed hole energies $Q$ and $\bar Q$ of the two channels, through a term $-Q\bar Q/(2\Gc)$ in 
the exponent. Since both $Q$ and $\bar Q$ are of order $g^2$, this coupling is itself of order $g^2$ and vanishes in the free theory, as it 
should. The remaining interaction, the blob $w$ in Fig.~\ref{fig:octagon}, couples the hole charges of the two channels through the flux-tube 
kernel itself. It carries an imprint of the mirror S-matrix of flux-tube excitations: up to a cross-channel copy of the hole tilt, it is the square root 
of the loop part of that S-matrix. The Sudakov coupling and $w$ together reweight, or \emph{tilt}, the ensemble of the two channels by a factor 
$\e^{T_0}$, and in the tilted ensemble the coupled system is a two-channel Gaussian. Its symmetric and antisymmetric energy modes 
$Q_\pm=(Q\pm\bar Q)/\sqrt2$ have variances
\begin{align*}
\tfrac12 \Var_{T_0}(Q_+)= \Gc-\Go 
\, ,\qquad
\tfrac12 \Var_{T_0}(Q_-)= 4g^2 - \Gc
\, ,
\end{align*}
exactly, at any coupling, where the label $T_0$ indicates that the variances are computed in the tilted ensemble. These two identities 
\emph{form} the octagon's double logarithm. The odd zeta values of $\Gc$, which come from 
the odd--even mixing of the flux-tube kernel, cancel between the modes, leaving the block-diagonal kernel of the octagon. The normalization 
of the same Gaussian produces the flux-tube determinants out of which the octagon's constant term is built; three-loop data show, however, 
that the full constant also receives non-additive contributions that our construction does not yet model. Through three loops, the octagon is 
even consistent with two independent, ``Reggeized'' flux tubes communicating only through the Sudakov coupling; the genuine dynamical 
interaction between the channels becomes indispensable at four loops, where it removes the first odd zeta value of $\Gc$. The same construction also turns the vanishing of the octagon's single logarithms into a {\sl gauge-fixing principle} of the crossing bootstrap of Ref.~\cite{Belitsky:2026flux}.

Our consideration demonstrates that the emerging GKP picture for the null octagon is indeed correct: each channel is a flux tube whose vacuum 
energy is governed by $\Gc$. But the octagon is not one flux tube; it is \emph{two coupled flux tubes}, each sourced by two independent heavy 
bridges. The fluctuations of their hole gases, correlated through $w$, convert $\Gc$ into $\Go$. A description in which the two bridges of a channel 
are lumped into one would see only half of these fluctuations and could not produce $\Go$.

The subsequent presentation is organized as follows.
Section~\ref{sec:polarized} defines the correlator and demonstrates the reduction to the null frame and the collapse of R-symmetry 
representations; both are properties of the null limit, valid for any $K$. We then take $K\to\infty$ and end with the exact data of the 
null octagon. Section~\ref{sec:setup} sets up the flux-tube description and expresses the null-limit coefficients as cumulants of the 
channel energies. Section~\ref{sec:born} solves the Born hole gas. Section~\ref{sec:dressing} constructs the perturbative dressing. 
Section~\ref{sec:twochannel} formulates the two-channel problem. Section~\ref{sec:exact} solves it exactly, discusses the constant 
term in light of three-loop data, relates the cross-channel weight to the mirror S-matrix of flux-tube excitations, and asks whether the 
octagon can be Reggeized. Section~\ref{sec:single} addresses the single logarithms. Section~\ref{sec:discussion} summarizes and 
lists open questions. The appendices contain conventions, details of the channel collapse, proofs, the numerical confirmation of the exact solution, the analysis of the polygamma sector, perturbative checks and data, and a description of the numerical methods and verification scripts.

\section{Null limit for heavy correlators}
\label{sec:polarized}

The null octagon is not itself a correlation function. It arises from a specific component of the four-point function of heavy half-BPS 
operators, in a specific limit. In this section we identify that component, explain why the octagon is hard to isolate in generic kinematics 
but easy to extract in the null limit, and show that in this limit all R-symmetry representations of a heavy exchange are accompanied by 
the same function. The latter property is what allows us to describe each OPE channel by a single flux tube in the rest of the paper. We 
use cyclic ordering of the space-time points throughout, and the conventions of Ref.\ \cite{Chicherin:2015edu}.

\subsection{Four-point correlators of half-BPS operators}

Let us consider half-BPS operators $\mathcal O_K(x,Y)={\rm tr}\big(Y\cdot\mit\Phi(x)\big)^K$, where $\mit\Phi$ are the six real scalars and $Y$ is 
a null SO(6) polarization vector, $Y\cdot Y=0$. Their four-point function
\begin{equation}
G_{K_1K_2K_3K_4}(x_i,Y_i)
=
\big\langle\mathcal O_{K_1}(x_1,Y_1)\,\mathcal O_{K_2}(x_2,Y_2)\,\mathcal O_{K_3}(x_3,Y_3)\,\mathcal O_{K_4}(x_4,Y_4)\big\rangle
\label{eq:GKdef}
\end{equation}
depends on the propagator structures $d_{ij}=Y^2_{ij}/x_{ij}^2$, with $Y^2_{ij}\equiv Y_i\cdot Y_j$. At tree level it is a sum over graphs with $\ell_{ij}$ 
propagators between points $i$ and $j$, $\sum_{j\ne i}\ell_{ij}=K_i$; a set of $\ell_{ij}$ propagators between two operators is called a \emph{bridge}. 
Beyond tree level, superconformal symmetry fixes the loop corrections to the form dictated by the partial non-renormalization theorem \cite{Eden:2000bk,Heslop:2002hp,Nirschl:2004pa}. In the notation of \cite{Chicherin:2015edu}, it reads
\begin{equation}
G^{\rm loop}_{KKKK}\propto\mathcal S(u,v;\sigma,\tau)\;\mathcal H(u,v;\sigma,\tau),
\label{eq:SH}
\end{equation}
with the space-time and R-symmetry cross ratios\footnote{These are the definitions of \cite[(2.8), (4.3)]{Chicherin:2015edu}, applied with our 
cyclic labels, so that the diagonals of the null frame are $13$ and $24$. Some of the octagon literature 
\cite{Coronado:2018ypq,Coronado:2018cxj,Belitsky:2019fan} labels the frame as $1$-$2$-$4$-$3$, i.e., with points $3$ and $4$ interchanged. 
In that labeling $z\bar z=x_{12}^2x_{34}^2/(x_{13}^2x_{24}^2)$ and $(1-z)(1-\bar z)=x_{23}^2x_{41}^2/(x_{13}^2x_{24}^2)$; translated to 
our labels, $z\bar z=u/v$ and $(1-z)(1-\bar z)=1/v$. All sextuples $\{b_{ij}\}$ below refer to our cyclic labels: the absence of diagonal 
propagators is $b_{13}=b_{24}=0$, and the relations $b_{14}=b_{23}$, $b_{24}=b_{13}$, $b_{12}=b_{34}$ of \cite[(4.30)]{Chicherin:2015edu} 
hold for $G_{KKKK}$.} being
\begin{equation}
u=\frac{x_{12}^2x_{34}^2}{x_{13}^2x_{24}^2},\qquad v=\frac{x_{14}^2x_{23}^2}{x_{13}^2x_{24}^2},\qquad
\sigma=\frac{Y^2_{13}Y^2_{24}}{Y^2_{12}Y^2_{34}},\qquad \tau=\frac{Y^2_{14}Y^2_{23}}{Y^2_{12}Y^2_{34}},
\label{eq:crossratios}
\end{equation}
and a universal polynomial prefactor $\mathcal S$ (a common factor $(d_{12}d_{34})^K$ is suppressed in \eqref{eq:SH}). The dynamical 
function $\mathcal H$ is a polynomial in $\sigma$ and $\tau$. Its coefficients are expanded in functions $F_{\{b_{ij}\}}(u,v)$ labelled by sextuples 
of \emph{reduced} bridge lengths $\{b_{12},b_{13},b_{14},b_{23},b_{24},b_{34}\}$ \cite[(4.33)]{Chicherin:2015edu}. Each $F_{\{b_{ij}\}}$ is a 
combination of conformal integrals, known explicitly through three loops.

\subsection{Polarized correlator}

The octagon is extracted from $G_{KKKK}$ ($K$ even) by a choice of $Y$-polarizations that suppresses the diagonal propagators. Take
\begin{gather}
Y_1=\tfrac1{\sqrt2}(1,i,0,0,\beta_1,i\beta_1),\qquad Y_2=\tfrac1{\sqrt2}(0,0,0,0,1,-i),\nonumber\\
Y_3=\tfrac1{\sqrt2}(1,i,0,0,\beta_3,i\beta_3),\qquad Y_4=\tfrac1{\sqrt2}(1,-i,0,0,0,0),
\label{eq:polarizations}
\end{gather}
for which
\begin{equation}
Y^2_{12}=\beta_1,\qquad Y^2_{23}=\beta_3,\qquad Y^2_{34}=Y^2_{14}=1,\qquad Y^2_{13}=Y^2_{24}=0 .
\end{equation}
The {\sl simplest} correlator is the coefficient \cite{Coronado:2018ypq,Coronado:2018cxj}
\begin{equation}
\mathbb S_K(x_i)\equiv\big[\beta_1^{K/2}\beta_3^{K/2}\big]\,G_{KKKK}(x_i,Y_i).
\label{eq:SKdef}
\end{equation}
Explicitly, in terms of the scalar fields, \eqref{eq:SKdef} is the correlator of $\mathcal O_1=\mathcal O_3={\rm Tr}(Z^{K/2}\bar X^{K/2})
+\dots$ (fully symmetrized), $\mathcal O_2={\rm Tr}\,X^K$ and $\mathcal O_4={\rm Tr}\,\bar Z^K$.

Since $d_{13}=d_{24}=0$, no propagator connects the diagonal points, and the extraction \eqref{eq:SKdef} 
forces exactly $\frac K2$ propagators on each of the four edges $12$, $23$, $34$, $41$. The R-symmetry cross ratios take the values
\begin{equation}
\sigma=0,\qquad\tau=\frac{\beta_3}{\beta_1},
\end{equation}
and since the prefactor $(d_{12}d_{34})^K\propto\beta_1^K$, the extraction \eqref{eq:SKdef} is the same as taking the coefficient of $\tau^{K/2}$.

\subsection{Polarized correlator in generic kinematics}

Let us now evaluate the polarized correlator for generic values of the space-time cross ratios. Since the polarizations set $\sigma=0$, we only 
need the prefactor and the dynamical function of \cite{Chicherin:2015edu} at this value. They become
\begin{equation}
\mathcal S(u,v;0,\tau)=v+\tau^2u+\tau(1-u-v),\qquad
\mathcal H(u,v;0,\tau)=\frac uv\sum_{n=1}^{K-1}\tau^{n-1}\Big(\frac uv\Big)^{n-1}F_n(u,v),
\label{eq:SHsigma0}
\end{equation}
where
\begin{equation}
F_n\equiv F_{\{K-1-n,\,0,\,n-1,\,n-1,\,0,\,K-1-n\}}
\end{equation}
is the square with reduced bridges $b_{12}=b_{34}=K-1-n$, $b_{14}=b_{23}=n-1$ and no diagonal propagators. The frame is $F_{K/2}$, 
all four reduced bridges being $\frac K2-1$. Taking the coefficient of $\tau^{K/2}$ gives
\begin{equation}
\mathbb S_K^{\rm loop}\ \propto\ u^{\frac K2}v^{-\frac K2}\Big[(1-u-v)\,F_{\frac K2}+u\,F_{\frac K2+1}+v\,F_{\frac K2-1}\Big]
\, .
\label{eq:simplestproj}
\end{equation}
The three terms come from the three terms of $\mathcal S$. Besides the null frame $F_{K/2}$, two staggered squares contribute: $F_{K/2+1}$ 
(reduced bridges $\frac K2-2$ on $12$, $34$ and $\frac K2$ on $14$, $23$) and $F_{K/2-1}$ (the reverse).

For generic $u$, $v$, all three squares in \eqref{eq:simplestproj} contribute at the same order, and the frame cannot be separated from its 
staggered neighbors. Only when all reduced bridges are long do the three squares become equal, and then only order by order. The integrands 
depend on a reduced bridge length only through whether it exceeds a loop-dependent threshold: $0$ or $\ge1$ at two loops, $0$, $1$ or $\ge2$ 
at three loops \cite{Chicherin:2015edu}. For $K\ge8$, the three squares therefore coincide through three loops and \eqref{eq:simplestproj} 
collapses to the frame. Coronado's identification of the frame with the square of the octagon \cite{Coronado:2018ypq,Coronado:2018cxj} relies 
on this property, which has to be established anew at each loop order.

\subsection{Null kinematics}

The null limit removes this difficulty to all orders, at leading power. In the double light-cone limit $x_{12}^2,x_{23}^2,x_{34}^2,x_{41}^2\to0$, 
the tree-level graph is a square with four bridges of length $\frac K2$, which we call the \emph{null frame} (Fig.~\ref{fig:octagon}). Each function $F_{\{b_{ij}\}}$ is log-type as $u,v\to0$. Through three loops, each is $x_{13}^2x_{24}^2$ times a combination of a few 
elementary conformal integrals \cite{Chicherin:2015edu}: ladders, whose null limits are polynomials in $\log u$, $\log v$ \cite{Usyukina:1993ch}, 
and finite combinations of non-ladder integrals \cite{Drummond:2013nda}. The latter behave in the same fashion in this corner as the ladders do. 
We assume that the same pattern holds at all loops. Hence
\begin{equation}
F_{\{b_{ij}\}}(u,v)\ \xrightarrow{\;u,v\to0\;}\ \text{polynomial in }\log u,\ \log v .
\label{eq:logtype}
\end{equation}
The staggered squares in \eqref{eq:simplestproj} are then suppressed by one power of $u$ or $v$ relative to the frame, \emph{for every $K$}:
\begin{equation}
\mathbb S_K^{\rm loop}\ \propto\ u^{\frac K2}v^{-\frac K2}\,F_{\frac K2}(u,v)\,\big[1+O(u,v)\big]
\, .
\label{eq:framereduction}
\end{equation}
This is why the null limit of the octagon can be extracted from the general correlator without the long-bridge argument: at leading power in 
the null limit, power counting alone selects the null frame.

\subsection{Collapse of R-symmetry representations}

Each OPE channel of the null frame contains several R-symmetry representations. We expand $\mathcal H$ in the SU(4) harmonics 
${\mathcal Y}_{nm}(\sigma,\tau)$ of \cite{Chicherin:2015edu},
\begin{equation}
\mathcal H=\sum_{0\le m\le n}A_{nm}(u,v)\,{\mathcal Y}_{nm}(\sigma,\tau),
\end{equation}
where the channel $(n,m)$ is a long multiplet in the representation $[n-m,2m,n-m]$ with leading twist $2+2n$ in the $s$ channel ($x_{12}^2\to0$). 
The null frame has twist $K$, i.e., $n_0=\frac K2-1$. We define the group-theory numbers $w_{nm}$ by the harmonic expansion of the monomial 
$\tau^n$ at $\sigma=0$:
\begin{equation}
\tau^n=\sum_{m=0}^nw_{nm}\,{\mathcal Y}_{nm}(0,\tau)+\sum_{n'<n}\sum_{m'}(\dots)\,{\mathcal Y}_{n'm'}(0,\tau).
\label{eq:wnmdef}
\end{equation}
They have alternating signs, as the following table demonstrates:
\begin{center}
\begin{tabular}{c|c|l}
\toprule
$n$ & correlator & $w_{n0},\dots,w_{nn}$\\
\midrule
1 & $(3333)$ & $-\frac16,\ \frac16$\\[2pt]
2 & $(4444)$ & $\frac1{30},\ -\frac1{20},\ \frac1{60}$\\[2pt]
3 & $(5555)$ & $-\frac1{140},\ \frac9{700},\ -\frac1{140},\ \frac1{700}$\\
\bottomrule
\end{tabular}
\end{center}
The $n=1,2$ rows reproduce the $\tau$-coefficients of \cite{Chicherin:2015edu}. At the leading power $u^{n_0+1}$, the channel $(n_0,m)$ 
receives the frame with weight $w_{n_0 m}$, plus squares $\widetilde F_j$ with $j$ units of diagonal R-symmetry propagators 
($b_{13}=b_{24}=j$), weighted by $v^j$. The latter are log-type and hence suppressed (App.~\ref{app:collapse} gives the exact $K=6$ 
decomposition and the three-loop check). Hence
\begin{equation}
A_{n_0m}=w_{n_0m}\,u^{n_0+1}v^{-n_0-1}\,F_{\frac K2}\,\big[1+O(v)\big],\qquad m=0,\dots,n_0 .
\label{eq:collapse}
\end{equation}
Thus, \emph{every R-symmetry representation of the heavy exchange is accompanied by the same function at leading power}, weighted by a 
pure group-theory number. The same holds in the $t$ channel ($x_{14}^2\to0$) by the symmetry of the null frame.

Equation \eqref{eq:collapse} is the channel-by-channel version of \eqref{eq:framereduction}. The extraction \eqref{eq:SKdef} picks a particular 
linear combination of the channel functions, $\mathbb S_K\propto\sum_mc_m A_{n_0m}$, with coefficients $c_m$ fixed by the polarizations 
\eqref{eq:polarizations}. By \eqref{eq:collapse} this equals $\big(\sum_mc_mw_{n_0m}\big)F_{K/2}$ at leading power, and since $\mathcal S$ 
and $\mathcal H$ at $\sigma=0$ reproduce \eqref{eq:framereduction}, $\sum_mc_mw_{n_0m}=1$. The polarized correlator thus probes all 
representations at once, each carrying the same frame function.

\subsection{The null limit of heavy correlators and the octagon}
\label{sect:FluxTubeEqCuspOct}

We now combine all previous results of this section and take the limit $K\to\infty$ that defines the octagon. We then collect the exact data of the 
null octagon that the flux-tube description must reproduce, and draw the implications for that description.

For the octagon, $K\to\infty$ is taken first. At fixed loop order, only finitely many staggered or diagonal competitors survive, each suppressed 
by a power of $u$ or $v$, so the leading-power statements \eqref{eq:framereduction}--\eqref{eq:collapse} are stable as $K\to\infty$. In this limit, 
the frame becomes the square of the octagon \cite{Coronado:2018ypq,Coronado:2018cxj},
\begin{equation}
F_{\frac K2}\ \xrightarrow{\;K\to\infty\;}\ \mathbb O^2 .
\end{equation}
\emph{At leading power in the null limit, the polarized correlator is the null frame of $G_{KKKK}$, all R-symmetry representations of each heavy 
exchange are accompanied by the same function, and as $K\to\infty$ this function is the square of the null octagon} \eqref{eq:octnull}.

Introducing $G=1+2F$, the correlator is normalized to unity at Born level; we write for its null limit following \cite{Belitsky:2026flux},
\begin{equation}
\log G(u,v)\simeq\sum_{i+j>0}c_{ij}(g)\,L_u^iL_v^j+c_{00} \, .
\label{eq:cij}
\end{equation}
Here $L_u=\log u$ and $L_v=\log v$. The coefficient $c_{11}$ is the double logarithm; $c_{20}$ and $c_{02}$ multiply $L_u^2$ and $L_v^2$; $c_{10}$, $c_{01}$ are the single logarithms.

As $K\to\infty$, the correlator factorizes into two octagons, $G\to\mathbb O^2$ \cite{Coronado:2018ypq,Coronado:2018cxj,Belitsky:2019fan}. 
The null-limit coefficients of the frame are therefore those of $\log G=2\log\mathbb O$. With $L_u=\log(-z)$, $L_v=\log(-1/\bar z)$, 
Eq.~\eqref{eq:octnull} gives exactly
\begin{align}
\label{eq:targets}
c_{11}^{\rm oct}
&
=-g^2-\tfrac14\Go
\, , \\
c_{20}^{\rm oct}
=
c_{02}^{\rm oct}
&
=\tfrac12g^2-\tfrac18\Go 
\, , \nonumber\\ 
c_{10}^{\rm oct}=c_{01}^{\rm oct}
&=0
\, , \nonumber\\
\quad c_{i+j\ge3}^{\rm oct}
&
=
0
\, . \nonumber
\end{align}
The last two statements follow because \eqref{eq:octnull} is exactly quadratic in the logarithms. Explicitly,
\begin{equation}
c_{11}^{\rm oct}
=
-2g^2+\tfrac{2\pi^2}3g^4-\tfrac{32\pi^4}{45}g^6+\tfrac{272\pi^6}{315}g^8-\tfrac{15872\pi^8}{14175}g^{10}+\tfrac{707584\pi^{10}}{467775}g^{12}-\dots,
\end{equation}
which contains no odd zeta values. Since $\Gc$ does contain them, starting with $\zeta_3^2$ at four loops, the flux-tube description 
must cancel them. These are the octagon targets we must reproduce starting from the GKP picture.

The flux-tube matrix $\mathbb I_{ij}$ of Eq.~\eqref{eq:Imatrix} is the Gram matrix of the Bessel functions 
$\mathsf J_j(2gt)$ with respect to the Bose--Einstein measure $dt/(t(\e^t-1))$, and it will reappear as the two-point function of the hole gas 
(see Sect.~\ref{sec:born}). The \emph{flux-tube kernel} \cite{Beisert:2006ez,Basso:2010in} is also defined in its terms as
\begin{equation}
\K_{ij}=2j\,(-1)^{j(i+1)}\,\mathbb I_{ij}.
\label{eq:BESkernel}
\end{equation}
The cusp anomalous dimension is then given by the first row of its resolvent,
\begin{equation}
\Gc=4g^2\,R_1,\qquad R_j\equiv\big[(1+\K)^{-1}\big]_{1j}.
\label{eq:Rrow}
\end{equation}
We split the indices into odd and even ones and write $\K$ in block form, with 
\begin{align}
\mathbb D=\diag((-1)^j)
\, , 
\label{eq:Dkernel}
\end{align}
the kernel with the odd--even mixing reversed is $\mathbb D\K\mathbb D$. The \emph{octagon kernel} $\K_{\rm oct}$ is
\begin{equation}
\K=\begin{pmatrix}\K_{\rm oo}&\K_{\rm oe}\\ \K_{\rm eo}&\K_{\rm ee}\end{pmatrix},\qquad
\K_{\rm oct}\equiv\K+\mathbb D\K\mathbb D=2\begin{pmatrix}\K_{\rm oo}&0\\0&\K_{\rm ee}\end{pmatrix},
\label{eq:octkernel}
\end{equation}
twice the parity-block-diagonal part of $\K$. This is the ``tilt $\alpha=0$'' kernel of \cite{Basso:2020xts}. 
Then \cite{Belitsky:2019fan}
\begin{equation}
\Go=4g^2\,\big[(1+\K_{\rm oct})^{-1}\big]_{11}.
\label{eq:GoBES}
\end{equation}
We denote the $(1,1)$-elements of the two resolvents by 
\begin{align}
G_{\rm cusp}=[(1+\K)^{-1}]_{11}
\, , \qquad
G_{\rm oct}=[(1+\K_{\rm oct})^{-1}]_{11}
\, ,
\end{align} 
so that $\Gc=4g^2G_{\rm cusp}$ and $\Go=4g^2G_{\rm oct}$.

To close this section, let us recapitulate the checklist.
\begin{itemize}
\item \emph{One null frame, two heavy channels.} The octagon probes a single configuration: two OPE channels, each crossed by two 
bridges of length $\frac K2$. The twist of the operators exchanged in a channel, and hence the number of holes on its flux tube, is set by 
the bridges crossed by that channel's OPE cut.
\item \emph{Representation-blind hole gases.} Since all SU(4) representations of each heavy exchange are accompanied by the same 
function at leading power, a flux-tube description has no per-representation content in the null limit. Treating each channel as a single hole 
ensemble is exact kinematics, not an approximation. Representation-dependent dynamics can only be probed at subleading power.
\item \emph{Heavy--light correlators.} The argument applies verbatim to $\{0,0,K_1-2,K_2-2,0,0\}$, whose heavy channel contains 
$\min(K_1,K_2)-1$ representations. This is why the single-channel data of \cite{Belitsky:2026flux} can be used in Sect.~\ref{sec:single}.
\item \emph{Assumption.} The only dynamical input is the log-type property \eqref{eq:logtype}, established for ladder integrals and 
assumed for the non-ladder integrals.
\end{itemize}

\section{Flux-tube description of null limit}
\label{sec:setup}

In this section, we set up the flux-tube description of \cite{Belitsky:2026flux} for the null frame of $G_{KKKK}$. We first make its physical 
content explicit (Sect.~\ref{sec:bridges}), then define the ensembles and averages (Sect.~\ref{sec:averages}) and the flux-tube exponent 
with the master formulas for the null-limit coefficients (Sect.~\ref{sec:exponent}). With these in hand, we test the setup at two loops 
(Sect.~\ref{sec:budget}). The test shows that the formalism must be applied bridge by bridge; applied naively to the sum, it fails already at 
this order. We close with the requirements the octagon imposes on the construction (Sect.~\ref{sec:requirements}).

\subsection{Bridges, holes and recoil}
\label{sec:bridges}

\begin{figure}[t]
\centering
\begin{tikzpicture}[scale=0.95,
  sline/.style={red!75!black,line width=1.0pt,decorate,decoration={snake,amplitude=1.5pt,segment length=5.5pt,pre length=0pt,post length=0pt}}]
\begin{scope}
\coordinate (O1) at (-2.2, 2.2); \coordinate (O2) at ( 2.2, 2.2);
\coordinate (O3) at ( 2.2,-2.2); \coordinate (O4) at (-2.2,-2.2);
\draw[gray!25,line width=4pt,line cap=round] (O1) -- (O2);
\draw[gray!25,line width=4pt,line cap=round] (O3) -- (O4);
\draw[gray!55,line width=9pt,line cap=round] (O4) -- (O1);
\draw[gray!55,line width=9pt,line cap=round] (O2) -- (O3);
\foreach \y/\op in {0.9/0.15,0.3/0.35}{
  \foreach \d in {-0.05,0,0.05}{
    \draw[red!70!black,line width=0.5pt,opacity=\op,domain=-2.05:2.05,samples=80,smooth]
       plot (\x,{\y+\d-0.4*exp(-(\x*\x)/0.12)});}}
\foreach \d in {-0.05,0,0.05}{
  \draw[red!70!black,line width=0.6pt,domain=-2.05:2.05,samples=80,smooth]
     plot (\x,{-0.3+\d-0.4*exp(-(\x*\x)/0.12)});}
\draw[->,black,line width=1.1pt] (0,-0.85) -- (0,-1.4);
\node[black,anchor=west] at (0.08,-1.125) {\small hole};
\foreach \p/\l in {O1/1,O2/2,O3/3,O4/4}{
  \draw[line width=0.9pt,fill=white] (\p) circle (0.34);
  \node at (\p) {$\mathcal O_{\l}$};}
\node at (0,-3.0) {(a)};
\end{scope}
\node at (3.35,0) {\Large $\equiv$};
\begin{scope}[xshift=6.7cm]
\coordinate (O1) at (-2.2, 2.2); \coordinate (O2) at ( 2.2, 2.2);
\coordinate (O3) at ( 2.2,-2.2); \coordinate (O4) at (-2.2,-2.2);
\draw[gray!25,line width=4pt,line cap=round] (O1) -- (O2);
\draw[gray!25,line width=4pt,line cap=round] (O3) -- (O4);
\draw[gray!55,line width=9pt,line cap=round] (O4) -- (O1);
\draw[gray!55,line width=9pt,line cap=round] (O2) -- (O3);
\draw[sline] (0,2.16) -- (0,-2.16);
\node[red!75!black,anchor=west] at (0.15,0.3) {\small $u$};
\foreach \p/\l in {O1/1,O2/2,O3/3,O4/4}{
  \draw[line width=0.9pt,fill=white] (\p) circle (0.34);
  \node at (\p) {$\mathcal O_{\l}$};}
\node at (0,-3.0) {(b)};
\end{scope}
\end{tikzpicture}
\caption{One OPE channel, the $s$ channel, of the null frame. (a) The bridges $\mathcal O_4\mathcal O_1$ and $\mathcal O_2\mathcal O_3$ 
(dark grey) crossed by the $s$-channel cut source the flux tube (red) stretched between them. A hole is a localized excitation (bump) of the flux 
tube. It is created in the OPE of $\mathcal O_1$ and $\mathcal O_2$ and propagates (arrow) to $\mathcal O_3$ and $\mathcal O_4$, where it is 
absorbed; the faded copies show earlier positions of the excited string. (b) The equivalent representation used in Fig.~\ref{fig:octagon}: the 
propagating excitation, with rapidity $u$, is drawn as a wiggly line.}
\label{fig:fluxtube}
\end{figure}
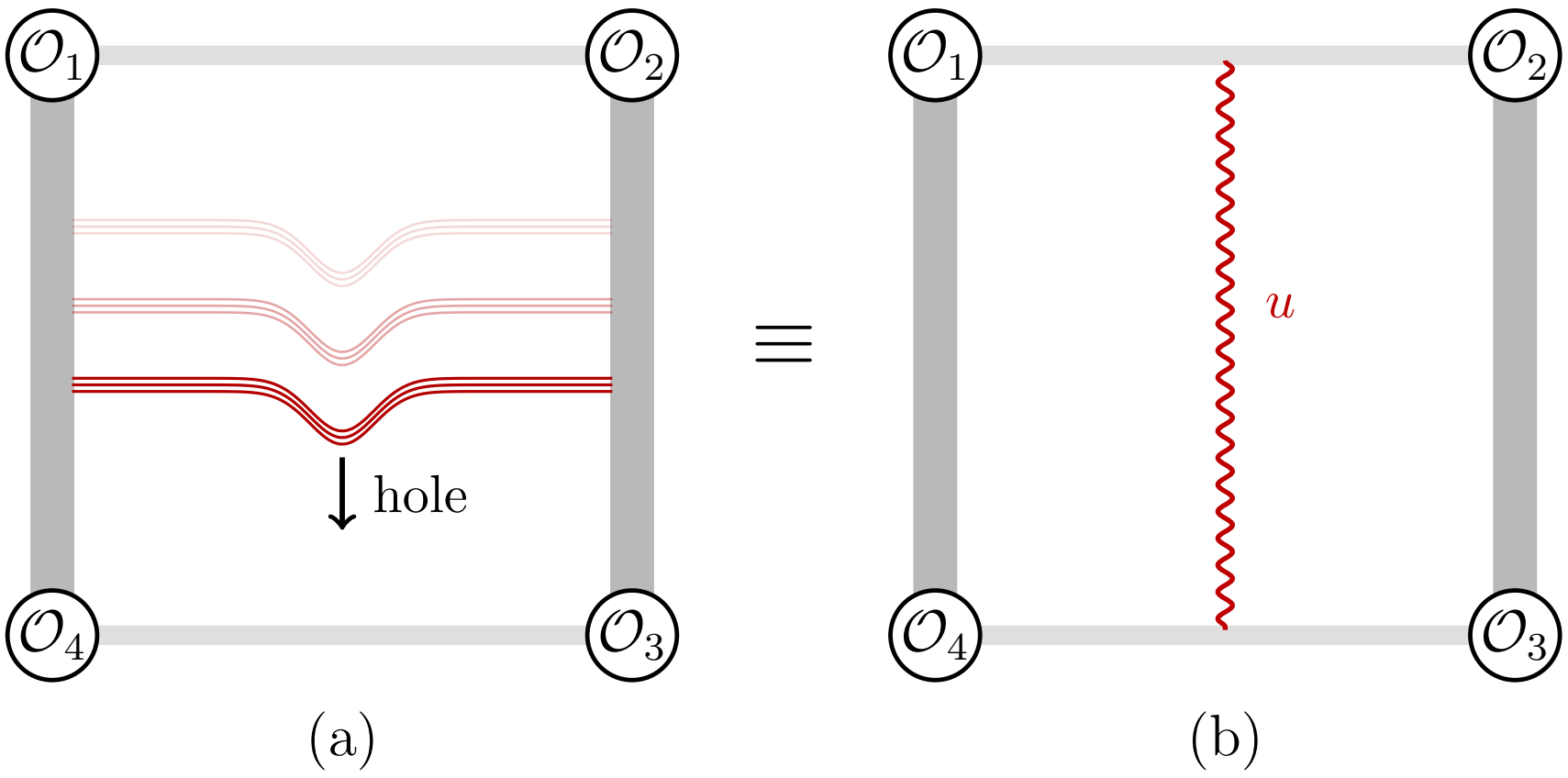

A \emph{bridge} is the set of $\ell$ propagators connecting two adjacent operators of the frame. In the null limit, a bridge becomes a bunch 
of $\ell$ highly energetic scalars moving along a light-like edge of the frame. The bridges source the gauge-field flux, the GKP string, and 
they feel its backreaction. In a given channel, the flux tube is stretched between the two bridges crossed by the OPE cut, and its excitations 
propagate from one OPE pair of operators to the other (Fig.~\ref{fig:fluxtube}). Two features of a bridge enter the null limit.
\begin{itemize}
\item \emph{Holes.} One fast scalar per bridge frames the light-like Wilson line. The remaining $\ell-1$ scalars appear on the flux tube as 
excitations above the GKP vacuum, the \emph{holes}. A bridge of length $\ell$ thus carries $N=\ell-1$ holes. A bridge with a single 
propagator ($\ell=1$) is a bare Wilson line with no holes.
\item \emph{Recoil.} The flux kicks the fast particles of the bridge back; this first-quantized picture of the null limit goes back to \cite{Alday:2010zy}. 
This backreaction is encoded in the large-spin integral and is described by a \emph{recoil variable} of the bridge, Sect.~\ref{sec:averages}.
\end{itemize}
A bridge is \emph{heavy} if $N\to\infty$.

In a given OPE channel, the exchanged operators are formed by the two bridges crossed by the OPE cut. Their twist is 
the total length $\ell+\ell'$ of these two opposite bridges, and the number of holes is $\ell+\ell'-2$, i.e., $K-2$ for twist $K$. The correlators of 
\cite{Belitsky:2026flux} and the null frame of $G_{KKKK}$ realize the same twist in different ways:
\begin{itemize}
\item twist-two channels of $G_{[2,2]}$: two bare Wilson lines, $\ell=\ell'=1$, no holes;
\item the twist-$K$ channels of $G_{[K,2]}$ and $G_{[K,K]}$: one heavy bridge with $\ell=K-1$, carrying all $K-2$ holes, and one bare Wilson 
line, $\ell'=1$;
\item both channels of the null frame of $G_{KKKK}$: two heavy bridges, $\ell=\ell'=\frac K2$, each carrying $\frac K2-1$ holes.
\end{itemize}
The octagon thus has two heavy bridges in each channel. This is the essential difference from the correlators considered in \cite{Belitsky:2026flux}.
In the correlators $G_{[K,2]}$ and $G_{[K,K]}$ studied there, one of the two bridges of a twist-$K$ channel always has a single propagator. That 
bridge is a bare Wilson line, and all $K-2$ holes sit on the other bridge, of length $K-1$. The measure and form factors of \cite{Belitsky:2026flux} 
were extracted for precisely this situation: they describe the holes of \emph{one} bridge. In the null frame of $G_{KKKK}$ both bridges of a channel 
have length $\frac K2$. Each of them is described exactly as the long bridge of $G_{[K/2+1,2]}$: by the measure and form factors of 
\cite{Belitsky:2026flux} for its own $\frac K2-1$ holes, with its own recoil, and with the loop dressing of Sect.~\ref{sec:dressing} imposed on each 
bridge separately. {\sl The two bridges of a channel fluctuate independently.} They are \emph{not} lumped into a single bridge of length $K$ 
carrying $K-2$ holes. The lumped picture would be the natural first guess, since the OPE only sees the total twist $K$ of the channel. It is, 
however, ruled out already at two loops as we demonstrate in Sect.~\ref{sec:budget} below.

Let us now introduce OPE-channel characteristics. We label the two bridges of the $s$ channel by the label $b$, with lengths $\ell_b$ and holes 
$N_b=\ell_b-1$, and denote the rapidities of the holes of bridge $b$ by $\{u_i\}_{i\in b}$. Corresponding quantities of the $t$ channel carry a bar. Each hole carries an energy $\varepsilon(u)$, i.e., its contribution to the anomalous dimension \eqref{eq:twistKad}; at one loop
\begin{equation}
\varepsilon(u)=2g^2\big[\psi^{(0)}(\tfrac12+iu)+\psi^{(0)}(\tfrac12-iu) + 2 \gamma_{\rm E}\big]+O(g^4).
\label{eq:eps1}
\end{equation}
The hole energy of a bridge and of the channel are\footnote{From now on, we drop the labels $K$ and $I$ of the hole energies introduced in 
Eq.\ \re{eq:twistKad}.}
\begin{equation}
\Gamma_b=\sum_{i\in b}\varepsilon(u_i),\qquad \Gamma=\sum_b\Gamma_b .
\label{eq:Gammachannel}
\end{equation}
Each bridge has a recoil variable $l_b$, to be defined in the next Sect.~\ref{sec:averages}. The recoil variable of the channel, Eq.~\eqref{RecoilVarEq}, is
\begin{equation}
l=\sum_bl_b\quad(s\ \text{channel}),\qquad \bar l=\sum_{\bar b}l_{\bar b}\quad(t\ \text{channel}),
\label{eq:lchannel}
\end{equation}
following the convention for rapidities, $u_i$ and $\bar u_i$: again, quantities of the $t$ channel are adorned with a bar. Here $l$ ($\bar l$) enters 
the exponent together with $L_v$ ($L_u$), see \eqref{eq:Texp}. The hole energy and the recoil combine into the \emph{recoil-dressed channel energies}
\begin{equation}
Q\equiv\Gamma+\Gc\,l,\qquad\bar Q\equiv\bar\Gamma+\Gc\,\bar l .
\label{eq:qchannel}
\end{equation}
We denote the one-loop hole energy of a bridge, in units of its energy density $\Gc$, by
\begin{equation}
E_b\equiv\sum_{i\in b}\Big[{\rm Re}\,\psi^{(0)}\big(\tfrac12+iu_i\big) + \gamma_{\rm E} \Big],
\label{eq:Edef}
\end{equation}
and write simply $E$ when a single bridge is considered. This is the only definition of $E$ used in the paper. At one loop, with $\Gc=4g^2+O(g^4)$, the recoil-dressed channel energy is
\begin{equation}
Q=4g^2\sum_b\big(E_b+l_b\big)+O(g^4).
\label{eq:Q1loop}
\end{equation}

\subsection{Ensembles and averages}
\label{sec:averages}

To turn the physical picture into formulas, we have to specify the ensembles over which the hole rapidities and the recoils are averaged. We 
first fix our notation for averages and cumulants, then describe the hole ensemble of a bridge, and finally derive the distribution of the recoil 
from the large-spin integral.

We give a few definitions first. Let $A$ be a random variable with probability density $P(A)$, $\int dA\,P(A)=1$. The average of a function $f(A)$ is
\begin{equation}
\langle f(A)\rangle\equiv\int dA\,P(A)\,f(A).
\label{eq:avgdef}
\end{equation}
For several variables, the integral runs over all of them with their joint density. As in \cite{Belitsky:2026flux}, we denote the cumulants of $A$ 
by double brackets, $\langle\!\langle A\rangle\!\rangle_n$. They are defined by the generating function
\begin{equation}
\log\big\langle e^{sA}\big\rangle=\sum_{n\ge1}\langle\!\langle A\rangle\!\rangle_n\,\frac{s^n}{n!}.
\label{eq:cumgen}
\end{equation}
The first cumulant is the mean, $\langle\!\langle A\rangle\!\rangle_1=\langle A\rangle$, and the second is the variance, 
\begin{equation}
\Var(A)\equiv\langle\!\langle A\rangle\!\rangle_2=\langle A^2\rangle-\langle A\rangle^2 .
\label{eq:vardef}
\end{equation}
For two variables, the covariance is the mixed second cumulant, 
\begin{align}
\Cov(A,B)\equiv\langle\!\langle A,B\rangle\!\rangle
=
\langle AB\rangle-\langle A\rangle\langle B\rangle
\, .
\end{align}
Higher joint cumulants are denoted $\langle\!\langle A,B,\dots\rangle\!\rangle$. A distribution is Gaussian if and only if all cumulants beyond the 
second vanish. Cumulants of independent variables add: if $A$ and $B$ are independent, 
$\langle\!\langle A+B\rangle\!\rangle_n=\langle\!\langle A\rangle\!\rangle_n+\langle\!\langle B\rangle\!\rangle_n$ for all $n$.

Two hole ensembles appear in this paper: the \emph{Born} ensemble, with the hole weight at 
$g=0$, and the \emph{dressed} ensemble, with the full weight depending on the 't Hooft coupling. We label averages and cumulants in the 
Born ensemble by a subscript $0$: $\langle\cdots\rangle_0$, $\Var_0$, $\Cov_0$, $\langle\!\langle\cdots\rangle\!\rangle_{0}$. Averages 
and cumulants without a label refer to the dressed ensemble. The recoil distribution below does not depend on the coupling and is the same 
in both.

The holes of a bridge with $N$ holes are distributed with the weight
\begin{equation}
W_N(u_1,\dots,u_N)=\frac1{\mathcal Z_N}\prod_{i=1}^N\mu(u_i)\prod_{i<j}F(u_i,u_j),\qquad\int\prod_{i=1}^N\frac{du_i}{2\pi}\,W_N=1,
\label{eq:WNbridge}
\end{equation}
built from the one-hole measure $\mu$ and the two-hole form factor $F$ of \cite{Belitsky:2026flux}, assuming factorization of multi-hole form 
factors as there. Their Born values are given in Sect.~\ref{sec:born} and their loop corrections in Sect.~\ref{sec:dressing} below. At Born level, 
the product of $\mu$'s and $F$'s is automatically normalized, $\mathcal Z_N=1$ for every $N$ (Sect.~\ref{sec:biorth}); with loop corrections, 
$\mathcal Z_N$ is a $g$-dependent constant, which drops out of all averages.

The sum over the large spin $S$ of the exchanged operators in OPE is converted into an integral over the scaling 
variable $x\propto S\sqrt v$ \cite{Alday:2010zy,Alday:2013cwa}. The integrand contains the large-spin 
limit of the collinear conformal blocks, which supplies the weight of the integral, and the Sudakov factor, in which the spin enters through 
$\log S^2=\log x^2-L_v+\dots$. For twist two, this weight is the function $2y\mathsf K_0(2\sqrt y)$, $y=x^2$, of \cite[(4.48)]{Alday:2010zy}. 
For a channel crossed by bridges with $K_2$ and $K_4$ propagators, \cite[(6.1)]{Belitsky:2026flux} gives the normalized weight
\begin{equation}
d\rho_{K_2,K_4}(x)=\frac{4\,x^{K_2+K_4-1}}{\Gamma(K_2)\Gamma(K_4)}\,\mathsf K_{K_2-K_4}(2x)\,dx,\qquad\int_0^\infty d\rho_{K_2,K_4}(x)=1 .
\label{eq:recoilmeasure}
\end{equation}
Thus, $x$ is a random variable with density $d\rho_{K_2,K_4}(x)/dx$, and, according to \eqref{eq:avgdef}, averages over the recoil are
\begin{equation}
\langle f(x)\rangle\equiv\int_0^\infty d\rho_{K_2,K_4}(x)\,f(x).
\label{eq:recoilavg}
\end{equation}
It is convenient to introduce the logarithm of $x$, so we define the {\sl recoil variable} of the channel by
\begin{align}
\label{RecoilVarEq}
l\equiv\log x^2
\, .
\end{align}
It is the one that accompanies $L_v$ in the Sudakov factor. For $G_{[K,2]}$, $(K_2,K_4)=(K-1,1)$, and the moments of $l$ are the Bessel 
moments $m_K(p)$ of \cite[(6.3)]{Belitsky:2026flux}.

Let us now explain a very important property of {\sl recoil factorization} over bridges. All cumulants of $l$ follow from the generating function 
$\langle e^{sl}\rangle$, Eq.~\eqref{eq:cumgen}, which is the Mellin transform of \eqref{eq:recoilmeasure},
\begin{equation}
\big\langle e^{sl}\big\rangle=\int_0^\infty d\rho_{K_2,K_4}(x)\,x^{2s}=\frac{\Gamma(K_2+s)}{\Gamma(K_2)}\,\frac{\Gamma(K_4+s)}{\Gamma(K_4)} .
\label{eq:recoilmellin}
\end{equation}
Each factor on the right-hand side is itself a Mellin transform of a simple distribution. Let us consider a positive random variable $X$ with the 
Gamma density of index $\ell$,
\begin{equation}
P_\ell(X)=\frac{X^{\ell-1}\e^{-X}}{\Gamma(\ell)},\qquad X>0 .
\label{eq:Gammadensity}
\end{equation}
Its Mellin transform is
\begin{equation}
\langle X^s\rangle=\int_0^\infty dX\,P_\ell(X)\,X^s=\frac{\Gamma(\ell+s)}{\Gamma(\ell)} .
\label{eq:Gammamellin}
\end{equation}
Two facts now complete the argument: a distribution on the positive axis is determined by its Mellin transform, and the Mellin transform of a 
product of independent variables is the product of their Mellin transforms. Comparing \eqref{eq:recoilmellin} with \eqref{eq:Gammamellin}, 
and identifying the labels $K_2$, $K_4$ with the lengths $\ell_b$, $\ell_{b'}$ of the two bridges crossed by the OPE cut, we conclude that 
$x^2$ has the same distribution as the product $X_bX_{b'}$ of two \emph{independent} variables, $X_b$ with density $P_{\ell_b}$ and 
$X_{b'}$ with density $P_{\ell_{b'}}$. Taking the logarithm, the recoil of the channel is the sum of two independent recoils, one for each bridge,
\begin{equation}
l=l_b+l_{b'},\qquad l_b\equiv\log X_b .
\label{eq:recoildef}
\end{equation}
The cumulant generating function of $l_b$ is the logarithm of \eqref{eq:Gammamellin}, 
$\log\langle e^{sl_b}\rangle=\log\Gamma(\ell_b+s)-\log\Gamma(\ell_b)$. Hence the cumulants of the recoil of a bridge are polygamma functions,
\begin{equation}
\langle\!\langle l_b\rangle\!\rangle_n=\psi^{(n-1)}(\ell_b):\qquad\langle l_b\rangle=\psi(\ell_b),\qquad\Var(l_b)=\psi'(\ell_b).
\label{eq:recoilcum}
\end{equation}
For a bare Wilson line, $\ell_b=1$, $l_b$ has the Gumbel distribution $\Phi_1$ of \cite[(6.27)]{Belitsky:2026flux}, the familiar recoil of a 
light-like Wilson line \cite{Alday:2010zy}. For a heavy bridge, the recoil becomes sharp, $\Var(l_b)=\psi'(\ell_b)\to0$: a heavier bridge is 
harder to kick; it becomes a brick wall.

Since the recoil factorizes over bridges, we attribute the holes to bridges in the same way. The holes of 
different bridges are statistically independent, and each set is paired with the recoil of its own bridge. The random variables of the null 
frame are thus the rapidities $\{u_i\}_{i\in b}$ and the recoil variable $X_b$ of every bridge $b$, with the joint density given by the product 
of the hole weights \eqref{eq:WNbridge} and the Gamma densities. For any function $\mathcal O$ of these variables, such as the hole 
energies, the recoils, or the exponent $e^T$ below, the average \eqref{eq:avgdef} reads
\begin{equation}
\langle\mathcal O\rangle
\equiv
\prod_{b-{\rm bridges}}\int\prod_{i\in b}\frac{du_i}{2\pi}\,W_{N_b}(\{u_i\})\int_0^\infty\frac{dX_b\,X_b^{\ell_b-1}\e^{-X_b}}{\Gamma(\ell_b)}\;\mathcal O ,
\label{eq:avg}
\end{equation}
where the product runs over the four bridges of the null frame, two per channel. Cumulants, variances and covariances without further 
specification refer to this average.

\subsection{Flux-tube exponent and master formulas}
\label{sec:exponent}

We now recall how the null-limit coefficients are computed in the flux-tube description of \cite{Belitsky:2026flux}. The correlator is the average of an exponential, the flux-tube exponent, over the ensemble of Sect.~\ref{sec:averages}. Expanding its logarithm in powers of the logarithms of the cross ratios expresses the coefficients $c_{ij}$ as cumulants of the recoil-dressed channel energies.

The exponent, whose average \re{eq:avg} over holes and recoils gives $\log G$, 
\begin{align}
\log G=\log\langle \e^T\rangle
\end{align}
is \cite{Belitsky:2026flux}
\begin{align}
\label{eq:Texp}
T=-\tfrac12\Gc(L_u-\bar l)(L_v-l)
&
+\tfrac12\Gv(L_u-\bar l+L_v-l)
\\
&
+\tfrac12\Gamma(L_u-\bar l)+\tfrac12\bar\Gamma(L_v-l)+\log w
\, . \nonumber
\end{align}
The first two terms build up the usual Sudakov factor, with the spin of the exchanged operators traded for the recoil variables; the next 
two are the hole contributions to the anomalous dimensions \eqref{eq:twistKad}. The weight $w$ correlates the two channels; its form 
is the central unknown of this paper.

In terms of the recoil-dressed energies \eqref{eq:qchannel}, expanding \eqref{eq:Texp} and collecting powers of $L_u$, $L_v$ gives
\begin{equation}
T=-\tfrac12\Gc L_uL_v+\tfrac12L_u(Q+\Gv)+\tfrac12L_v(\bar Q+\Gv)+T_0,
\label{eq:Tcollected}
\end{equation}
where
\begin{equation}
T_0=-\frac{Q\bar Q}{2\Gc}+\frac{\Gamma\bar\Gamma}{2\Gc}-\tfrac12\Gv(\bar l+l)+\log w .
\label{eq:T0}
\end{equation}

The $L$-independent part $T_0$ reweights the ensemble \eqref{eq:avg}. Averages \emph{tilted} by 
$\e^{T_0}$, and the corresponding cumulants are defined by
\begin{equation}
\langle\mathcal O\rangle_{T_0}\equiv\frac{\langle\mathcal O\,\e^{T_0}\rangle}{\langle \e^{T_0}\rangle},\qquad
\Var_{T_0}(Q)\equiv\langle Q^2\rangle_{T_0}-\langle Q\rangle_{T_0}^2,\qquad
\Cov_{T_0}(Q,\bar Q)\equiv\langle Q\bar Q\rangle_{T_0}-\langle Q\rangle_{T_0}\langle\bar Q\rangle_{T_0}.
\label{eq:tiltedavg}
\end{equation}

Since $\log G=\log\langle \e^T\rangle$ and the $L$-dependence of \eqref{eq:Tcollected} is 
linear in $Q$, $\bar Q$ apart from a fixed bilinear term, $\log G$ is the cumulant generating function \eqref{eq:cumgen} of $(Q,\bar Q)$ 
in the tilted ensemble, with $s=\frac12L_u$, $\bar s=\frac12L_v$. Hence
\begin{align}
\label{eq:cumulants}
c_{11}
&
=-\tfrac12\Gc+\tfrac14\Cov_{T_0}(Q,\bar Q)
\, , \\[2mm]
c_{20}
&
=\tfrac18\Var_{T_0}(Q)
\, , \nonumber\\[2mm]
c_{10}
&
=\tfrac12\langle Q\rangle_{T_0}+\tfrac12\Gv
\, , \nonumber
\end{align}
and $c_{ij}$ with $i+j\ge3$ are given by the higher cumulants. These are the master formulas of this paper.

Let us reiterate which ensembles enter later considerations. The cumulants in \eqref{eq:cumulants} are taken in the \emph{tilted} ensemble, 
i.e., the dressed ensemble \eqref{eq:avg} of the two channels reweighted by $\e^{T_0}$. The tilt contains the Sudakov bilinear and the weight 
$w$, so it is the only place where the two channels talk to each other: without it, $Q$ and $\bar Q$ would be independent and $\Cov(Q,\bar Q)$ 
would vanish. In the rest of the paper, all variances and covariances of the channel energies $Q$, $\bar Q$ and of their modes $Q_\pm$ that 
refer to the coupled two-channel system carry the label $T_0$. Unlabeled cumulants refer, as before, to the dressed ensemble of the channels 
\emph{without} the tilt, and the label $0$ to the Born ensemble.

\subsection{A two-loop test: fluctuation budget of a bridge}
\label{sec:budget}

At two loops, the master formulas simplify. The tilt $e^{T_0}$ affects $\Var_{T_0}(Q)$ only from $O(g^6)$ on, and therefore only the Born 
ensemble is relevant. Thus, by \eqref{eq:Q1loop},
\begin{equation}
c_{20}=\tfrac18\Var_0(Q)+O(g^6)=2g^4\sum_bV_{\ell_b}+O(g^6)
\label{eq:c20budget}
\end{equation}
with
\begin{align}
V_\ell\equiv\Var_0(E_b)\big|_{N_b=\ell-1}+\Var(l_b)\big|_{\ell_b=\ell}
\, .
\end{align}
Here we used the fact that the bridges are independent, so that their variances add. The recoil contributes $\Var(l_b)=\psi'(\ell)$ by 
Eq.\ \eqref{eq:recoilcum}. For the Born gas of $N\ge1$ holes, we find
\begin{equation}
\Var_0(E_b)=H^{(2)}_N-\frac{\pi^2}{12},\qquad H^{(2)}_N=\sum_{k=1}^N\frac1{k^2}.
\label{eq:varE}
\end{equation}
For $N=1$, this is a one-line integral, $\Var_0(E)=1-\frac{\pi^2}{12}$. For $N=2$, a direct two-dimensional integration yields 
$\frac54-\frac{\pi^2}{12}$. For general $N$, we verified this to high precision with the biorthogonal structure of Sect.~\ref{sec:born}, 
up to $N=14$. Since $H^{(2)}_N+\psi'(N+1)=\zeta_2$ \emph{identically}, the \emph{fluctuation budget} of a bridge is
\begin{equation}
V_\ell=\frac{\pi^2}{6}\quad(\ell=1),\qquad V_\ell=\frac{\pi^2}{12}\quad(\ell\ge2,\ \text{for every }\ell).
\label{eq:budget}
\end{equation}

The following comments are in order regarding the physics of the budget. The fluctuations of a bridge are shared between its recoil and 
its holes. A bare Wilson line has no holes, and all of its fluctuations are in the recoil, $\psi'(1)=\frac{\pi^2}6$. As the bridge grows heavier, 
its recoil becomes sharper, $\psi'(N+1)\to0$, while its hole energy fluctuates more, $H^{(2)}_N-\frac{\pi^2}{12}\to\frac{\pi^2}{12}$. The 
holes take over exactly the fluctuations the recoil gives up, so the total is independent of $N$ from the first hole on. The only change in 
the budget occurs when the first hole is created: the recoil gives up $\psi'(1)-\psi'(2)=1$, while the single hole takes over only 
$1-\frac{\pi^2}{12}$. From then on the exchange is exact, hole by hole: the $(N+1)$-th hole adds $\frac1{(N+1)^2}$ to the hole variance, 
which is precisely what the recoil loses. This is the simplest instance of the plateau that underlies the entire content of this paper: a heavy 
bridge behaves as an object whose fluctuations do not depend on its length.

By \eqref{eq:c20budget} and \eqref{eq:budget}, the two-loop $c_{20}$ of every correlator is the sum of the budgets of the two bridges of its channel:
\begin{center}
\begin{tabular}{lccc}
\toprule
correlator, channel & bridges $(\ell,\ell')$ & $2(V_\ell+V_{\ell'})$ & $c_{20}$ at $g^4$ (data)\\
\midrule
$G_{[2,2]}$ & $(1,1)$ & $2\big(\frac{\pi^2}6+\frac{\pi^2}6\big)=\frac{2\pi^2}3$ & $\frac{2\pi^2}3$ \cite[(3.17)]{Belitsky:2026flux}\\[3pt]
$G_{[3,2]}$, $G_{[K,2]}$, $s$ channel & $(K-1,1)$ & $2\big(\frac{\pi^2}{12}+\frac{\pi^2}6\big)=\frac{\pi^2}2$ & $\frac{\pi^2}2$ \cite[(3.18), (3.19)]{Belitsky:2026flux}\\[3pt]
$G_{[3,3]}$, $G_{[K,K]}$ & $(K-1,1)$ & $\frac{\pi^2}2$ & $\frac{\pi^2}2$ \cite[(3.20), (3.21)]{Belitsky:2026flux}\\[3pt]
null frame of $G_{KKKK}$ & $(\frac K2,\frac K2)$ & $2\big(\frac{\pi^2}{12}+\frac{\pi^2}{12}\big)=\frac{\pi^2}3$ & $\frac{\pi^2}3$ (octagon, \eqref{eq:targets})\\
\bottomrule
\end{tabular}
\end{center}
All entries agree. In particular, the null frame of $G_{KKKK}$ has the same twist $K$ and the same number $K-2$ of holes per channel 
as $G_{[K,K]}$, yet a different $c_{20}$. What matters is not the total number of holes in a channel but how they are distributed between 
its bridges: two heavy bridges fluctuate less than one heavy bridge plus a bare Wilson line.

Suppose instead that the $K-2$ holes of a channel of $G_{KKKK}$ formed a single gas, with 
the measure of \cite{Belitsky:2026flux} for $K-2$ holes, accompanied by the full recoil $l$ of the channel. Then
\begin{equation}
\Var_0\Big(\sum_bE_b+l\Big)=H^{(2)}_{K-2}-\frac{\pi^2}{12}+2\psi'\big(\tfrac K2\big)\ \xrightarrow{\;K\to\infty\;}\ \frac{\pi^2}{12},
\end{equation}
which depends on $K$ and gives $c_{20}\to\frac{\pi^2}6g^4$, half the octagon value. Pairing the holes of each bridge with its own recoil is 
therefore not a convention: it is what makes the variance $K$-independent, and it is what the octagon requires. The same pairing is built 
into the factorized recoil measure \eqref{eq:recoilmellin}.

The table compares the octagon targets \eqref{eq:targets}, i.e., the coefficients of $\log G=2\log\mathbb O$ with 
$\log\mathbb O$ given in \eqref{eq:octnull}, with the null frame $G$ normalized as in \cite{Belitsky:2026flux}. The comparison is consistent 
at one loop as well: the universal one-loop double logarithm of \cite{Belitsky:2026flux}, $c_{11}=-2g^2$, agrees with 
$c_{11}^{\rm oct}=-g^2-\frac14\Go=-2g^2+O(g^4)$.

The pairing of holes and recoil bridge by bridge, and the independence of the bridges, follow from the 
factorized recoil measure together with the two-loop budget. Beyond two loops, the bridges interact through the dressing of the hole gases 
and through the weight $w$ that couples the two channels. We keep the bridge structure and let $w$ and the dressing carry all interactions. 
We test this structure against the octagon data through nine loops in App.~\ref{sec:checks}.

\subsection{What octagon wants}
\label{sec:requirements}

Comparing the master formulas \eqref{eq:cumulants} with the octagon targets \eqref{eq:targets}, we make the following observations:
\begin{itemize}
\item The first term of $c_{11}$, $-\frac12\Gc$, carries the odd zeta values of $\Gc$. The covariance between the channels must 
cancel them and turn $-\frac12\Gc$ into $-g^2-\frac14\Go$.
\item The variance of $Q$, i.e., of the hole energy plus recoil, must equal $4g^2-\Go$.
\item All higher cumulants must vanish, so the joint distribution of $(Q,\bar Q)$ must be Gaussian.
\item The mean of $Q$ must equal $-\Gv$.
\end{itemize}
In the rest of the paper, we show how each of these points comes about.

The first two requirements combine into a clean statement about modes. Define 
\begin{align}
Q_\pm= \frac{Q\pm\bar Q}{\sqrt2}
\, .
\end{align}
Then \eqref{eq:targets} and \eqref{eq:cumulants} are equivalent to the following identities for the variances in the tilted ensemble (already quoted in the introduction due to their importance)
\begin{equation}
\tfrac12 \Var_{T_0}(Q_+)= \Gc-\Go 
\, ,\qquad
\tfrac12 \Var_{T_0}(Q_-)= 4g^2-\Gc
\, ,
\label{eq:modetargets}
\end{equation}
since 
\begin{align*}
\Var_{T_0}(Q_\pm)
&=
\Var_{T_0}(Q)\pm\Cov_{T_0}(Q,\bar Q)
\\
&
=4g^2(1-G_{\rm oct})\pm4g^2(2G_{\rm cusp}-G_{\rm oct}-1)
\, . 
\end{align*}
The antisymmetric mode knows only the cusp; the symmetric mode knows only the difference between cusp and octagon. 
This observation guides the rest of the paper, and this form of the targets will be essential in Sect.~\ref{sec:exact}.

\section{Born hole gas is Gaussian}
\label{sec:born}

In this section we show that, at Born level, the holes carried by a heavy bridge form a Gaussian gas, and we compute its two-point function. 
The chain of arguments is short:
\begin{itemize}
\item the Born measure and form factor turn the hole gas into a \emph{biorthogonal ensemble}, a close relative of random-matrix 
ensembles (Sect.~\ref{sec:biorth});
\item this ensemble is exactly solvable: multiplication by $\tau=\tanh\pi u$ acts on its biorthogonal polynomials as a Toeplitz matrix 
(Sect.~\ref{sec:toeplitz});
\item as a consequence, the strong Szeg\H{o} limit theorem applies. On a plateau of many holes, the fluctuations of all linear statistics 
are Gaussian and independent of the number of holes (Sect.~\ref{sec:plateau});
\item in the natural variables of the flux tube, the Bessel charges of the holes, the covariance of the gas is the flux-tube Gram matrix 
$\mathbb I_{ij}$ (Sects.~\ref{sec:fluxform} and \ref{sec:bessel});
\item the means have a simple extensive ``$N+1$'' structure: $N$ bulk units plus one boundary unit (Sect.~\ref{sec:means}).
\end{itemize}
Proofs and detailed numerical evidence are collected in App.~\ref{app:bornproofs}.

Throughout this section the \emph{weight} of the holes is the Born one: all averages, variances and covariances are taken with respect to 
the Born measure 
and form factor, and are labelled by $0$. The \emph{observables} that we average, however, may depend on the 't~Hooft coupling. The hole 
energies \eqref{eq:epsBES} and the Bessel charges \eqref{eq:kappa} of Sect.~\ref{sec:bessel} are exact functions of $g$, and so are their Born 
means and covariances. Loop corrections to the $W$-weight itself are the subject of Sect.~\ref{sec:dressing}.

\subsection{Measure, form factor and the biorthogonal ensemble}
\label{sec:biorth}

At Born level, the one-hole measure and the two-hole form factor of \cite{Belitsky:2026flux} are
\begin{equation}
\mu_1(u)=\pi^2\sech^2(\pi u),\qquad F_1(u_1,u_2)=\pi(u_1-u_2)\big[\!\tanh\pi u_1-\tanh\pi u_2\big]
\, .
\end{equation}
The probability density of $N$ holes is the weight \eqref{eq:WNbridge} at $g=0$,
\begin{align}
\label{eq:PNborn}
W_N^{\rm Born}(u_1,\dots,u_N)
&
\equiv W_N\big|_{g=0}
\\
&
=\prod_{i=1}^N\mu_1(u_i)\prod_{1\le i<j\le N}F_1(u_i,u_j)\, , \nonumber
\end{align}
normalized as 
\begin{equation}
\int\prod_{i=1}^N\frac{du_i}{2\pi}\,W_N^{\rm Born}=1 .
\end{equation}
Averages with this weight are denoted by
\begin{equation}
\langle\mathcal O\rangle_0\equiv\int\prod_{i=1}^N\frac{du_i}{2\pi}\,W_N^{\rm Born}(u_1,\dots,u_N)\;\mathcal O 
\, .
\label{eq:Bornavg}
\end{equation}
The normalization holds for every $N$, with no additional factor, as we show below.

Let us change the variables according to
\begin{equation}
\tau=\tanh\pi u\in(-1,1),\qquad a=\pi u={\rm artanh}\,\tau .
\end{equation}
so that the density factorizes 
\begin{equation}
\prod_{i=1}^N\frac{du_i}{2\pi}\,W_N^{\rm Born}=\frac1{2^N}\,\prod_{i=1}^Nd\tau_i\;\Delta(\tau)\,\Delta(a),
\label{eq:biorth}
\end{equation}
into the product of the Vandermonde determinants $\Delta$,
\begin{equation}
\Delta(\tau)\equiv\prod_{1\le i<j\le N}(\tau_j-\tau_i)=\det_{1\le i,j\le N}\big[\tau_i^{\,j-1}\big],
\label{eq:vandermonde}
\end{equation}
The Born hole gas is thus the \emph{biorthogonal ensemble} on $(-1,1)$ with uniform weight and the two families of functions 
$\{\tau^i\}$ and $\{a^j\}=\{({\rm artanh}\,\tau)^j\}$. By the Andreev identity \cite{Andreief:1886,Forrester:2018}, its normalization integral 
is a determinant,
\begin{equation}
\int\prod_{i=1}^N\frac{du_i}{2\pi}\,W_N^{\rm Born}=\frac{N!}{2^N}\,\det_{0\le i,j<N}\mathbb V_{ij},\qquad \mathbb V_{ij}=\int_{-1}^1d\tau\,\tau^i\,({\rm artanh}\,\tau)^j ,
\label{eq:andreev}
\end{equation}
and $N!\det \mathbb V=2^N$ for all $N$. For instance, $\mathbb V_{00}=2$, $\mathbb V_{11}=\int_{-1}^1d\tau\,\tau\,{\rm artanh}\,\tau=1$ and $\mathbb V_{01}=\mathbb V_{10}=0$ give
$2!\cdot2=2^2$. The general proof uses the biorthogonal polynomials of Sect.~\ref{sec:toeplitz} and is given in App.~\ref{app:bornproofs}. The 
Born measure and form factor of \cite{Belitsky:2026flux} are thus automatically normalized for any number of holes.

The observables of interest are \emph{linear statistics}, i.e., sums of a one-hole function over all holes,
\begin{equation}
X_f\equiv\sum_{i=1}^Nf(u_i).
\label{eq:linstat}
\end{equation}
The hole energy, the charges $K_j$ below, and the recoil-dressed energy $Q$ are all of this type, because the charges of an integrable 
system are additive. For a linear statistic, the Andreev identity turns the generating function of cumulants into a ratio of determinants,
\begin{equation}
\big\langle e^{sX_f}\big\rangle_0=\frac{\det \mathbb V^{(e^{sf})}}{\det \mathbb V},\qquad \mathbb V^{(h)}_{ij}\equiv\int_{-1}^1d\tau\,\tau^i\,({\rm artanh}\,\tau)^j\,h(\tau),
\label{eq:detgen}
\end{equation}
with $\mathbb V=\mathbb V^{(1)}$. Expanding in $s$ gives the mean and the covariance,
\begin{equation}
\langle X_f\rangle_0={\rm tr}\big(\mathbb V^{-1}\mathbb V^{(f)}\big),\qquad \Cov_0(X_f,X_g)
=
{\rm tr}\big(\mathbb V^{-1}\mathbb V^{(fg)}\big)-{\rm tr}\big(\mathbb V^{-1}\mathbb V^{(f)}\mathbb V^{-1}\mathbb V^{(g)}\big),
\label{eq:detcov}
\end{equation}
with all matrices truncated to $0\le i,j<N$. We obtained all numerical statements in this section from \eqref{eq:detcov} and its higher-order 
analogues, with 36--60 digit Gauss--Legendre quadrature (App.~\ref{app:numerics}).

\subsection{Exact Toeplitz recurrence}
\label{sec:toeplitz}

The key to the solvability of the Born gas is that its biorthogonal polynomials are known in closed form and obey a recurrence with constant 
coefficients. This is what we show now.

To start with, we define polynomials $p_i(\tau)$ of degree $i$ by the generating function
\begin{equation}
\frac1{\coth(1/z)-\tau}=\sum_{i\ge0}p_i(\tau)\,z^{-i-1},\qquad p_0=1,\quad p_1=\tau,\quad p_2=\tau^2-\tfrac13,\quad\dots
\label{eq:genfun}
\end{equation}
They are the biorthogonal polynomials of the Born ensemble,
\begin{equation}
\int_{-1}^1d\tau\,p_i(\tau)\,({\rm artanh}\,\tau)^j=0\qquad(j<i),
\label{eq:biorthpoly}
\end{equation}
as shown in App.~\ref{app:bornproofs}.

Multiplication by $\tau$ acts on the $p_i$ with constant coefficients (App.~\ref{app:bornproofs}),
\begin{equation}
\tau\,p_i=p_{i+1}+\sum_{k\ge1}c_k\,p_{i-k},\qquad \coth(1/z)=z+\sum_{k\ge1}c_k z^{-k}
= 
z+\frac1{3z}-\frac1{45z^3}+\frac2{945z^5}-\dots,
\label{eq:recurrence}
\end{equation}
with $p_{i-k}\equiv0$ for $k>i$. The recurrence matrix $\mathcal J$, defined by 
\begin{align}
\tau\,p_i=\sum_k\mathcal J_{ik}\,p_k
\end{align}
is therefore the Toeplitz matrix with \emph{symbol} $\coth(1/z)$. Its upper-left $5\times5$ block, with rows and columns labelled by 
$i,k=0,\dots,4$, reads
\begin{equation}
\begingroup
\setlength{\arraycolsep}{7pt} 
\renewcommand{\arraystretch}{1.35} 
\mathcal J=\begin{pmatrix}
0 & 1 & 0 & 0 & 0 & \cdots \\
\frac13 & 0 & 1 & 0 & 0 & \cdots \\
0 & \frac13 & 0 & 1 & 0 & \cdots \\
-\frac1{45} & 0 & \frac13 & 0 & 1 & \cdots \\
0 & -\frac1{45} & 0 & \frac13 & 0 & \cdots \\
\vdots & \vdots & \vdots & \vdots & \vdots & \ddots
\end{pmatrix},
\endgroup
\label{eq:Jblock}
\end{equation}
with the elements $\frac2{945},-\frac1{4725},\dots$ of \eqref{eq:recurrence} on the lower diagonals beyond. It is Toeplitz from the first row 
on, without edge corrections. This exactness is what makes the Born hole gas solvable.

\subsection{Gaussian plateau}
\label{sec:plateau}

For biorthogonal ensembles with Toeplitz recurrence matrices, the fluctuations of polynomial linear statistics are governed by the 
strong Szeg\H{o} limit theorem \cite{Szego:1952}, in the form developed by Soshnikov, Breuer--Duits and Lambert 
\cite{Soshnikov:2000,Breuer:2013,Lambert:2015}. We now state what it gives for the hole gas.

To a polynomial statistic $X_f=\sum_if(\tau_i)$ of degree $d$ in $\tau$, we associate its symbol $F(z)$ ,
\begin{equation}
F(z)
\equiv 
f\big(\!\coth(1/z)\big)=\sum_{k\le d}F_k\,z^k
\, , \label{eq:symbol}
\end{equation}
with the Laurent coefficients $F_k$
\begin{align}
F_k=\oint_{|z|=1}\frac{dz}{2\pi i} z^{-k-1} \,f\big(\!\coth(1/z)\big)
\, ,
\end{align}
and similarly $G(z)$, $G_k$ for a polynomial statistic $X_g$ of degree $d'$, which need not equal $d$. Since $\coth(1/z)=z+O(z^{-1})$,
$F(z)$ has positive powers only up to $z^d$ and $G(z)$ only up to $z^{d'}$, while their negative powers form infinite series.

For $N$ larger than a window set by the degrees of $f$ and $g$, the covariance does not depend on $N$,
\begin{equation}
\Cov_0(X_f,X_g)=\sum_{k=1}^{d}k\,F_k\,G_{-k}=\sum_{k=1}^{d'}k\,G_k\,F_{-k},
\label{eq:szego}
\end{equation}
and all joint cumulants of order three and higher vanish. The hole gas is Gaussian on this \emph{plateau}. The physical reason is the exact 
Toeplitz structure: deep inside the gas every hole sees the same environment, and only a finite neighbourhood of the ``Fermi level'' $N$ 
contributes to the fluctuations. For polynomial statistics this is a theorem (see App.~\ref{app:bornproofs}).

We verified the above statements with a few examples. For the power sums
\begin{equation}
P_k\equiv\sum_{i=1}^N \tau_i^k,\qquad \tau_i=\tanh\pi u_i,
\label{eq:Pk}
\end{equation}
Eq.~\eqref{eq:szego} gives the co-/variances
\begin{align*}
\Var_0(P_2)
&
=
\tfrac2{15} \, , \\
\Cov_0(P_2,P_4)
&
=
\tfrac{128}{945} \, , \\
\Cov_0(P_2,P_6)
&
=
\tfrac{608}{4725} \, , \\ 
\Var_0(P_4)
&
=
\tfrac{436}{2835} \, , \\
\Cov_0(P_4,P_6)
&
=
\tfrac{128}{825},
\end{align*}
all of which agree with direct evaluation of \eqref{eq:detcov}. The vanishing of higher cumulants holds also beyond polynomial statistics: 
for instance, $\langle\!\langle E,E,P_2\rangle\!\rangle_0$, $\langle\!\langle E,P_2,P_2\rangle\!\rangle_0$, 
$\langle\!\langle E,E,E,P_2\rangle\!\rangle_0$ and $\langle\!\langle E,E,P_2,P_2\rangle\!\rangle_0$ all vanish to $10^{-30}$ for $N\ge3$--8.

Let us finally comment on the alignment of the picture advocated above with the finite-$K$ results of  Ref.\ \cite{Belitsky:2026flux}. The 
plateau is reached only once $N$ exceeds a window set by the degrees of the statistics involved; below it, cumulants do depend on $N$. 
This is consistent with the four-loop cumulants $\langle\!\langle\Gamma_N\rangle\!\rangle_2$ of \cite[App.~F]{Belitsky:2026flux}. There, the
values for $K=3$ ($N=1$) and $K=4$ ($N=2$) differ from each other and from the common value for all $K>4$ ($N\ge3$). The 
$K$-independence for $K>4$ is the plateau itself: for the statistics entering the four-loop variance, it sets in at $N=3$. The value for $K>4$ is 
the one used for each heavy bridge in this paper.

\subsection{Flux-tube form of covariance}
\label{sec:fluxform}

Polynomials in $\tau$ are hyperbolic functions of $u$. The hole energies, however, also involve genuine polygamma functions. We now give a 
form of the covariance valid for both, in which the flux-tube structure becomes manifest. From here on, we use a compact notation for the 
polygamma functions that appear in the hole energies and charges,
\begin{equation}
\psi^{(n)}_k\equiv\Rp n\big(\tfrac12+iu_k\big) \, .
\label{eq:psinotation}
\end{equation}
These will enormously declutter our formulas. Whenever the subscript is not written explicitly, the argument is a generic rapidity $u$, i.e., 
$u_k\to u$; a bar, $\bar\psi^{(n)}$, denotes the same function of a $t$-channel rapidity $\bar u$. When a polygamma function with any other 
argument appears, we write the argument explicitly. Let us consider the linear statistics
\begin{equation}
\Psi_n\equiv\sum_{i}\psi^{(n)}_i\quad(n\ge0),\qquad \Psi_0=E- N\gamma_{\rm E}.
\label{eq:Psin}
\end{equation}
For odd $n$, $\psi^{(n)}$ is a polynomial in $\tau$, e.g., $\psi^{(1)}=\frac{\pi^2}2(1-\tau^2)$; for even $n$ it is an irreducible polygamma function. All of 
them are cosine Fourier transforms in the rapidity $u$,
\begin{equation}
\psi^{(n)}=(-1)^{n+1}\int_0^\infty dt\,\frac{t^n\,\e^{t/2}\cos(ut)}{\e^{t} - 1}\qquad(n\ge1).
\end{equation}
On the plateau, their covariance
\begin{equation}
\Cov_0(\Psi_a,\Psi_b)=H(a+b)
\label{eq:hankel}
\end{equation}
is a Hankel matrix
\begin{equation}
H(n)=(-1)^n\frac{(n+1)!\,\zeta(n+2)}2=\frac12\int_0^\infty dt\,\frac{t\,(-t)^n}{\e^t-1}.
\end{equation}
Equivalently, for statistics with cosine transforms 
\begin{align}
f(u)=\int_0^\infty dt\,\hat f(t)\cos(ut)
\, ,
\end{align}
we find
\begin{equation}
\Cov_0\Big(\sum_if(u_i),\sum_ig(u_i)\Big)\xrightarrow{N\to\infty}\frac12\int_0^\infty dt\;t\,(1-\e^{-t})\,\hat f(t)\,\hat g(t).
\label{eq:BESform}
\end{equation}
This is the form in which the flux-tube kernel will appear below. For odd $a$ and $b$, both statistics in \eqref{eq:hankel} are polynomials, 
and \eqref{eq:hankel} follows from \eqref{eq:szego}. When $a$ or $b$ is even, we verified \eqref{eq:hankel} to 40 digits; the analytic status 
of this polygamma sector is discussed in Sect.~\ref{sec:polysummary} and App.~\ref{sec:polygamma}.

The case $a=b=0$ needs a separate comment. At finite $N$, $\Var_0(E)=H^{(2)}_N-\frac{\pi^2}{12}$, and the 
recoil of the same bridge adds $\psi'(N+1)$. Since $H^{(2)}_N+\psi'(N+1)=\zeta_2$, the sum equals $\frac{\pi^2}{12}=H(0)$ exactly, for 
every $N\ge1$ (Sect.~\ref{sec:budget}). We therefore define the recoil-dressed digamma statistic of a bridge,
\begin{equation}
\hat\Psi_0\equiv\Psi_0+l_b=E-N \gamma_{\rm E}+l_b ,
\label{eq:Psi0hat}
\end{equation}
with $l_b$ the recoil \eqref{eq:recoildef} of the same bridge. In what follows, $\Psi_0$ in \eqref{eq:hankel} stands for $\hat\Psi_0$, 
so that \eqref{eq:hankel} holds for all $a,b\ge0$.

\subsection{Bessel charges and flux-tube kernel}
\label{sec:bessel}

We now pass to the natural variables of the flux tube and show that, in these variables, the covariance of the hole gas is the flux-tube 
Gram matrix.

The \emph{Bessel charges} of a single hole \cite{Basso:2010in} are ($j\ge1$)
\begin{equation}
\begin{split}
\kappa_j(u)
&=\int_0^\infty\frac{dt}t\,\Big[\mathsf J_j(2gt)\,\frac{\e^{t/2}\cos(ut)}{\e^t-1}-\delta_{j,1}\,g\,\e^{-t}\Big]
\\
&=(-1)^j\sum_{m\ge0}\frac{(-1)^m\,g^{j+2m}}{m!\,(j+m)!}\,\psi^{(j+2m-1)}
\, .
\end{split}
\label{eq:kappa}
\end{equation}
The Kronecker term regularizes the integral at small $t$ for $j=1$ only. It reproduces the $m=0$ term $-g\,\psi^{(0)}$ of the 
series, through $\psi^{(0)}=\int_0^\infty dt\,[\frac{e^{-t}}t-\frac{e^{-t/2}\cos ut}{1-e^{-t}}]$. Their \emph{collective charges}, the 
linear statistics of one heavy bridge with $N$ holes, are
\begin{equation}
K_j\equiv\sum_{i=1}^N\kappa_j(u_i)-\delta_{j,1}\,g\,l_b,\qquad j=1,2,\dots .
\label{eq:Kj}
\end{equation}
The recoil $l_b$ of the bridge enters only the first charge. Since $\kappa_1(u)=-g\,\psi^{(0)}+\dots$, it combines with the hole 
energies into $-g\hat\Psi_0$, Eq.~\eqref{eq:Psi0hat}. The charges $K_j$ are random variables of the hole gas. They should not be confused 
with the flux-tube kernel $\K_{ij}$ \eqref{eq:BESkernel}, a deterministic matrix, which we always write in blackboard bold.

Inserting the cosine transform of $\kappa_j$, $\hat\kappa_j=\mathsf J_j(2gt)\,\e^{t/2}/(t(\e^t-1))$, into 
\eqref{eq:BESform}, the factor $t(1-\e^{-t})\e^{t}/(t^2(\e^t-1)^2)=1/(t(\e^t-1))$ produces exactly the flux-tube Gram matrix \eqref{eq:Imatrix}:
\begin{equation}
\Cov_0(K_i,K_j)=\tfrac12\,\mathbb I_{ij}\qquad\text{(one heavy bridge).}
\label{eq:CovKI}
\end{equation}
\emph{The flux-tube Gram matrix is therefore the two-point function of the hole gas.} The even charges $K_{2m}$ involve only the odd 
$\psi^{(2k+1)}$, i.e., polynomials in $\tau$, and for them \eqref{eq:CovKI} is a consequence of \eqref{eq:szego}. For the odd charges, 
which involve polygammas, we verified it numerically. For a channel with two heavy bridges, the covariance is $\mathbb I$. As an example, 
$\Var_0(K_2)=\frac{\pi^4}{120}g^4$ per bridge, while $\K_{22}=\frac{\pi^4}{15}g^4=8\cdot\frac12\mathbb I_{22}$.

The perturbative dressing of the one-loop energy by the flux-tube kernel gives \cite{Basso:2010in}
\begin{equation}
\varepsilon(u)=-4g\sum_{j\ge1}R_j\,\kappa_j(u)+\Gc\,\gamma_{\rm E}+\tfrac12\Gv ,
\label{eq:epsBES}
\end{equation}
with $R_j$ the first row \eqref{eq:Rrow}. The $u$-independent, $g$-dependent term is fixed by the large-$u$ asymptotics of the hole energy, 
$\varepsilon(u)\to\Gc\log(u\, \e^{\gamma_{\rm E}})+\frac12\Gv$ \cite[(5.15)]{Belitsky:2026flux}. Indeed, at large $u$ all charges with $j\ge2$ vanish, 
while $\kappa_1(u)=-g\log u+o(1)$, so that the sum in \eqref{eq:epsBES} tends to $4g^2R_1\log u=\Gc\log u$. Expanding $\varepsilon(u)$ in $g$,
\begin{align}
\varepsilon(u)={}&\Gc\,\varepsilon_1(u)+g^4\varepsilon_2(u)+g^6\varepsilon_3(u)+g^8\varepsilon_4(u)+\dots,
\end{align}
we recover the well-known expressions \cite{Basso:2010in}
\begin{align}
\varepsilon_1={}&\psi^{(0)} + \gamma_{\rm E}, \\
\varepsilon_2={}&-2\psi^{(2)}-12\zeta_3,\nonumber\\
\varepsilon_3={}&\tfrac13\psi^{(4)}+\tfrac{2\pi^2}3\psi^{(2)}+8\zeta_3\psi^{(1)}+\tfrac83\big(\pi^2\zeta_3+30\zeta_5\big),\label{eq:epsexp}\\
\varepsilon_4={}&-\tfrac1{36}\psi^{(6)}-\tfrac{\pi^2}9\psi^{(4)}-\tfrac83\zeta_3\psi^{(3)}
-
\tfrac8{15}\pi^4\psi^{(2)}-\big(80\zeta_5+\tfrac83\pi^2\zeta_3\big)\psi^{(1)}\nonumber\\
&-700\zeta_7-\tfrac{28}{15}\pi^4\zeta_3-\tfrac{40}3\pi^2\zeta_5\, . \nonumber
\end{align}
The same notation \re{eq:psinotation} is implied here as well. Each $\varepsilon_n$ has uniform transcendental weight $2n-1$, and we order 
its terms by the order of the polygamma function, starting with the highest. The constant terms of the $\varepsilon_n$ are half the corresponding 
coefficients of the virtual anomalous dimension \cite{Freyhult:2009my,Fioravanti:2009xt},
\begin{equation}
\Gv=-24\zeta_3\,g^4+\big(\tfrac{16}3\pi^2\zeta_3+160\zeta_5\big)g^6-\big(1400\zeta_7+\tfrac{56}{15}\pi^4\zeta_3+\tfrac{80}3\pi^2\zeta_5\big)g^8+\dots
\, .
\label{eq:Gvexp}
\end{equation}
At $u=0$, the hole energies reproduce the lowest trajectory, e.g., $\varepsilon_2(0)=16\zeta_3$ and $\varepsilon_3(0)=-\frac83(\pi^2\zeta_3+63\zeta_5)$, 
etc. The constants do not affect covariances, but they matter for the means and hence for the single logarithms. Correspondingly, the total energy of a 
bridge is $\Gamma=\Gc E+g^4E_2+g^6E_3+\dots$, with $E_n=\sum_i\varepsilon_n(u_i)$. The term $8\zeta_3\psi^{(1)}$ in $\varepsilon_3$ is the 
odd--even mixing ($R_2=-4\zeta_3g^3+\dots$). It is the source of the $\zeta_3^2$ in $\Gc$ that the octagon must cancel.

Combining \eqref{eq:epsBES} with the definition \eqref{eq:qchannel} of the recoil-dressed 
channel energy, and absorbing the recoil into the first charge as in \eqref{eq:Kj}, we define the channel charges
\begin{equation}
\mathcal K_j\equiv\sum_{b\in s}K_j^{(b)}=\sum_{b\in s}\Big[\sum_{i\in b}\kappa_j(u_i^{(b)})-\delta_{j,1}\,g\,l_b\Big]=\sum_{b\in s}\sum_{i\in b}\kappa_j(u_i^{(b)})-\delta_{j,1}\,g\,l ,
\label{eq:Kchannel}
\end{equation}
we obtain the central formula
\begin{equation}
Q=\sum_{j\ge1}r_j\,\mathcal K_j+N_s\big(\Gc\gamma_{\rm E}+\tfrac12\Gv\big)
\, ,\qquad 
r_j\equiv-4g\,R_j
\, ,
\label{eq:qdef}
\end{equation}
with $N_s$ the number of holes in the channel and $K_j^{(b)}$ the charges \eqref{eq:Kj} of bridge $b$. The constant term does not affect 
covariances, and hence the double logarithms, but it contributes to the mean of $Q$ and thus to the single logarithms discussed in 
Sect.~\ref{sec:single}. Here $b$ runs over the bridges of the $s$ channel and $i$ over the holes of bridge $b$; the $t$-channel 
$\bar Q=\sum_jr_j\bar{\mathcal K}_j$ is analogous, with the $t$-channel recoil $\bar l$. The recoil enters with $-g$ because 
$r_1\cdot(-g\,l)=4g^2R_1l=\Gc l$. In matrix notation, $Q=r^T\mathcal K$. To lighten notation, we write $K$ for the channel vector 
$\mathcal K$ from Sect.~\ref{sec:twochannel} onward.

\subsection{Means: bulk and boundary}
\label{sec:means}

The means of the hole gas enter the single logarithms (Sect.~\ref{sec:single}). We now show that they have a simple structure. Deep inside 
the gas, each hole contributes the same amount to the mean of a linear statistic, its \emph{bulk density}: the average of the one-hole function 
$f(u)$ over a hole far from the edges of the rapidity distribution. A gas of $N$ holes thus contributes $N$ such \emph{bulk units}. The holes 
near the edges of the distribution contribute differently; their net effect, the \emph{boundary} term, turns out to be exactly one more bulk unit. 
The means are Born averages \eqref{eq:Bornavg}, as everywhere in this section.

On the plateau, for every $n\ge1$,
\begin{equation}
\Big\langle\sum_i\psi^{(n)}_i\Big\rangle_0=(N+1)\,F_0(\Psi_n),\qquad F_0(\Psi_n)=(-1)^{n+1}\,n!\,\zeta(n+1).
\label{eq:Nplus1}
\end{equation}
we find the ``$N+1$'' structure of these averages. Examples include
\begin{align*}
\Big\langle\sum_i\sech^2\pi u_i\Big\rangle_0
&
=\frac{N+1}3
\, ,\\
\Big\langle\sum_i\psi^{(2)}\Big\rangle_0
&
=
-2\zeta_3(N+1)
\, , \\
\Big\langle\sum_i\psi^{(4)}\Big\rangle_0
&
=-24\zeta_5(N+1)
\, . 
\end{align*}
The first is exact, from the Toeplitz matrix ($\langle P_2\rangle_0=\frac{2N-1}3$); we verified all of them to 40 digits for $n\le6$ and $N\le12$. 
The digamma statistic itself gives $\langle E\rangle_0=-H_N$, which is cancelled by the recoil mean.

The \emph{bulk density} of a statistic with cosine transform $\hat f$ is $F_0(f)=\int_0^\infty dt\,\hat f(t)\,e^{-t/2}$. For the Bessel charges we define
\begin{equation}
\phi_j\equiv\int_0^\infty\frac{dt}t\,\frac{\mathsf J_j(2gt)-\delta_{j,1}\,gt}{\e^t-1},\qquad j\ge1 .
\label{eq:phi}
\end{equation}
For $j\ge2$, $\phi_j=F_0(\kappa_j)$. For $j=1$, the subtraction regularizes the logarithmic divergence of the integral at small $t$; it differs from 
$F_0(\kappa_1)$, with the regularization of \eqref{eq:kappa}, by a term linear in $g$. Equation \eqref{eq:Nplus1} says that each heavy bridge 
carries $N$ bulk units plus a \emph{boundary} term worth exactly one bulk unit. These densities reappear in Sect.~\ref{sec:single} as the 
inhomogeneous term of the flux-tube equation for $\Gv$.

\subsection{Polygamma sector}
\label{sec:polysummary}

The statistics $E$ and $\Psi_{2m}$ are not polynomials in $\tau$, so the argument of Sect.~\ref{sec:plateau} does not apply to them directly. 
Nevertheless, all our numerical evidence indicates that they share the properties of polynomial statistics. Their analytic status is as follows.
\begin{itemize}
\item \emph{Proven.} The dual biorthogonal polynomials are $q_j(a)=\frac1\pi{\rm Im}(a+\frac{i\pi}2)^{j+1}$. Every matrix element of a 
statistic between biorthogonal polynomials has a closed integral form. Multiplication by any statistic $g$ acts in this basis as 
$W^{-1}g(s)W$, with $W=\sin(\frac\pi2\partial_s)$. For polygamma statistics, this gives an explicit decomposition into a Toeplitz part and 
a non-Toeplitz part (App.~\ref{sec:polygamma}).
\item \emph{Derived from this decomposition.} The covariances of a polygamma statistic with a polynomial one obey \eqref{eq:hankel}.
\item \emph{Verified numerically, not proven.} The covariances of two polygamma statistics, including $\Var_0(\hat\Psi_0)$, obey 
\eqref{eq:hankel} to 40 digits and are exactly $N$-independent on the plateau. An analytical proof of this statement is lacking. It requires 
evaluating the finite-$N$ covariance for a product of two polygammas, whose matrix is not covered by the decomposition above 
(App.~\ref{sec:polygamma}).
\end{itemize}

\section{Loop dressing of holes}
\label{sec:dressing}

So far the holes were weighted with the Born measure and form factor. In this section, we include their loop corrections, which we call the 
dressing. We proceed in four steps. First, we recall the perturbative measure and form factor of \cite{Belitsky:2026flux} and define the 
dressing $\Theta_N$ of the hole weight (Sect.~\ref{sec:pertdata}). Second, we show that, owing to the Gaussian plateau, the octagon is 
sensitive to only a tiny part of the two-loop dressing (Sect.~\ref{sec:windowsees}). Third, we demonstrate that a dressing quadratic in the 
Bessel charges acts on the hole gas in closed form (Sect.~\ref{sec:tilts}). Finally, we formulate the conjectured all-order dressing at the 
octagon tilt, together with an all-order ansatz for the full measure and form factor (Sect.~\ref{sec:allorders}).

\subsection{The perturbative measure and form factor}
\label{sec:pertdata}
We first recall the perturbative measure and form factor of \cite{Belitsky:2026flux} and express their effect on the hole gas through a 
dressing function of the hole rapidities.

The weight \eqref{eq:WNbridge} of a bridge with $N$ holes was demonstrated to factorize in Ref.\ \cite{Belitsky:2026flux}, reflecting
integrability of the flux-tube physics,
\begin{equation}
W_N(u_1,\dots,u_N)=\frac1{Z_N}\prod_{i=1}^N\mu(u_i)\prod_{1\le i<j\le N}F(u_i,u_j)
\, ,
\label{eq:WN}
\end{equation}
The one-hole measure $\mu$ and the pair form factor $F$ are expanded in perturbative series as
\begin{equation}
\mu=\mu_1+g^2\mu_2+g^4\mu_3+\dots,\qquad F=F_1+g^2F_2+g^4F_3+\dots
\label{eq:muFexp}
\end{equation}
At $g=0$, $W_N$ reduces to the Born weight $W_N^{\rm Born}$ of \eqref{eq:PNborn}. The ratio of the two defines the \emph{dressing} 
$\Theta_N$ of the $N$ holes:
\begin{equation}
W_N/W_N^{\rm Born}
=
{\rm const}
\e^{\Theta_N}
\label{eq:Xn}
\end{equation}
with
\begin{align}
\Theta_N = \sum_{L = 1}^\infty g^{2L} \Theta_{N,L} 
\, ,
\end{align}
where the constant (normalization) does not affect cumulants, so we will set it to one. Expanding \eqref{eq:WN} with \eqref{eq:muFexp}
we find at the lowest two orders
\begin{equation}
\Theta_{N,1}
=
\sum_i\frac{\mu_2}{\mu_1}+\sum_{i<j}\frac{F_2}{F_1},\qquad
\Theta_{N,2}
=
\sum_i\Big[\frac{\mu_3}{\mu_1}-\frac12\Big(\frac{\mu_2}{\mu_1}\Big)^2\Big]+\sum_{i<j}\Big[\frac{F_3}{F_1}-\frac12\Big(\frac{F_2}{F_1}\Big)^2\Big].
\label{eq:X12}
\end{equation}

Perturbative data from correlators of Ref.\ \cite{Chicherin:2015edu} were used to reverse-engineer the flux-tube coupling to the null frame.
To write these findings concisely, we introduce\footnote{These $\sigma$, $\tau$ are not the R-symmetry cross ratios of Sect.~\ref{sec:polarized}.}
\begin{align}
\sigma=\sech^2\pi u
\, , \qquad
\tau=\tanh\pi u
\, ,
\end{align}
as in Sect.~\ref{sec:born}. Then \cite{Belitsky:2026flux},
\begin{align}
\frac{\mu_2}{\mu_1}
&
=\pi^2(2-3\sigma)
\, , \\
\frac{\mu_3}{\mu_1}
&
=\pi^4\big[\alpha_1\sigma^2+\alpha_2(2\sigma-\sigma^2)+\alpha_3(8-8\sigma+\sigma^2)\big]
\, , \nonumber
\end{align}
and 
\begin{align}
\frac{F_2}{F_1}
&
=\pi^2\Big[\tfrac23-\sigma_1-\sigma_2+2\tau_1\tau_2\Big]
\, , \\
\frac{F_3}{F_1}
&=\pi^4\Big[-\tfrac{28}{15}+2(\sigma_1^2+\sigma_2^2)+\beta_4\tau_1\tau_2-4(\sigma_1+\sigma_2)\tau_1\tau_2+4\tau_1^2\tau_2^2\Big]
\, , \nonumber
\end{align}
with known rational coefficients $\alpha_3=-\tfrac{\alpha_1}6-\tfrac{\alpha_2}4$ and $\alpha_1=\frac{329}{60}$, $\alpha_2=-\frac{391}{90}$ 
and $\beta_4=\frac7{15}$.

\subsection{What octagon sees of two-loop dressing}
\label{sec:windowsees}

The window property of the previous section has a striking consequence. In the plateau ensemble, the only non-vanishing joint cumulants of 
$E$ with polynomial charges \re{eq:Pk} are the covariances $\Cov_0(E,P_{2k})$. A dressing term therefore influences the octagon only through 
its two-body part that is quadratic in even power sums.

To clarify the above nomenclature, let us offer a comment. We split the log-weight $\log W_N=\sum_i\log\mu(u_i)+\sum_{i<j}\log F(u_i,u_j)$ into 
\emph{one-body} terms, which are linear statistics $\sum_if(u_i)$, and \emph{two-body} terms, which are products $\sum_{i<j}a(u_i)\,b(u_j)$ and 
hence quadratic in linear statistics. The measure contributes only one-body terms. The form factor contributes both: e.g., $a(u_i)+a(u_j)$ in $\log F$ 
gives $\sum_{i<j}[a(u_i)+a(u_j)]=(N-1)\sum_ia(u_i)$, which is one-body, while $\sigma_i\sigma_j$ is two-body, 
$\sum_{i<j}\sigma_i\sigma_j=\frac12\big[(\sum_i\sigma_i)^2-\sum_i\sigma_i^2\big]$. On the plateau, a one-body term of the dressing affects 
variances and covariances only through third Born cumulants, such as $\langle\!\langle E,E,X_f\rangle\!\rangle_0$, which vanish. Only the 
two-body terms contribute, through products of Born covariances.

Through six loops, the octagon uses the two-loop dressing only through two quantities, the dressed variance $\Var(E)$ and the dressed covariance $\Cov(E,P_2)$ (App.~\ref{sec:checks}). The following table shows how the two-loop dressing $\Theta_{N,2}$ of \eqref{eq:X12} modifies them at $O(g^4)$, i.e., beyond their Born values. Each line corresponds to one part of $\Theta_{N,2}$:
\begin{itemize}
\item the first line is the square $\frac12\Theta_{N,1}^2$ of the one-loop dressing, which appears when the weight $\e^{\Theta_N}$ is expanded to second order;
\item the second line collects all one-body terms, in particular the two-loop measure $\mu_3$, for any values of its parameters $\alpha_{1,2}$;
\item the third and fourth lines are the two-body parts of the two-loop form factor: the term $F_3/F_1$ and the term $-\frac12(F_2/F_1)^2$ produced by expanding $\log F$ to second order.
\end{itemize}
We computed the entries at $N=6$ to 34 digits; they are independent of $N$ on the plateau.
\begin{center}
\begin{tabular}{lll}
\toprule
source & $\Var(E)\big|_{g^4}$ & $\Cov(E,P_2)\big|_{g^4}$\\
\midrule
$\frac12\Theta_{N,1}^2$ & $0$ & $0$\\
one-body terms (measure $\mu_3$, any $\alpha_{1,2}$) & $0$ & $0$\\
two-body part of $F_3$ & $16\zeta_3^2$ & $\frac{16}{15}\pi^2\zeta_3$\\
two-body part of $-\frac12(F_2/F_1)^2$ & $-12\zeta_3^2$ & $-\frac45\pi^2\zeta_3$\\
\midrule
total & $4\zeta_3^2$ & $\frac4{15}\pi^2\zeta_3$\\
\bottomrule
\end{tabular}
\end{center}
Within $F_3$, every two-body monomial except $\tau_i^2\tau_j^2$ contributes exactly zero, e.g., $\tau_i\tau_j$ (i.e., $\beta_4$) and 
$\tau_i^3\tau_j+\tau_i\tau_j^3$; the one-body monomials $\tau_i^2+\tau_j^2$, $\tau_i^4+\tau_j^4$ and constants contribute nothing, as 
all one-body terms. The reason is simple: $\sum_{i<j}\tau_i^2\tau_j^2=\frac12(P_2^2-P_4)$ acts through $\Cov_0(E,P_2)^2$ and 
$\Cov_0(E,P_2)\Var_0(P_2)$, with $\Cov_0(E,P_2)=\frac{2\zeta_3}{\pi^2}$ and $\Var_0(P_2)=\frac2{15}$, while all other structures 
produce vanishing higher cumulants.

The above loop counting goes as follows. The hole covariances enter the null-limit coefficients multiplied by two energy factors, each at least of 
order $g^2$, cf.\ \eqref{eq:c20budget}. A correction of order $g^{2L}$ to the weight therefore first contributes to $c_{20}$ and $c_{11}$ at $L+2$ loops. 
The two-loop dressing $\Theta_{N,2}$ ($L=2$) thus enters from four loops on. Through six loops, it enters only through the corrections to $\Var(E)$ 
and $\Cov(E,P_2)$ listed above, multiplied by energy factors of order $g^4$, $g^6$ and $g^8$. As a consequence, through six loops, the octagon 
depends on the two-loop measure and form factor only through \emph{one} number: the coefficient $\pi^4$ of $\sech^2\pi u_i\,\sech^2\pi u_j$ in 
the two-body part of the log-weight. The parameters $\alpha_{1,2}$ and $\beta_4$, and the $\tau\tau$ and $\sigma\tau\tau$ structures, are invisible.

\subsection{Gaussian tilts}
\label{sec:tilts}

Because the plateau ensemble is Gaussian, a dressing that is quadratic in the collective charges \eqref{eq:Kj} of a bridge acts in closed form. By this we mean that the dressed means and covariances of all linear statistics follow from the Born ones by an exact Gaussian integration, without any expansion in the coupling: they are given by explicit matrix formulas, Eqs.~\eqref{eq:tilt} and \eqref{eq:tiltmean} below. Let 
us consider the dressed weight
\begin{equation}
W_N=W_N^{\rm Born}\,\e^{\Theta_N},\qquad \Theta_N=\tfrac12K^T\mathbb L K+\eta^TK ,
\label{eq:quadtilt}
\end{equation}
with a matrix $\mathbb L$ and a source vector $\eta$, and denote averages with this weight, as everywhere, by $\langle\cdots\rangle$, $\Cov$, $\Var$ without a label, the Born ones carrying the label $0$. Let
\begin{equation}
\mathbb C_0\equiv\Cov_0(K,K)=\tfrac12\mathbb I,\qquad k_0\equiv\langle K\rangle_0 ,
\label{eq:C0}
\end{equation}
be the Born covariance and Born mean of the charges, Eqs.~\eqref{eq:CovKI} and \eqref{eq:Nplus1}. Both depend on $g$, because the 
charges themselves do, Eq.~\eqref{eq:kappa}; the weight is the Born one. Then
\begin{align}
\Cov(A,B)&=\Cov_0(A,B)+\Cov_0(A,K)\,\mathbb L\,(1-\mathbb C_0\mathbb L)^{-1}\,\Cov_0(K,B),
\label{eq:tilt}\\
\langle K\rangle&=(1-\mathbb C_0\mathbb L)^{-1}\big(k_0+\mathbb C_0\eta\big).
\label{eq:tiltmean}
\end{align}
For the single charge $K_2$ of \eqref{eq:Kj} with $\mathbb L=16$, \eqref{eq:tilt} reproduces every dressed cumulant of the previous 
subsection, with $P_2$ the power sum \eqref{eq:Pk}:
\begin{itemize}
\item $\Var(E)|_{g^4}=16\Cov_0(E,K_2)^2=16\cdot\frac{\zeta_3^2}4g^4$, since $\Cov_0(E,K_2)=-\frac{\zeta_3}2g^2$;
\item $\Cov(E,P_2)|_{g^4}=\frac4{15}\pi^2\zeta_3$;
\item $\Cov(\Psi_2,P_2)|_{g^4}=\frac{16}5\pi^2\zeta_5$ and $\Cov(E,\Psi_2)|_{g^4}=48\zeta_3\zeta_5$, both computed independently 
from $\Theta_{N,2}$ built from the data of Ref.~\cite{Belitsky:2026flux}.
\end{itemize}

\subsection{Hole sector at all orders}
\label{sec:allorders}

We now state the dressing in all-order form. It is convenient to collect the even charges and the corresponding block of the flux-tube kernel. We 
note that the former are random variables of the hole gas while the latter is a deterministic matrix:
\begin{equation}
K_{\rm e}\equiv\begin{pmatrix}K_2\\K_4\\K_6\\\vdots\end{pmatrix},\qquad
\K_{\rm ee}\equiv\big(\K_{jk}\big)_{j,k\in\{2,4,6,\dots\}},\qquad
\mathbb Q_{\rm e}\equiv\diag(2,4,6,\dots),\qquad
\phi_{\rm e}\equiv\begin{pmatrix}\phi_2\\\phi_4\\\vdots\end{pmatrix}.
\label{eq:evendefs}
\end{equation}
The index sets coincide: the $j$-th entry of $K_{\rm e}$ is the charge \eqref{eq:Kj} whose single-hole version $\kappa_j$ is built from $\mathsf J_j$, 
and $\K_{jk}$ is built from $\mathsf J_j\mathsf J_k$ \eqref{eq:BESkernel}. We define the \emph{hole tilt matrix} by the equation
\begin{equation}
\mathbb L\equiv8\,\mathbb Q_{\rm e}\big(1+c\,\K_{\rm ee}\big)^{-1},\qquad c=2 .
\label{eq:Lambda}
\end{equation}

Our all-order statement concerns only the part of the dressing \eqref{eq:Xn} the octagon is sensitive to. By Sect.~\ref{sec:born}, these are the 
terms that remain quadratic in the even charges after all window cancellations. We conjecture
\begin{equation}
\Theta_N\simeq\tfrac12\,(K_{\rm e}-N\phi_{\rm e})^T\,\mathbb L\,(K_{\rm e}-N\phi_{\rm e})
\label{eq:holetilt}
\end{equation}
per heavy bridge. Here $\simeq$ means equality up to terms that do not contribute to the octagon double logarithms: one-body terms, odd-sector 
terms and constants. These terms are \emph{not} determined in the present paper, except for the leading sources discussed below.
\begin{itemize}
\item \emph{Relation to $\Theta_{N,1}$, $\Theta_{N,2}$.} Since $K_2=O(g^2)$, \eqref{eq:holetilt} starts at $g^4$ and does not see the 
octagon-invisible $\Theta_{N,1}$. At $g^4$, $\frac12\mathbb L_{22}K_2^2=8K_2^2$ with $K_2=\frac{\pi^2g^2}4\sum_i\sigma_i$ gives 
$\pi^4\sum_{i<j}\sigma_i\sigma_j$ plus one-body terms. This is exactly the octagon-relevant two-body term of $\Theta_{N,2}$ identified 
above. At $g^6$ and beyond, \eqref{eq:holetilt} is a prediction for the octagon-relevant parts of $\Theta_{N,3},\Theta_{N,4},\dots$, i.e., 
of $\mu_4,F_4,\dots$.
\item \emph{The tilt.} $c=2$ is the octagon tilt (block-diagonal kernel, doubled, $\alpha=0$ in the language of \cite{Basso:2020xts}). 
Perturbatively it is selected by one coefficient of the six-loop heavy-bridge variance (App.~\ref{sec:checks}). In Sect.~\ref{sec:exact} it 
is \emph{derived} that the octagon identities close only for $c=2$.
\item \emph{The bulk subtraction.} $N\phi_{\rm e}$ keeps means finite on the plateau (Sect.~\ref{sec:single}). It does not affect covariances.
\end{itemize}

It is now straightforward to find the dressed covariance at $c=2$. Per bridge, $\mathbb C_0=\frac12\mathbb I$ and 
$\K_{\rm ee}=2\mathbb I_{\rm ee}\mathbb Q_{\rm e}$, so $\mathbb L=8(\mathbb Q_{\rm e}^{-1}+2c \, \mathbb I_{\rm ee})^{-1}$. 
For $c=2$, and only then, the dressed covariance of the even charges simplifies completely:
\begin{equation}
\Cov(K_{\rm e},K_{\rm e})=\Big[2\mathbb I^{-1}-8\big(\mathbb Q_{\rm e}^{-1}+4\mathbb I\big)^{-1}\Big]^{-1}=\tfrac12\mathbb I
+2\,\mathbb I\mathbb Q_{\rm e} \mathbb I .
\end{equation}
This is easy to demonstrate: with $\mathbb A=4\mathbb I$, $2\mathbb I^{-1}-8(\mathbb Q_{\rm e}^{-1}+\mathbb A)^{-1}
=8\mathbb A^{-1}\mathbb Q_{\rm e}^{-1}(\mathbb Q_{\rm e}^{-1}+\mathbb A)^{-1}$.

For completeness, we record an all-order ansatz for $\mu$ and $F$ that reproduces \emph{every} coefficient of the one- and two-loop dressing 
of Ref.~\cite{Belitsky:2026flux} and contains \eqref{eq:holetilt}. It uses the Bessel-sourced charges of one hole in both parity families,
\begin{equation}
v_j(u)\equiv\int_0^\infty\frac{dt}t\,\mathsf J_j(2gt)\,\frac{\e^{t/2}}{\e^t-1}
\times
\begin{cases}\cos(ut),&j\ \text{even}\ (v_j=\kappa_j),\\[2pt] \sin(ut),&j\ \text{odd},\end{cases}
\label{eq:vj}
\end{equation}
the even ``source'' combination 
\begin{equation}
\omega(u)\equiv\sum_{m\ge1}v_{2m}(u)=\frac12\int_0^\infty\frac{dt}t\,\big[1-\mathsf J_0(2gt)\big]\frac{\e^{t/2}\cos ut}{\e^t-1},
\label{eq:wdef}
\end{equation}
and the \emph{even flux-tube bilinear}, i.e., the two-hole form of \eqref{eq:holetilt},
\begin{equation}
\mathfrak B(u_1,u_2)\equiv\kappa_{\rm e}(u_1)^T\,\mathbb L\,\kappa_{\rm e}(u_2),\qquad \kappa_{\rm e}(u)\equiv\big(\kappa_2(u),\kappa_4(u),\dots\big)^T,
\label{eq:evenbil}
\end{equation}
so that 
\begin{align}
\sum_{i<j}\mathfrak B(u_i,u_j)+\frac12\sum_i\mathfrak B(u_i,u_i)=\frac12K_{\rm e}^T\mathbb L K_{\rm e}
\, .
\end{align}
The ansatz then reads
\begin{align}
\log\frac{F(u_1,u_2)}{F_1(u_1,u_2)}&=\mathfrak B(u_1,u_2)+C_{\rm o} G\,v_1(u_1)v_1(u_2)+\eta_F\,[\omega(u_1)+\omega(u_2)]+f_0,\nonumber\\
\log\frac{\mu(u)}{\mu_1(u)}&=\tfrac12\,\mathfrak B(u,u)+\tfrac12 C_{\rm o} G\,v_1(u)^2+\eta_\mu\,\omega(u)+c_0,
\label{eq:fullansatz}
\end{align}
with the odd-sector factor defined by
\begin{equation}
G\equiv\big[(1+c\,\K)^{-1}\big]_{11},\qquad C_{\rm o}=8\big(1+\hat d\,\pi^2g^2+\dots\big).
\end{equation}
Matching Ref.~\cite{Belitsky:2026flux} at one and two loops fixes the coefficients uniquely:
\begin{equation}
\eta_F=-4-\tfrac43\pi^2g^2+\dots,\qquad \eta_\mu=-8+\big(2\beta_4-\tfrac{44}{15}\big)\pi^2g^2+\dots,\qquad \hat d=\tfrac{\beta_4}2+\tfrac c3-\tfrac23,
\label{eq:sources}
\end{equation}
together with constants $f_0$, $c_0$. The $\sigma_1\sigma_2$ and $\sigma\tau\tau$ coefficients at two loops are \emph{predicted}.

Let us summarize the status of various terms in our conjecture in one table.
\begin{center}
\begin{tabular}{p{4.0cm}p{4.2cm}p{6.2cm}}
\toprule
term & known to & role for the octagon\\
\midrule
$\mathfrak B$ with $\mathbb L$, $c=2$ & all orders \phantom{spaaaaaaace} (conjectured form) & \emph{fixed by the octagon}: $c_{20}$ through 8 loops, and the antisymmetric 
identity of Sect.~\ref{sec:exact}\\
odd sector $C_{\rm o} G\,v_1v_1$ & form all-order; \phantom{spaaace} $C_{\rm o}$ through $g^2$ & invisible to the octagon (parity); absorbs $\beta_4$\\
sources $\eta_F$, $\eta_\mu$ & through $g^2$ & invisible to the double logarithms. The combination $\eta_\mu+(N-1)\eta_F=-4(N+1)$ and the 
bulk part of $\eta_F$ enter the single logarithms and are used in Sect.~\ref{sec:single}. The combination $\eta_\mu-2\eta_F$ enters only from 
five loops and is not determined in this paper\\
constants $f_0$, $c_0$ & through $g^2$ & normalization; invisible\\
\bottomrule
\end{tabular}
\end{center}
In particular, the octagon constrains the hole sector only through $\mathbb L$, to all orders, and through the $N+1$ structure of the leading sources.

The terms of \eqref{eq:fullansatz} that are linear in the source function $\omega$ act on the hole gas as a linear tilt. To see this, collect them in the 
log-weight $\log W_N=\sum_i\log\mu(u_i)+\sum_{i<j}\log F(u_i,u_j)$. Each hole appears once in the one-body sum and in $N-1$ pairs, so
\begin{equation}
\eta_\mu\sum_i\omega(u_i)+\eta_F\sum_{i<j}\big[\omega(u_i)+\omega(u_j)\big]=\big[\eta_\mu+(N-1)\eta_F\big]\sum_i\omega(u_i).
\end{equation}
By \eqref{eq:wdef} and \eqref{eq:Kj}, $\sum_i\omega(u_i)=\sum_{m\ge1}K_{2m}$ is the sum of the even charges of the bridge. The source terms 
are therefore a tilt $\eta^TK$, as in \eqref{eq:quadtilt}, with the same coefficient $\eta_{2m}=\eta_\mu+(N-1)\eta_F$ on every even charge. At one 
loop, $\eta_\mu=-8$ and $\eta_F=-4$ give
\begin{equation}
\eta_\mu+(N-1)\eta_F=-8-4(N-1)=-4(N+1).
\end{equation}
This is the same $N+1$ as in the Born means \eqref{eq:Nplus1}: the source counts $N$ bulk units plus one boundary unit.

The tilt can be checked against the one-loop data of Ref.~\cite{Belitsky:2026flux}. By \eqref{eq:tiltmean}, to first order it shifts the mean of a statistic 
$A$ by $\Cov_0(A,K)\,\eta$. At order $g^2$ only $K_2=\frac{\pi^2g^2}4\sum_i\sigma_i=\frac{\pi^2g^2}4(N-P_2)$ contributes, with 
$\Cov_0(P_2,K_2)=-\frac{\pi^2g^2}4\Var_0(P_2)=-\frac{\pi^2g^2}{4}\cdot\frac2{15}$. Hence
\begin{equation}
\delta\langle P_2\rangle=\langle P_2\rangle-\langle P_2\rangle_0=-4(N+1)\,\Cov_0(P_2,K_2)=\frac{2\pi^2}{15}(N+1)\,g^2,
\end{equation}
which is exactly the dressed mean computed directly from the one-loop measure and form factor of Ref.~\cite{Belitsky:2026flux}.

Finally, the $g^2$ correction to $\eta_F$ is also accounted for by the hole tilt. Expanding \eqref{eq:holetilt}, the bulk subtraction produces the 
linear term $-N\,\phi_{\rm e}^T\mathbb L K_{\rm e}$. Its $K_2$ component is $-N\mathbb L_{22}\phi_2K_2$, with $\mathbb L_{22}=16+O(g^2)$ 
and $\phi_2=\frac{\pi^2g^2}{12}+O(g^4)$, i.e., a coefficient $-\frac43\pi^2g^2N$ on $K_2$. In the ansatz, the same coefficient arises from the 
$g^2$ term of $\eta_F$, which multiplies $N-1\simeq N$ pairs. The two agree at large $N$.

\section{Two heavy channels}
\label{sec:twochannel}

With the single-bridge ensemble in hand, we now turn to the octagon itself, in which both OPE channels carry heavy bridges. In this section, 
we first show that the two channels cannot be statistically independent: independent channels fail to reproduce the octagon 
(Sect.~\ref{sec:mustcorrelate}). We then formulate the Gaussian coupling of the two channels compatible with the plateau, and recast the 
octagon targets as two identities for the variances of the symmetric and antisymmetric energy modes (Sect.~\ref{sec:twochannelgauss}).

\subsection{Why the channels must be correlated}
\label{sec:mustcorrelate}

In the octagon, both channels carry heavy bridges. If the hole ensembles of the two channels were independent ($w=1$), the only correlation 
between $Q$ and $\bar Q$ in \eqref{eq:T0} would come from the bilinears $-Q\bar Q/(2\Gc)$ and $+\Gamma\bar\Gamma/(2\Gc)$. To first order,
\begin{equation}
\Cov_{T_0}(Q,\bar Q)=-\frac1{2\Gc}\Big[\Var(Q)\Var(\bar Q)-\Cov(Q,\Gamma)\Cov(\bar Q,\bar\Gamma)\Big]+\dots
\end{equation}
This fails in two ways:
\begin{itemize}
\item the $+\Gamma\bar\Gamma/(2\Gc)$ term makes $c_{11}$ depend on the bridge lengths at leading power;
\item already at four loops the double logarithm is not of uniform transcendentality.
\end{itemize}
The first failure is cured by factorizing the weight as
\begin{equation}
w=\exp\Big(\! -\frac{\Gamma\bar\Gamma}{2\Gc}\Big)\,w' ,
\label{eq:wfactor}
\end{equation}
where the first factor cancels the second bilinear exactly, and $w'$ is a residual coupling of the hole charges, given explicitly in Eq.~\eqref{eq:wprime} 
below. This leaves
\begin{equation}
T_0=-\frac{Q\bar Q}{2\Gc}-\tfrac12\Gv(\bar l+l)+\log w'
\, .
\end{equation}
The bilinear $-Q\bar Q/(2\Gc)$ then couples the recoil-dressed energies of the two channels with strength $1/(2\Gc)$, and $w'$ must do the 
rest. In particular, it must remove from $c_{11}$ the odd--even mixing of the flux-tube kernel, which is responsible for the odd zeta values of $\Gc$.

\subsection{Two-channel Gaussian}
\label{sec:twochannelgauss}

In this subsection, we recast the octagon targets as conditions on a single unknown matrix. The idea is simple. On the plateau, the charges of 
each channel are Gaussian random variables with a covariance we already know. The tilt $\e^{T_0}$, which couples the two channels, is the 
exponential of a bilinear form in the charges of the two channels. Hence the charges of the two channels are \emph{jointly} Gaussian in the 
tilted ensemble, and all we need to know is their joint covariance or, equivalently, its inverse. The unknown is the matrix that couples the 
charges of the two channels. Expressing the variances of the energy modes through it turns the octagon targets into two matrix identities. We 
proceed in four steps.

\emph{Step 1: one channel.} On the plateau, the charges $K=(K_1,K_2,\dots)$ of a channel, defined in \eqref{eq:qdef}, are Gaussian; 
the recoil is included in $K_1$. Each of the two bridges has the Born covariance $\frac12\mathbb I$ (Sect.~\ref{sec:born}), dressed by the 
hole tilt \eqref{eq:holetilt}, which turns it into $(2\mathbb I^{-1}-\mathbb L)^{-1}$. The two bridges are independent, so their covariances add, 
and the dressed (untilted) covariance $\mathbb C$ of the channel and its inverse, the \emph{precision} $\mathbb A$, are
\begin{equation}
\mathbb C\equiv\Cov(K,K)=\big(\mathbb I^{-1}-\tfrac12\mathbb L\big)^{-1},\qquad \mathbb A\equiv\mathbb C^{-1}=\mathbb I^{-1}-\tfrac12\mathbb L ,
\label{eq:Achannel}
\end{equation}
with $\mathbb L$ acting on the even block. The probability density of the charges of one channel is therefore 
$\propto\exp\big[-\frac12(K-k)^T\mathbb A(K-k)\big]$, with $k=\langle K\rangle$. The recoil-dressed energy of the channel is the linear 
combination $Q=r^TK$, $r=-4gR$, Eq.~\eqref{eq:qdef}.

\emph{Step 2: the coupling of the two channels.} By \eqref{eq:T0}, the two channels are coupled through the Sudakov bilinear 
$-Q\bar Q/(2\Gc)$ and the residual weight $w'$. We collect both into a single bilinear form in the charges, and \emph{define} the 
cross-channel coupling matrix $\mathbb M$ by
\begin{equation}
-\frac{Q\bar Q}{2\Gc}+\log w'\equiv-K^T\,\mathbb M\,\bar K .
\label{eq:Mdef}
\end{equation}
The Sudakov bilinear contributes $rr^T/(2\Gc)=2RR^T/R_1$ to $\mathbb M$, and the residual weight contributes the rest:
\begin{equation}
w'=\exp\Big[-K^T\Big(\mathbb M-\frac{rr^T}{2\Gc}\Big)\bar K\Big].
\label{eq:wprime}
\end{equation}
The matrix $\mathbb M$ is the single unknown of the two-channel problem. It is determined in Sect.~\ref{sec:exact}, Eq.~\eqref{eq:Mexact}; 
together with \eqref{eq:wfactor}, this fixes the weight $w$ completely.

\emph{Step 3: the joint precision.} Multiplying the Gaussian densities of the two channels by the tilt $\e^{T_0}$, the joint density of 
$(K,\bar K)$ in the tilted ensemble is again Gaussian,
\begin{equation}
P_{T_0}(K,\bar K)\propto\exp\Big[-\frac12\begin{pmatrix}K\\\bar K\end{pmatrix}^T\!\mathbb T\begin{pmatrix}K\\\bar K\end{pmatrix}+\dots\Big],\qquad
\mathbb T\equiv\begin{pmatrix}\mathbb A&\mathbb M\\\mathbb M&\mathbb A\end{pmatrix},
\label{eq:jointprecision}
\end{equation}
where the dots stand for terms linear in the charges, which only shift the means. The matrix $\mathbb T$ is the \emph{joint precision}: 
the inverse of the joint covariance matrix of the charges of the two channels in the tilted ensemble, 
$\mathbb T=\big[\Cov_{T_0}\big((K,\bar K),(K,\bar K)\big)\big]^{-1}$. Its diagonal blocks are the single-channel precisions 
\eqref{eq:Achannel}, and its off-diagonal blocks are the coupling \eqref{eq:Mdef}.

\emph{Step 4: modes.} Since the two channels are identical, $\mathbb T$ is block-diagonalized by the symmetric and antisymmetric 
combinations $K_\pm=(K\pm\bar K)/\sqrt2$. They are independent in the tilted ensemble, with precisions $\mathbb A\pm\mathbb M$. The 
energy modes are $Q_\pm=r^TK_\pm$, so
\begin{equation}
\Var_{T_0}(Q_\pm)=r^T(\mathbb A\pm \mathbb M)^{-1}r .
\end{equation}
With $\Gc=4g^2G_{\rm cusp}$ and $\Go=4g^2G_{\rm oct}$, the octagon targets \eqref{eq:modetargets} become two identities for 
the unknown $\mathbb M$:
\begin{equation}
r^T(\mathbb A+\mathbb M)^{-1}r=8g^2(G_{\rm cusp}-G_{\rm oct}),\qquad r^T(\mathbb A-\mathbb M)^{-1}r=8g^2(1-G_{\rm cusp}).
\label{eq:twoidentities}
\end{equation}
These are two scalar conditions on the cross-channel coupling $\mathbb M$. The problem of ``how the octagon emerges'' is now well 
posed: find a natural $\mathbb M$, built from the flux-tube kernel, that satisfies both.

\section{Exact solution}
\label{sec:exact}

In this section, we solve the two-channel problem exactly. We first give the cross-channel coupling that satisfies both mode 
identities at any coupling (Sect.~\ref{sec:crosscoupling}); this is the central result of the paper. We then describe the structure 
of the coupling (Sect.~\ref{sec:couplinglooks}), relate it to the mirror S-matrix of GKP excitations (Sect.~\ref{sec:wSmatrix}), and 
ask how much of the interaction can be attributed to a single channel (Sect.~\ref{sec:regge}). Finally, we turn to the constant 
term of the octagon (Sect.~\ref{sec:constant}). We only state results in the body of the paper; corresponding proofs are collected 
in App.~\ref{app:exactproofs}.

\subsection{Cross-channel coupling}
\label{sec:crosscoupling}

The two-channel problem of Sect.~\ref{sec:twochannel} has an exact solution. Let 
\begin{align}
\mathbb Q=\diag(j)
\, ,
\end{align} 
with its even block sibling $\mathbb Q_{\rm e}$ as in \eqref{eq:evendefs}, $\mathbb D$ and $\mathbb L$ as in Eqs.\ 
\re{eq:Dkernel} and \re{eq:Lambda}, respectively. We propose the cross-channel coupling in the form
\begin{equation}
\mathbb M=\tfrac12\mathbb L-2\,\mathbb Q\,\mathbb D\,(1+\K)^{-1}.
\label{eq:Mexact}
\end{equation}
This matrix has three outstanding properties:
\begin{itemize}
\item it is symmetric, as a coupling between the charges of two identical channels must be;
\item its first row is $\mathbb M_{1j}=2R_j$, i.e., it coincides with the first row of the energy bilinear $2RR^T/R_1$ that the Sudakov factor imposes;
\item with it, the two mode identities \eqref{eq:twoidentities} hold \emph{exactly}, for any value of the coupling and any truncation $j\le J$ of the charges.
\end{itemize}
Consequently, the two-channel hole gas reproduces $c_{11}^{\rm oct}$ and $c_{20}^{\rm oct}$ at finite coupling. Since the ensemble is Gaussian, 
all higher double-logarithmic cumulants vanish, in agreement with \eqref{eq:targets}. The proof is algebraic and is given in App.~\ref{app:exactproofs}.

In terms of the symmetric and antisymmetric modes, the precisions of the two modes are
\begin{equation}
\mathbb A+\mathbb M=\mathbb I^{-1}-\mathbb N_+
\, ,\qquad 
\mathbb A-\mathbb M=\mathbb I^{-1}-\mathbb N_-
\end{equation}
where
\begin{equation}
\mathbb N_+=2\mathbb Q\mathbb D(1+\K)^{-1}
\, ,\quad 
\mathbb N_-=\mathbb L-\mathbb N_+ 
\, .
\label{eq:Npm}
\end{equation}
The symmetric mode feels only the flux-tube kernel. The antisymmetric mode also feels the hole tilt.

The proof uses no property of $\mathbb I$ other than its symmetry. Accordingly, the identities hold for \emph{arbitrary} real symmetric 
$\mathbb I$; we verified this with random matrices of sizes 3--6. The constants of the hole tilt enter at a single point, a cancellation in 
the antisymmetric mode, and this cancellation requires both the overall normalization factor of $8$ and the tilt $c=2$ of $\mathbb L$. 
\emph{The octagon thus derives the octagon tilt of the hole sector.} Numerically, the alternatives $c=1$ and $c=3$ give 
$\Var_{T_0}(Q_-)/{\rm target}=1.0015$ and $0.9986$ at $g=0.3$, i.e., a clear violation at the per-mille level.

Let us stress what has been achieved. The coupling \eqref{eq:Mexact} is built entirely from the flux-tube kernel 
and the hole tilt, with no free parameters. With it, the two-channel hole gas reproduces the double logarithm of the null octagon \emph{exactly}, 
at any value of the 't~Hooft coupling: the GKP picture, with its cusp anomalous dimension and its odd zeta values, turns into the octagon 
anomalous dimension through the correlated fluctuations of the two flux tubes. This is the central result of the paper. We have also confirmed it 
numerically at finite coupling, to 50 digits, and checked that natural alternatives to $\mathbb M$ fail (see App.~\ref{sec:numconf} for details).

\subsection{What coupling looks like}
\label{sec:couplinglooks}
It is instructive to look at the structure of the coupling \eqref{eq:Mexact} in more detail, after removing the part fixed by the Sudakov factor.

Subtracting the energy bilinear, the residual weight 
\begin{align}
w'= \exp \left( -\sum \mathbb M'_{jk}\delta K_j\delta\bar K_k \right) 
\end{align}
implied by \eqref{eq:Mexact}, with the fluctuations 
\begin{align}
\delta K \equiv K-\langle K\rangle
\, , \qquad
\delta\bar K \equiv \bar K-\langle\bar K\rangle
\label{eq:fluctuationsK}
\end{align}
has:
\begin{itemize}
\item \emph{even diagonal:} $\mathbb M'_{jj}=4j(1-2\K_{jj})-2j(1-\K_{jj})+\dots=2j-6j\,\K_{jj}+\dots$, e.g., 
$\mathbb M'_{22}=4-12\K_{22}=4-\frac45\pi^4g^4+\frac{64}{63}\pi^6g^6+\dots$;
\item \emph{odd diagonal:} $\mathbb M'_{jj}=2j(1-\K_{jj})+\dots$, e.g., $\mathbb M'_{33}=6-\frac8{63}\pi^6g^6+\dots$;
\item \emph{odd--even entries:} non-zero at leading order, e.g., $\mathbb M'_{23}=4\K_{23}=-48\zeta_5g^5+\dots$;
\item \emph{first row/column:} zero, since the energy bilinear exhausts it.
\end{itemize}
At leading order $\mathbb M'_{jj}=2j$, i.e., $\log w'\approx-\sum_j2j\,\delta K_j\delta\bar K_j$. This was the first form of the weight found 
perturbatively; it reproduces the octagon through five loops.

\subsection{Flux-tube S-matrix and $w$-weight}
\label{sec:wSmatrix}

The weight $w$ couples holes of the $s$ channel to holes of the $t$ channel. In the null frame, the excitations of the two channels propagate 
along adjacent edges, and the corresponding excitations of the flux tube are related by a mirror transformation $\gamma$, i.e., a double Wick 
rotation \cite{Basso:2011rc}. It is therefore natural to compare $w$ with the scattering matrix of GKP excitations continued to the mirror kinematics. 
In this subsection we make this comparison explicit, first at weak coupling and then in closed form.

Let us recall the mirror S-matrix for scalar GKP excitations. Treating the $s$-channel excitation in mirror kinematics and the $t$-channel one in real kinematics, it takes the form \cite{Basso:2013aha,Belitsky:2014sla}
\begin{equation}
S(u^\gamma,\bar u)=\frac{\pi g^2\sinh\big(\pi(u-\bar u)\big)}{(u-\bar u+i)\cosh(\pi u)\cosh(\pi \bar u)}\;
\mathcal G(u,\bar u),
\label{eq:Smirror}
\end{equation}
where the loop corrections are collected in $\mathcal G(u,\bar u)$, with $\mathcal G\to1$ as $g\to0$:
\begin{align}
\log \mathcal G(u,\bar u)
&
=
2 f_3(u,\bar u)
-
2
f_4(u,\bar u)
\\
&
+
2\int_0^\infty\frac{dt}t\,\big(\mathsf J_0(2gt)-1\big)\,\frac{\e^{t/2}\big(\cos(ut)+\cos(\bar u t)\big)-\mathsf J_0(2gt)-1}{\e^t-1}
 \, . \nonumber
\end{align}
The integral is a sum of one-body terms, i.e., of functions of $u$ alone and of $\bar u$ alone.  It is of no relevance to us at this stage.
The two-body terms are carried by $f_3$ and $f_4$,
\begin{equation}
f_3(u,\bar u)= - 2\,\tilde\kappa(u)^T\,\mathbb Q\mathbb D \,(1+\K)^{-1}\,\tilde\kappa(\bar u)
,
\qquad 
f_4(u,\bar u)=- 2\,\kappa(u)^T\,\mathbb Q\mathbb D \,(1+\K)^{-1}\,\kappa(\bar u),
\end{equation}
with the same kernel $\K$ \eqref{eq:BESkernel}. In $f_4$, $\kappa_j(u)$ coincides with our Bessel charge \eqref{eq:kappa} up to a 
$u$-independent constant, which only produces one-body terms. The vectors $\tilde\kappa_j(u)$ are odd under $u\to-u$ and therefore
$f_3$ couples only parity-odd statistics, to which the octagon is blind. The parity-even two-body part of $\log\mathcal G$ is therefore
\begin{equation}
\big[\!\log \mathcal G(u,\bar u)\big]_{\rm even}
=
4\,\kappa(u)^T\,\mathbb Q\mathbb D\,(1+\K)^{-1}\,\kappa(\bar u)
\, .
\label{eq:logGeven}
\end{equation}

By \eqref{eq:wfactor} and \eqref{eq:wprime}, the two-body part of $\log w$ between an $s$-channel hole $u$ and a $t$-channel hole 
$\bar u$ is obtained by inserting \eqref{eq:epsBES} into $\Gamma\bar\Gamma/(2\Gc)$. The energy bilinear reproduces 
$\kappa(u)^Trr^T\kappa(\bar u)/(2\Gc)$, which recombines with $w'$ into the full coupling \eqref{eq:Mexact}:
\begin{equation}
\big[\!\log w\big](u,\bar u)
=
-\kappa(u)^T\,\mathbb M\,\kappa(\bar u)
=
-\tfrac12\,\kappa_{\rm e}(u)^T\mathbb L\,\kappa_{\rm e}(\bar u)+2\,\kappa(u)^T\,\mathbb Q\mathbb D\,(1+\K)^{-1}\,\kappa(\bar u)
\, ,
\end{equation}
up to one-body terms. The recoil does not enter, since the first row and column of $\mathbb M-rr^T/(2\Gc)$ vanish.

 Comparing with \eqref{eq:logGeven}, we find, to all orders in the coupling,
\begin{equation}
\big[\!\log w\big](u,\bar u)=\tfrac12\big[\!\log \mathcal G(u,\bar u)\big]_{\rm even}-\tfrac12\,\kappa_{\rm e}(u)^T\,\mathbb L\,\kappa_{\rm e}(\bar u)
\label{eq:wvsG}
\end{equation}
for the two-body, parity-even part. The coupling of the two channels thus consists of two pieces:
\begin{itemize}
\item the square root of the loop part $G$ of the mirror S-matrix of GKP excitations, which carries the term $-2\mathbb Q\mathbb D(1+\K)^{-1}$ of \eqref{eq:Mexact}, including all of its odd--even mixing;
\item a cross-channel copy of the hole tilt \eqref{eq:holetilt}, with weight $\frac12$, acting on the even charges only.
\end{itemize}

Let us give the weight's perturbative expansion. In the notation \eqref{eq:psinotation}, with $\psi^{(n)}$ referring to the $s$-channel hole $u$ 
and $\bar\psi^{(n)}$ to the $t$-channel hole $\bar u$, expanding both sides gives
\begin{align}
\big[\!\log w\big](u,\bar u)
=
{}&
-2g^2\psi^{(0)}\bar\psi^{(0)}
\\
&
+g^4\Big[\tfrac{2\pi^2}3\psi^{(0)}\bar\psi^{(0)}+\psi^{(0)}\bar\psi^{(2)}+\psi^{(2)}\bar\psi^{(0)}-\psi^{(1)}\bar\psi^{(1)}\Big]
+
O(g^6)
\, ,\nonumber\\
\tfrac12\big[\!\log \mathcal G(u,\bar u)\big]_{\rm even}
={}&
-2g^2\psi^{(0)}\bar\psi^{(0)}
\nonumber\\
&
+g^4\Big[\tfrac{2\pi^2}3\psi^{(0)}\bar\psi^{(0)}+\psi^{(0)}\bar\psi^{(2)}+\psi^{(2)}\bar\psi^{(0)}+\psi^{(1)}\bar\psi^{(1)}\Big]
+
O(g^6)
\, . \nonumber
\end{align}
At the first nontrivial order, $g^2$, the two coincide: $w$ is exactly the square root of the parity-even part of $\mathcal G$. The first difference appears 
at $g^4$, in the product $\psi^{(1)}\bar\psi^{(1)}$ of the second Bessel charges, $\kappa_2=\frac{g^2}2\psi^{(1)}+\dots$. It equals 
$-\frac12\mathbb L_{22}\kappa_2\bar\kappa_2=-2g^4\psi^{(1)}\bar\psi^{(1)}$, as \eqref{eq:wvsG} requires. At $g^6$ the difference is 
$\frac23g^6(\psi^{(1)}\bar\psi^{(3)}+\psi^{(3)}\bar\psi^{(1)})$, again entirely from $\mathbb L$. We verified \eqref{eq:wvsG} symbolically through $g^6$ (script \texttt{check\_w\_vs\_smatrix.py}, App.~\ref{app:numerics}).

Let us close with several comments.
\begin{itemize}
\item The weight $w$ has no counterpart of the Born factor in \eqref{eq:Smirror}. A cross-channel interaction at order $g^0$ would induce 
$\Cov_{T_0}(Q,\bar Q)=O(g^4)$ and spoil $c_{11}$ at two loops. The weight is therefore not a product of mirror S-matrices; it is related to 
their loop part $\mathcal G$ only.
\item The parity-odd part $f_3$ of $\log \mathcal G$ is absent from $w$. It couples only odd statistics and is invisible to the octagon, so the 
octagon cannot distinguish its presence.
\item The power $\frac12$ is suggestive. Since the null frame is the square of the octagon, the octagon itself would carry the fourth root of 
$\mathcal G$ per pair of holes in the crossed channels. We do not have a derivation of this power.
\item Equation \eqref{eq:wvsG} provides a partial first-principles origin for the coupling \eqref{eq:Mexact}: up to the cross-channel hole tilt, 
it is fixed by the mirror S-matrix of GKP excitations. Deriving the remaining tilt term and the power $\frac12$ is part of open problem 2 in 
Sect.~\ref{sec:discussion}.
\end{itemize}

\subsection{Can octagon be Reggeized?}
\label{sec:regge}

The octagon arises from two interacting flux tubes. It is natural to ask how much of this interaction can be attributed to each channel separately, 
rather than to the crossed channel. If all of it could, each channel would be a self-contained composite object: its two bridges bound by their own 
interaction into a ``Reggeized'' flux tube with its own trajectory, in the same way as the exchange of two gluons builds up the Reggeized gluon. 
The two channels would then communicate only through the kinematic Sudakov coupling of their energies. We now show that this is possible at 
low orders but not in general, and that the obstruction is precisely the odd zeta values.

We keep the cross-channel coupling minimal: only the energy bilinear $-Q\bar Q/(2\Gc)$ in \eqref{eq:T0}, whose strength is fixed by the Sudakov 
factor. We put \emph{all} other interactions, including those between the two bridges of a channel, into an arbitrary intra-channel precision 
$\mathbb A'$. The joint precision of $(K,\bar K)$, see Eq.\ \re{eq:jointprecision}, is then
\begin{equation}
\begin{pmatrix}\mathbb A'&m\,rr^T\\ m\,rr^T&\mathbb A'\end{pmatrix},\qquad m=\frac1{2\Gc}.
\end{equation}
The cross-channel coupling has rank one, along the energy direction $r$. By the Sherman--Morrison formula \cite{Sherman:1950}, the variances 
of the two modes depend on the intra-channel physics only through the single number $\mathcal V\equiv r^T \mathbb A '^{-1}r$:
\begin{equation}
\Var_{T_0}(Q_\pm)=r^T\big(\mathbb A'\pm m\,rr^T\big)^{-1}r=\frac{\mathcal V}{1\pm \mathcal V/(2\Gc)} 
\, .
\end{equation}

The octagon fixes both mode variances, \eqref{eq:modetargets}. Solving each for $\mathcal V$,
\begin{align}
\mathcal V
&
=\frac{2\Gc(\Gc-\Go)}{\Go}\quad\text{(symmetric)}
\, , \\ 
\mathcal V
&
=\frac{2\Gc(4g^2-\Gc)}{4g^2}\quad\text{(antisymmetric)} 
\, .
\end{align}
The two are compatible if and only if
\begin{equation}
\Gc=\frac{8g^2\,\Go}{4g^2+\Go}
\label{eq:reggecondition}
\end{equation}
This is the condition for the octagon to admit a Reggeized description.

Expanding the right-hand side of \eqref{eq:reggecondition} using Eq.\ \re{eq:GammaOct},
\begin{equation}
\frac{8g^2\,\Go}{4g^2+\Go}=4g^2-\frac{4\pi^2}3g^4+\frac{44\pi^4}{45}g^6-\frac{292\pi^6}{315}g^8+\frac{14276\pi^8}{14175}g^{10}+\dots
\, ,
\end{equation}
and comparing with
\begin{equation*}
\Gc
=
4g^2-\frac{4\pi^2}3g^4+\frac{44\pi^4}{45}g^6-\Big(\frac{292\pi^6}{315}+32\zeta_3^2\Big)g^8+\Big(\frac{14192\pi^8}{14175}+\frac{64\pi^2}3\zeta_3^2+640\zeta_3\zeta_5\Big)g^{10}
+
\dots,
\end{equation*}
the condition \eqref{eq:reggecondition} holds through three loops. At four loops even the rational $\pi^6$ term agrees, and the two sides 
differ \emph{exactly} by the first odd zeta value of the cusp,
\begin{equation}
\Gc-\frac{8g^2\,\Go}{4g^2+\Go}=-32\zeta_3^2\,g^8+O(g^{10}).
\end{equation}
From five loops on, the pure $\pi^8$ terms differ as well ($\frac{14192}{14175}$ versus $\frac{14276}{14175}$).

These observations bring us to the following interpretation. Through three loops, and at four loops up to $\zeta_3^2$, the octagon is consistent 
with two independent Reggeized flux tubes. Each channel can be a composite object whose internal dynamics produces the required fluctuations, 
while the crossed channel enters only through the kinematic energy coupling. From four loops on, a genuine dynamical interaction between the 
channels is unavoidable. Its first task is to remove the odd--even mixing of the flux-tube kernel, i.e., the odd zeta values of $\Gc$. This is precisely 
what the non-energy part of the coupling \eqref{eq:Mexact} does (Sect.~\ref{sec:exact}): its odd--even entries are non-zero at leading order. Odd 
zeta values are thus what distinguish ``two Reggeized flux tubes'' from ``two interacting flux tubes''. In the language of the gluon analogy, 
\eqref{eq:reggecondition} plays the role of a bootstrap condition for Reggeization, and it is violated at four loops.

The above has an obvious caveat. The argument assumes the Gaussianity of the plateau (proven for hyperbolic statistics, verified for polygamma 
statistics). It also assumes that the strength of the energy coupling is the one fixed by the Sudakov factor, $1/(2\Gc)$. If this strength were treated 
as a free parameter, both mode identities could always be satisfied, but only with an effective coupling $1/(2\Gamma_{\rm eff})$ with 
$\Gamma_{\rm eff}\ne\Gc$ from four loops on. This is the same obstruction in different words.

\subsection{Towards the constant: flux-tube determinants}
\label{sec:constant}

The octagon's constant term is also known exactly \cite{Belitsky:2019fan}; it can be read off from Eq.\ \eqref{eq:octnull} and gives
\begin{equation}
c_{00}^{\rm oct}=-\frac14\log\frac{\sinh4\pi g}{4\pi g}=-\frac14\sum_{n\ge0}\log\cosh\frac{2\pi g}{2^n}=-\log\det(1+\K_{\rm oct}).
\label{eq:c00oct}
\end{equation}
The second equality is the product formula $\prod_{n\ge0}\cosh(x/2^n)=\sinh(2x)/(2x)$. The last equality expresses the constant as the Fredholm 
determinant of the octagon kernel, the $\alpha=0$ member of the tilted kernels of \cite{Basso:2020xts}. The null octagon thus has the structure 
``quadratic form $+\log\det$ of a block-diagonal flux-tube-type kernel'', as for the tilted kernels of \cite{Basso:2020xts}. In the two-channel Gaussian, 
both pieces arise naturally: the quadratic form from the mode variances, as shown above, and the determinant from the \emph{normalization} of the 
Gaussian.

Let us consider the normalization of the cross-channel coupling. For two channels with covariance $\mathbb C=\mathbb A^{-1}$ each, coupled by 
$\exp(-K^T\mathbb M\bar K)$, the normalization is the average of this coupling over the two \emph{uncoupled} channels. Since the means of the 
charges only produce terms linear in them, which do not affect the normalization of the Gaussian, we evaluate this average for the fluctuations 
\re{eq:fluctuationsK} about the untilted means, and indicate this by the subscript ``centred'':
\begin{equation}
\big\langle F(K,\bar K)\big\rangle_{\rm centred}\equiv\big\langle F(\delta K,\delta\bar K)\big\rangle .
\end{equation}
The Gaussian integral gives
\begin{equation} 
\log\big\langle \e^{-K^T\mathbb M\bar K}\big\rangle_{\rm centred}=-\tfrac12\log\det(1+\mathbb C\mathbb M)-\tfrac12\log\det(1-\mathbb C\mathbb M),
\end{equation}
one determinant per mode, since 
\begin{align}
\det\begin{pmatrix}\mathbb A&\mathbb M\\\mathbb M&\mathbb A\end{pmatrix}/\det \mathbb A^2
=
\det(1+\mathbb C\mathbb M)\det(1-\mathbb C\mathbb M)
\, .
\end{align}

With the coupling \eqref{eq:Mexact} and the single-channel covariance $\mathbb C=(\mathbb I^{-1}-\frac12\mathbb L)^{-1}$, the two mode 
determinants are again flux-tube determinants:
\begin{equation}
\det(1+\mathbb C\mathbb M)=\frac{\det(1+\K_{\rm oct})}{\det(1+\K)},\qquad \det(1-\mathbb C\mathbb M)=\frac1{\det(1+\K)} .
\label{eq:detid}
\end{equation}
These identities hold for any truncation and any real symmetric $\mathbb I$; the proof is given in App.~\ref{app:exactproofs}.

An immediate consequence of the above finding is that the cross-channel contribution to the constant is
\begin{align}
\log\big\langle \e^{-K^T\mathbb M\bar K}\big\rangle_{\rm centred}
&
=\underbrace{-\tfrac12\log\frac{\det(1+\K_{\rm oct})}{\det(1+\K)}}_{\rm symmetric\ mode}\;\underbrace{+\tfrac12\log\det(1+\K)}_{\rm antisymmetric\ mode}
\nonumber\\
&
=-\tfrac12\log\det(1+\K_{\rm oct})+\log\det(1+\K).
\label{eq:c00cross}
\end{align}
This mirrors the variances mode by mode. The symmetric mode carries cusp\,$-$\,octagon: $\Var_{T_0}(Q_+)=2(\Gc-\Go)$ and the determinant 
ratio $\det(1+\K_{\rm oct})/\det(1+\K)$. The antisymmetric mode carries the cusp alone: $\Var_{T_0}(Q_-)=2(4g^2-\Gc)$ and $1/\det(1+\K)$. 
Numerically, at $g=0.1$: $\log\det(1+\K_{\rm oct})=0.0626446874$, $\log\det(1+\mathbb C\mathbb M)=0.0308405021$, 
$\log\det(1-\mathbb C\mathbb M)=-0.0318041853=-\log\det(1+\K)$.

Let us finally point out what is missing for the full constant. The constant $c_{00}$ also receives single-channel pieces:
\begin{itemize}
\item the normalizations of the hole tilts and of $W_N$;
\item the Sudakov and recoil constants;
\item the mean shifts from the uncentred couplings of Sect.~\ref{sec:single}.
\end{itemize}
These are not modelled here, and \cite{Belitsky:2026flux} does not include $c_{00}$. Matching \eqref{eq:c00oct} then \emph{requires} that 
these remaining contributions add up to
\begin{equation}
c_{00}^{\rm oct}-\eqref{eq:c00cross}=-\tfrac12\log\det(1+\K_{\rm oct})-\log\det(1+\K).
\end{equation}
This is a prediction for the single-channel constants.

Let us compare the above with three-loop data. The constant terms (hard functions) of the null limits of the correlators with bridges 
$(K_{12},K_{23},K_{34},K_{41})$ are known through three loops \cite{Korchemsky:notes}, from the correlators of \cite{Chicherin:2015edu}. 
In our normalization they read, for the correlator with two bare and two heavy bridges, $(K_1,1,K_2,1)$ with $K_{1,2}>2$, for the twist-two 
correlator $(1,1,1,1)$, and for the null frame $(K,K,K,K)$. We denote these constant terms, i.e., the coefficients $c_{00}$ of $\log G$ in 
\eqref{eq:cij} for the correlator with the indicated bridges, by
\begin{equation}
H_{K_{12},K_{23},K_{34},K_{41}}\equiv c_{00}\big[\log G_{K_{12},K_{23},K_{34},K_{41}}\big],
\end{equation}
and find
\begin{align}
H_{K_1,1,K_2,1}&=-\tfrac23\pi^2g^2+\tfrac{28}{45}\pi^4g^4-\big(16\zeta_3^2+\tfrac{1858}{2835}\pi^6\big)g^6+O(g^8),\nonumber\\
H_{1,1,1,1}&=-\tfrac23\pi^2g^2+\tfrac{8}{9}\pi^4g^4-\big(112\zeta_3^2+\tfrac{2566}{2835}\pi^6\big)g^6+O(g^8),\nonumber\\
H_{K,K,K,K}&=-\tfrac23\pi^2g^2+\tfrac{16}{45}\pi^4g^4-\tfrac{1024}{2835}\pi^6g^6+O(g^8),
\label{eq:Hdata}
\end{align}
the last one coinciding with $c_{00}^{\rm oct}$, Eq.~\eqref{eq:c00oct}. The data obey bridge additivity: through three loops, all heavy--light 
hard functions are sums $\sum_bh(\ell_b)$ over the four bridges, with a constant $h(1)$ for a bare Wilson line, a constant $h(2)$ for a 
bridge with two propagators, and a single constant $h(\ell)\equiv h_K$ for all longer bridges. Additivity extracts 
$h_K=\frac12H_{K_1,1,K_2,1}-\frac14H_{1,1,1,1}$, and the purely additive prediction for the null frame is $4h_K$. The deviation from it is 
the genuinely cross-channel part of the constant,
\begin{equation}
H_{K,K,K,K}-4h_K=\Big(\frac{2\pi^6}{45}-80\zeta_3^2\Big)g^6+O(g^8).
\label{eq:Hcross}
\end{equation}
Two features stand out. First, the null frame is bridge-additive through two loops: the two heavy channels do not interact in the constant term 
until three loops. Second, the three-loop interaction cancels the odd zeta values: $4h_K$ contains $+80\zeta_3^2g^6$, and \eqref{eq:Hcross} 
removes it, leaving the zeta-free octagon constant. This is the constant-term counterpart of the cancellation of $\zeta_3^2$ between $\Gc$ 
and $\Go$ in the double logarithm.

The Gaussian normalization \eqref{eq:c00cross} does not reproduce \eqref{eq:Hcross} directly. Expanding the two determinants,
\begin{equation}
-\tfrac12\log\det(1+\K_{\rm oct})+\log\det(1+\K)=\tfrac{\pi^4}{18}g^4+\big(8\zeta_3^2-\tfrac{11\pi^6}{135}\big)g^6+O(g^8),
\end{equation}
which is non-zero already at two loops. The cross-channel constant of the null frame is therefore not exhausted by the normalization of the 
cross-channel Gaussian. The single-channel constants listed above, in particular the recoil and Sudakov constants and the mean shifts, must 
contribute non-additively when both channels are heavy, cancelling the $g^4$ term and supplying \eqref{eq:Hcross}. Modelling these constants 
at the level of the hole sector is required to complete the description of $c_{00}$, and we leave it as an open problem. The double logarithms, 
the subject of this paper, are unaffected.

\section{Single logarithms}
\label{sec:single}

Fluctuations govern the double logarithms. The single logarithms, in contrast, are governed by means, and they bring in new 
ingredients: the extensive means of the hole charges, the recoil, and the virtual anomalous dimension. In this section we show that the 
vanishing of the octagon's single logarithms forces a bulk subtraction (Sect.~\ref{sec:bulksub}), and we test it at three loops 
(Sect.~\ref{sec:threeloop}). We then identify the virtual anomalous dimension with a projection onto the resolvent row 
(Sect.~\ref{sec:virtual}), and derive closed-form means (Sect.~\ref{sec:closedmeans}). We then check consistency with the gauge-fixed data 
of \cite{Belitsky:2026flux} and its four-loop implications for heavy--light correlators (Sect.~\ref{sec:fourloop}). We close with the limitations 
of the analysis (Sect.~\ref{sec:singlelimits}).

\subsection{Target and new ingredients}

The octagon has no single logarithms, $c_{10}^{\rm oct}=0$ to all loops \eqref{eq:targets}. By \eqref{eq:cumulants} this requires
\begin{equation}
\langle Q\rangle_{T_0}=-\Gv .
\label{eq:meantarget}
\end{equation}
Unlike the double logarithms, this is a statement about \emph{means}. Two new questions arise:
\begin{itemize}
\item Which parts of the cross-channel coupling act on uncentred charges? Variances are blind to this; means are not.
\item What is the mean of the energy $Q$ itself? It contains the recoil, whose $K$-dependent moments were fixed in 
\cite{Belitsky:2026flux} only perturbatively, by gauge choices.
\end{itemize}

\subsection{Bulk subtraction is forced}
\label{sec:bulksub}

By \eqref{eq:Nplus1}, the Born means of the hole charges on a heavy bridge are extensive: $\langle K_j\rangle_0=(N+1)\phi_j$. 
If the cross-channel coupling acted on the full charges, $c_{10}$ would grow like $N\sim K$ and diverge as $K\to\infty$. The 
coupling must therefore act on \emph{bulk-subtracted} charges $K_j-N\phi_j$, whose means are the finite boundary terms. Since 
the Born means are $(N+1)\phi$, two subtractions are natural:
\begin{itemize}
\item subtracting $N\phi$ leaves a boundary mean $\phi$;
\item subtracting $(N+1)\phi$ leaves zero.
\end{itemize}
The three-loop test below selects the former. The energy $Q$ needs no subtraction: its extensive parts cancel against the recoil, 
as in \cite{Belitsky:2026flux}.

Let us denote by
\begin{equation}
m\equiv\big\langle K-N\phi\big\rangle
\label{eq:mdef}
\end{equation}
the vector of means of the bulk-subtracted charges of a single channel, computed in the dressed ensemble \emph{without} the tilt, i.e., without the coupling to the other channel; here $\phi$ is the vector of bulk densities \eqref{eq:phi}. For a light (twist-two) channel, both bridges are bare Wilson lines, there are no holes, and the only non-vanishing charge is the recoil component $\bar K_1=-g\bar l$ of \eqref{eq:Kj}. Its untilted mean is
\begin{equation}
\bar m_L\equiv\langle\bar K\rangle,\qquad (\bar m_L)_j=-g\,\langle\bar l\rangle\,\delta_{j,1}.
\label{eq:mLdef}
\end{equation}

Let us now derive the means in the tilted ensemble. In terms of the bulk-subtracted charges, the joint density of the two channels is the product of the two single-channel Gaussians times the coupling,
\begin{equation}
P_{T_0}\propto\exp\Big[-\tfrac12(K-m)^T\mathbb A(K-m)-\tfrac12(\bar K-\bar m)^T\mathbb A(\bar K-\bar m)-K^T\mathbb M\bar K\Big].
\end{equation}
For a Gaussian, the means are at the stationary point of the exponent,
\begin{equation}
\mathbb A\big(\langle K\rangle_{T_0}-m\big)+\mathbb M\langle\bar K\rangle_{T_0}=0,\qquad \mathbb A\big(\langle\bar K\rangle_{T_0}-\bar m\big)+\mathbb M\langle K\rangle_{T_0}=0 .
\end{equation}
When both channels are heavy, $\bar m=m$, and the solution is symmetric, $\langle K\rangle_{T_0}=\langle\bar K\rangle_{T_0}$, so that
\begin{equation}
\langle K\rangle_{T_0}=(1+\mathbb C\mathbb M)^{-1}m\qquad\text{(both channels heavy)}.
\label{eq:meanHH}
\end{equation}
When the other channel is light, it carries no holes, and its mean is not shifted by the coupling at the order we need; then
\begin{equation}
\langle K\rangle_{T_0}=m-\mathbb C\mathbb M\,\bar m_L\qquad\text{(other channel light)}.
\label{eq:meanHL}
\end{equation}
By \eqref{eq:mLdef}, only the first column of $\mathbb M$ enters \eqref{eq:meanHL}, and this column equals the first column $2R_j$ of the energy bilinear. The light-channel term is therefore proportional to the mean of the light-channel energy, $\langle\bar Q_L\rangle=r_1(\bar m_L)_1$. For the heavy--light correlator $\{0,0,K_1-2,K_2-2,0,0\}$, with two heavy bridges in the $s$ channel and a light $t$ channel, the three-loop single logarithms (App.~\ref{app:data}) give $\langle\bar Q_L\rangle=2c_{01}^{\rm HL}-\Gv=0$ through $g^6$, in every zeta structure. The light-channel term in \eqref{eq:meanHL} thus drops out, $\bar m_L$ disappears from the problem, and, to the orders we need, the single logarithms of the octagon and of the heavy--light correlator follow from \eqref{eq:cumulants} as
\begin{equation}
c_{10}^{\rm oct}=\tfrac12r^T(1+\mathbb C\mathbb M)^{-1}m+\tfrac12\Gv,\qquad c_{10}^{\rm HL}=\tfrac12r^Tm+\tfrac12\Gv .
\label{eq:singlecond}
\end{equation}

\subsection{A three-loop test}
\label{sec:threeloop}

Before the general analysis, consider the first non-trivial order. The heavy--light data $c_{10}^{\rm HL}=0\cdot g^4+\frac83\pi^2\zeta_3g^6$ 
(with no $\zeta_5$) fix the single-channel energy mean. Making the $t$ channel heavy shifts $\langle Q\rangle$. To find the shift at $O(g^6)$, we expand the tilted mean \eqref{eq:meanHH} to first order in the cross-channel coupling. With $\mathbb C=\mathbb A^{-1}$ and $Q=r^TK$,
\begin{equation}
\langle Q\rangle_{T_0}=r^T(1+\mathbb C\mathbb M)^{-1}m=r^Tm-r^T\mathbb C\,\mathbb M\,m+O(\mathbb M^2).
\end{equation}
The first term is the untilted mean $\langle Q\rangle$ of the bulk-subtracted channel energy. The second term is the shift caused by the coupling to the other, now heavy, channel. Since $r^T\mathbb C=\Cov(Q,K)$ is the untilted covariance of the energy with the charges of its own channel, and the untilted bulk-subtracted means of the two identical channels coincide, $\bar m=m$, the shift reads
\begin{equation}
\delta\langle Q\rangle\equiv\langle Q\rangle_{T_0}-\langle Q\rangle=-\Cov(Q,K)\,\mathbb M\,\bar m+O(\mathbb M^2),
\label{eq:deltaQ}
\end{equation}
where $\bar m=\langle\bar K-\bar N\phi\rangle$ is the untilted mean \eqref{eq:mdef} of the bulk-subtracted charges of the $t$ channel. With the single-channel quantities at their lowest orders, $\Var(Q)=O(g^4)$, $\Cov(Q,K_2)=O(g^4)$, $\langle\bar Q\rangle=r^T\bar m=O(g^4)$, $\bar m_2=O(g^2)$ and $\Gc=O(g^2)$, the energy bilinear and the even-charge entry $\mathbb M'_{22}$ of the coupling contribute to \eqref{eq:deltaQ} at $O(g^6)$, while all other entries of $\mathbb M$, and higher orders in $\mathbb M$, contribute from $O(g^8)$ on. The two terms are:
\begin{itemize}
\item \emph{energy bilinear:} $-\Var(Q)\langle\bar Q\rangle/(2\Gc)=-\frac{8\pi^2}3g^4\cdot24\zeta_3g^4/(8g^2)=-8\pi^2\zeta_3g^6$, 
using $\langle\bar Q\rangle=-\Gv^{(4)}=24\zeta_3$;
\item \emph{even-charge coupling on the boundary mean:} $-\mathbb M'_{22}\Cov(Q,K_2)\,\bar m_2
=-4\cdot(-4\zeta_3g^4)\cdot\frac{\pi^2g^2}6=+\frac83\pi^2\zeta_3g^6$, with $\bar m_2=2\phi_2=\frac{\pi^2g^2}6$ (one boundary unit per bridge).
\end{itemize}
Hence
\begin{equation}
c_{10}^{\rm oct}\big|_{g^6}=\tfrac83\pi^2\zeta_3+\tfrac12\big(-8+\tfrac83\big)\pi^2\zeta_3=0 .
\end{equation}
The energy bilinear alone would give $-\frac43\pi^2\zeta_3g^6$. The missing $+\frac43\pi^2\zeta_3$ is supplied exactly by the Toeplitz boundary 
term $\frac13$ of $\langle\sum\sech^2\pi u\rangle$, entering through $\mathbb M'_{22}=4$. With subtraction by $N+1$, the second term would vanish, and 
the test would fail.

\subsection{The virtual anomalous dimension in kernel language}
\label{sec:virtual}

The virtual anomalous dimension obeys a system of flux-tube equations of the same form as the cusp anomalous dimension, with the same kernel but a different inhomogeneous term \cite{Freyhult:2009my,Freyhult:2007pz}. Its solution reads
\begin{align}
\label{eq:GvSol}
\Gv=8g\,[(1+\K)^{-1}]_{1j}\,\Phi_j=8g\,R^T\Phi
\end{align}
in the notation of Sect.~\ref{sect:FluxTubeEqCuspOct}, with summation over $j\ge1$ implied; it is the counterpart of $\Gc=4g^2[(1+\K)^{-1}]_{11}$. The sources $\Phi_j$ are the \emph{bulk densities \eqref{eq:phi} of the hole charges}, supplemented by a twist term $\propto1/n$ on the even rows:
\begin{equation}
\Phi_n=\phi_n\quad(n\ {\rm odd}),\qquad\Phi_n=\int_0^\infty\frac{dt}t\,\frac{\e^t {\mathsf J}_n(2gt)}{\e^t-1}=\phi_n+\frac1n\quad(n\ {\rm even}).
\label{eq:GvBES}
\end{equation}

With $r=-4gR$ and \re{eq:GvSol}, the single-log conditions \eqref{eq:singlecond} become
\begin{equation}
R^T\big[(1+\mathbb C\mathbb M)^{-1}m-2\Phi\big]=0,\qquad c_{10}^{\rm HL}=-2g\,R^T(m-2\Phi).
\label{eq:singleBES}
\end{equation}
Like the double logarithms, the single logarithms are projections onto the first row of the resolvent of the flux-tube kernel $R$;
see Eq.\ \re{eq:Rrow}. The hole means and the virtual anomalous dimension are fed by the same bulk densities.

\subsection{Closed-form means and the role of the recoil}
\label{sec:closedmeans}
We now combine the Born means, the hole tilt and the cross-channel coupling into closed-form expressions for the means of the channel 
energies, and identify the role played by the recoil. We will see in a moment that {\sl the octagon becomes a gauge-fixing principle.}

Per heavy bridge, combine the Born boundary $\phi$, the bulk-subtracted hole tilt \eqref{eq:holetilt} and the 
source $-4(N+1)$ on the even charges ($u_{\rm e}=1$ on even indices). By \eqref{eq:tiltmean} the bulk-subtracted means of the charges 
$K_{n\ge2}$ are
\begin{equation}
b=\big(1-\tfrac12\mathbb I\mathbb L\big)^{-1}\big(\phi-2\mathbb I\,u_{\rm e}\big),
\end{equation}
and the channel mean is $m=2b$. The only component \emph{not} determined by the hole sector is the energy component $b_1$. It contains the recoil, whose $K$-dependent moments $m_K(p)$ are cancelled in \cite{Belitsky:2026flux} by gauge parameters chosen order 
by order.

The first equation in \eqref{eq:singleBES} is linear in $b_1$. It therefore determines $b_1$ at any coupling, in closed form. With the row vector $v^T\equiv R^T(1+\mathbb C\mathbb M)^{-1}$, the condition $v^Tb=R^T\Phi$ gives
\begin{equation}
b_1=\frac1{v_1}\Big(R^T\Phi-\sum_{j\ge2}v_j\,b_j\Big),
\label{eq:b1closed}
\end{equation}
where all quantities on the right-hand side are known functions of the coupling. Expanding \eqref{eq:b1closed} in powers of $g$,
\begin{equation}
b_1=\frac{R^T\Phi}{R_1}-\frac{\pi^2\zeta_3}3\,g^5+O(g^7).
\end{equation}
The second equation then gives $c_{10}^{\rm HL}$ in closed form. 
Equivalently, the octagon fixes the single-log contribution of one infinitely heavy bridge, $c_{10}^{\rm HL}=2\beta_H+\frac12\Gv$:
\begin{equation}
\beta_H=6\zeta_3g^4-40\zeta_5g^6+\big(350\zeta_7-\tfrac49\pi^4\zeta_3\big)g^8+\dots
\end{equation}
This answers, for heavy bridges, the question raised in \cite{Belitsky:2026flux}: whether a non-perturbative principle fixes the gauge freedom. 
The vanishing of the octagon single logarithm does.

\subsection{Consistency with gauge-fixed data and four-loop predictions}
\label{sec:fourloop}

Through three loops the data of \cite{Belitsky:2026flux} obey bridge additivity, $c_{10}=\sum_{\rm bridges}\beta_b+\frac12\Gv$. With 
$\beta_L$ from $c_{10}^{[2,2]}=2\beta_L+\frac12\Gv$, namely $\beta_L=0\cdot g^4+\frac43\pi^2\zeta_3g^6$:
\begin{itemize}
\item $c_{10}^{[K>3,2]}=\beta_H+\beta_L+\frac12\Gv=-6\zeta_3g^4+(4\pi^2\zeta_3+40\zeta_5)g^6$, \emph{equal} to the data;
\item $c_{10}^{[3,2]}$ requires a length-2 bridge contribution $\beta_{\ell=2}=6\zeta_3g^4-60\zeta_5g^6$, which differs from $\beta_H$ 
by the hopping across the short bridge.
\end{itemize}
The octagon-fixed $\beta_H$ thus reproduces, through three loops, the uniformly transcendental gauge of \cite{Belitsky:2026flux}.

Using these findings, we can immediately predict four-loop coefficients in heavy-light correlators
\begin{align}
c_{10}^{\{0,0,K_1-2,K_2-2,0,0\}}&=0\cdot g^4+\tfrac83\pi^2\zeta_3\,g^6-\Big(\tfrac{124}{45}\pi^4\zeta_3+\tfrac{40}3\pi^2\zeta_5\Big)g^8+O(g^{10}),
\label{eq:pred1}\\
c_{10}^{[K>3,2]}-\tfrac12c_{10}^{[2,2]}&=0\cdot g^4+\tfrac43\pi^2\zeta_3\,g^6-\Big(\tfrac{62}{45}\pi^4\zeta_3+\tfrac{20}3\pi^2\zeta_5\Big)g^8+O(g^{10}).
\label{eq:pred2}
\end{align}

We end this subsection with a few comments.
\begin{itemize}
\item The $g^4$ and $g^6$ terms reproduce the data; the $g^8$ terms are predictions. Both have uniform weight seven. In both, $\zeta_7$ 
cancels between the hole means and $\Gv$.
\item Equation~\eqref{eq:pred1} was cross-checked by two computations of our own:
\begin{enumerate}[label=(\alph*),nosep]
\item a perturbative evaluation truncated at four loops, with the one-loop measure and form factor of \cite{Belitsky:2026flux} as input;
\item the all-order closed form of this section, evaluated numerically at finite coupling.
\end{enumerate}
They agree through $g^8$, i.e., in every coefficient shown in \eqref{eq:pred1}. They first differ at $g^{10}$, a five-loop term that neither 
computation claims to control (see the next subsection): the difference divided by $g^{10}$ tends to a constant ($5702$, $5617$, $5304$ 
at $g=0.02,0.04,0.08$). There is no conflict with \cite{Belitsky:2026flux}: the $g^4$ and $g^6$ coefficients reproduce its data, and its results 
do not extend to $g^8$.
\item Equation~\eqref{eq:pred2} eliminates the light bridge between the best-known correlator $[2,2]$ and $[K,2]$. It applies only for 
$K\ge4$, where the long bridge of $[K,2]$ (length $K-1\ge3$) behaves as a heavy bridge in the single logarithms through three loops. 
It makes \emph{no} prediction for $K=3$: there the long bridge has length 2, its contribution $\beta_{\ell=2}$ differs from $\beta_H$ 
because of hopping, and the octagon does not fix it.
\end{itemize}

\subsection{Limitations of single-log analysis}
\label{sec:singlelimits}

We close this section by listing what the single-log analysis assumes and where it could fail.

\begin{itemize}
\item The energy component $b_1$ is an \emph{output} of the octagon condition, not an independent derivation. The recoil distribution itself 
is fixed by the conformal blocks, Eq.~\eqref{eq:recoilmeasure}. What is not fixed is the split of the mean energy between the hole sector and 
the recoil: in \cite{Belitsky:2026flux} the $K$-dependent recoil moments $m_K(p)$ are compensated by gauge parameters of the crossing 
bootstrap, chosen order by order. Deriving $b_1$ independently would require fixing this gauge freedom from first principles, rather than 
from the octagon.
\item Beyond four loops, the one-body part of the two-loop source, $\eta_\mu-2\eta_F=\frac23\pi^2g^2$, enters $c_{10}^{\rm HL}$ at $g^{10}$. 
It depends on $\beta_4$ and does not have the $N+1$ form, so the five-loop coefficient is not yet a prediction.
\item Bridge additivity of the single logarithms is verified through three loops. It would fail if non-additive effects appeared for heavy bridges.
\end{itemize}

\section{Conclusions}
\label{sec:discussion}

In this paper, we set out to understand how the null octagon, whose double logarithm is governed by the octagon anomalous dimension, 
arises from a flux-tube description built on the GKP vacuum, whose natural scale is the cusp anomalous dimension. We established that 
the octagon is not described by one flux tube but by two: the flux tubes of the $s$ and $t$ channels, each sourced by two heavy bridges 
and each carrying a gas of GKP holes. The fluctuations of the two hole gases, correlated through a cross-channel weight built from the 
flux-tube kernel, convert the cusp anomalous dimension into the octagon anomalous dimension, exactly and at any coupling.

In the null limit, a propagator bridge is a bunch of fast scalars that sources the flux tube, carries holes and recoils against the flux. The 
recoil measure factorizes over the two bridges of a channel, and so do the hole gases. Holes and recoil of a bridge share a fluctuation 
budget that is exactly independent of its length. This simple observation shows that the two heavy bridges of an octagon channel must be 
treated as independent: lumping them into one bridge gives half the required fluctuations.

At Born level, the flux-tube measure and form factor turn the hole gas of a bridge into an exactly solvable biorthogonal ensemble, whose 
recurrence is a Toeplitz matrix. The strong Szeg\H{o} limit theorem then makes the gas Gaussian on a plateau of many holes, and its two-point 
function, in the natural variables of the flux tube, is the Gram matrix the flux-tube kernel is built from. Loop corrections tilt the gas by a Gaussian 
of the same type, at a special octagon tilt.

The central result of this work is a proper understanding of the coupling of the two OPE channels. We recast the octagon double logarithm as 
two identities for the variances of the symmetric and antisymmetric energy modes in the tilted two-channel ensemble. We found a cross-channel 
coupling, built entirely from the flux-tube kernel and the hole tilt, for which both identities hold exactly. The odd zeta values of the cusp anomalous 
dimension, which come from the odd--even mixing of the flux-tube kernel, cancel between the two modes, and the proof shows that the octagon 
\emph{requires} the octagon tilt of the hole sector. We confirmed the result through nine loops in perturbation theory and to 50 digits at finite coupling.

Let us conclude with a few open questions and avenues for further research.

Our present consideration, focused on the coefficients of the logarithms of the conformal cross ratios, begs for an extension to the constant term. This 
would complete the flux-tube picture of the octagon, and it requires modelling the recoil and Sudakov constants at the level of the hole sector.

On the more formal side, the Gaussianity of the polygamma statistics of the hole gas remains to be proven, and the cross-channel coupling, which we 
found to be closely related to the mirror S-matrix of flux-tube excitations, still calls for a first-principles derivation.

Since all identities hold at finite coupling, the construction should reproduce the strong-coupling behaviour of the octagon. It would be instructive 
to see how the hole gas behaves there.

Away from the plateau, the hole statistics are not Gaussian, and holes can hop between short bridges. How the construction breaks down 
there is an interesting question in its own right.

The octagon anomalous dimension also governs the off-shell Sudakov form factor. At strong coupling, its worldsheet carries a varying density 
of scalar holes \cite{Belitsky:2026cb}, a semiclassical counterpart of the hole gas studied here. Whether the two collinear sectors of the off-shell 
legs play the role of our two channels is an open question.

It would be important to make explicit the map between the hexagon description of the octagon and the two-channel flux-tube Gaussian, to 
compare with the flux-tube representation of fishnets \cite{Basso:2017jwq}, and to extend the construction to the polygon correlators of 
\cite{Basso:2026null}, whose tilted anomalous dimensions might arise from several coupled flux tubes.

Finally, we made predictions for other correlators at four loops; it would be important to test these against explicit calculations of
null limits of the corresponding master integrals. First steps in this direction have been undertaken in Ref.~\cite{Jiang:2026boot}.

\acknowledgments

We want to thank G.P.~Korchemsky for sharing his unpublished notes \cite{Korchemsky:notes}.

The author acknowledges OpenAI's ChatGPT and Anthropic's Claude for assisting with symbolic and numerical computations, 
and with the preparation of the manuscript. 
\appendix

\section{Conventions and expansions}
\label{app:conv}

In this appendix we collect the weak-coupling expansions of the flux-tube kernel, of the first row of its resolvent, and of the Bessel charges; the script \texttt{check\_series.py} (App.~\ref{app:numerics}) reproduces the series derived from them. They are used throughout the main text, starting with the definition of the flux-tube kernel in Sect.~\ref{sect:FluxTubeEqCuspOct}, the Bessel charges in Sect.~\ref{sec:bessel}, and the perturbative checks of App.~\ref{sec:checks}.

\paragraph{Flux-tube kernel.} Expanding the product of Bessel functions $\mathsf J_i\mathsf J_j$ in \eqref{eq:Imatrix} and using
\begin{equation}
\int_0^\infty dt\,\frac{t^{n-1}}{\e^t-1}=(n-1)!\,\zeta(n),
\end{equation}
the entries of the flux-tube kernel \eqref{eq:BESkernel} read
\begin{alignat}{3}
&\K_{11}=\tfrac{\pi^2}3g^2-\tfrac2{15}\pi^4g^4+\dots,\qquad &&\K_{12}=4\zeta_3g^3+\dots,\qquad &&\K_{13}=\tfrac{\pi^4}{15}g^4+\dots,\nonumber\\
&\K_{22}=\tfrac{\pi^4}{15}g^4-\tfrac{16}{189}\pi^6g^6+\tfrac{14}{135}\pi^8g^8+\dots,\qquad &&\K_{24}=\tfrac4{189}\pi^6g^6-\tfrac{32}{675}\pi^8g^8+\dots,&&\nonumber\\
&\K_{33}=\tfrac4{189}\pi^6g^6-\tfrac1{45}\pi^8g^8+\dots,&&&&\nonumber\\
&\K_{44}=\tfrac{\pi^8}{135}g^8+\dots&&&&
\end{alignat}
The first row of the resolvent, Eq.~\eqref{eq:Rrow}, starts as
\begin{equation}
R_1=1-\frac{\pi^2}3g^2+\dots,\qquad R_2=-4\zeta_3g^3+\dots,\qquad R_3=-\frac{\pi^4}{15}g^4+\dots
\end{equation}

\paragraph{Bessel charges.} In the notation \eqref{eq:psinotation}, the series \eqref{eq:kappa} gives for the first few charges
\begin{align}
\kappa_2&=\tfrac{g^2}2\psi^{(1)}-\tfrac{g^4}6\psi^{(3)}+\tfrac{g^6}{48}\psi^{(5)}-\tfrac{g^8}{720}\psi^{(7)}+\dots,\nonumber\\
\kappa_3&=-\tfrac{g^3}6\psi^{(2)}+\tfrac{g^5}{24}\psi^{(4)}-\tfrac{g^7}{240}\psi^{(6)}+\dots,\\
\kappa_4&=\tfrac{g^4}{24}\psi^{(3)}-\tfrac{g^6}{120}\psi^{(5)}+\dots\nonumber
\end{align}
The odd-order polygammas are polynomials in $\tau=\tanh\pi u$:
\begin{equation}
\psi^{(1)}=\frac{\pi^2}2(1-\tau^2),\qquad \psi^{(3)}=\pi^4(1-4\tau^2+3\tau^4),\qquad \psi^{(5)}=\pi^6(8-68\tau^2+120\tau^4-60\tau^6).
\end{equation}

\paragraph{Born covariances.} On the plateau, per bridge, the Born covariances of the hole energy $E$, Eq.~\eqref{eq:Edef}, and of the polygamma statistics with the power sums $P_k=\sum_i\tau_i^k$, Eq.~\eqref{eq:Pk}, are
\begin{align}
\Cov_0(E,P_2)&=\frac{2\zeta_3}{\pi^2},\qquad \Cov_0(E,P_4)=\frac{8\zeta_3}{3\pi^2}-\frac{4\zeta_5}{\pi^4},\qquad \Cov_0(E,P_6)=\frac{46\zeta_3}{15\pi^2}-\frac{8\zeta_5}{\pi^4}+\frac{6\zeta_7}{\pi^6},\nonumber\\
\Cov_0(\psi^{(2)},P_2)&=\frac{24\zeta_5}{\pi^2},\qquad \Cov_0(\psi^{(4)},P_2)=\frac{720\zeta_7}{\pi^2},\qquad \Cov_0(\psi^{(6)},P_2)=\frac{40320\zeta_9}{\pi^2},
\end{align}
where $\psi^{(n)}$ stands for the statistic $\Psi_n=\sum_i\psi^{(n)}_i$. The covariances of the $\Psi_n$ among themselves are given by the Hankel matrix \eqref{eq:hankel}, e.g.,
\begin{equation}
\Var_0(\Psi_1)=\frac{\pi^4}{30},\qquad \Cov_0(E,\Psi_2)=\frac{\pi^4}{30}.
\end{equation}

\section{Details of the channel collapse}
\label{app:collapse}

In this appendix we give the details behind the collapse of R-symmetry representations in Sect.~\ref{sec:polarized}, Eq.~\eqref{eq:collapse}: the exact decomposition for $K=6$ and the three-loop check of the suppression of the competitors of the null frame.

\paragraph{The case $K=6$.} We denote by $\widetilde F_j$ the squares with $j$ units of diagonal R-symmetry propagators, $b_{13}=b_{24}=j$, which compete with the null frame $F_{K/2}$ in the channel functions. For $K=6$ we have $n_0=2$ and the null frame is $F_3$. We find exactly
\begin{align}
\frac{v^3}{u^3}A_{20}\Big|_{u^3}&=\tfrac1{30}F_3-\tfrac1{60}\,v\,\widetilde F_1+\tfrac1{30}\,v^2\widetilde F_2,\nonumber\\
\frac{v^3}{u^3}A_{21}\Big|_{u^3}&=-\tfrac1{20}F_3+\tfrac1{20}\,v^2\widetilde F_2,\\
\frac{v^3}{u^3}A_{22}\Big|_{u^3}&=\tfrac1{60}F_3+\tfrac1{60}\,v\,\widetilde F_1+\tfrac1{60}\,v^2\widetilde F_2.\nonumber
\end{align}
The null frame $F_3$ enters with the weights $w_{2m}$ of \eqref{eq:wnmdef}, while the squares with diagonal R-symmetry propagators, $\widetilde F_1$ and $\widetilde F_2$, are suppressed by $v$ and $v^2$.

\paragraph{Three-loop check of the competitors.} We take $K$ large enough that all reduced bridges of the square are at least $2$.
\begin{itemize}
\item The first competitor $\widetilde F_1$ has $b_{13}=b_{24}=1$ and all other reduced bridges at least $2$. At two loops it vanishes, since all $b_{ij}\ge1$ \cite{Chicherin:2015edu}. At three loops, the corresponding entry of Table~2 of \cite{Chicherin:2015edu} gives
\begin{equation}
\widetilde F^{(3)}_1=-2\,x_{13}^2x_{24}^2\,L_{13;24}.
\end{equation}
\item The null frame at three loops is \cite{Chicherin:2015edu}
\begin{equation}
F^{(3)}_{K/2}=x_{13}^2x_{24}^2\big[2x_{13}^2x_{24}^2\,(g\times h)_{13;24}+6L_{13;24}\big].
\end{equation}
\item Both are log-type with the same maximal power of logarithms, so the suppression of the competitor is exactly one power of $v$.
\item The competitors $\widetilde F_j$ with $j\ge2$ have all $b_{ij}\ge2$ for large $K$ and vanish at three loops \cite{Chicherin:2015edu}.
\end{itemize}

\section{The Born hole gas: proofs and evidence}
\label{app:bornproofs}

In this appendix we prove the statements of Sect.~\ref{sec:born} and collect the numerical evidence for those that are not proven. We follow the order of Sect.~\ref{sec:born}. The numerical statements can be reproduced with the script \texttt{check\_born\_ensemble.py} (App.~\ref{app:numerics}).

\paragraph{Biorthogonality, Eq.~\eqref{eq:biorthpoly}.} We put $\tau=\tanh y$ and $s=1/z$. With the identities
\begin{equation}
\coth s-\tanh y=\frac{\cosh(s-y)}{\sinh s\cosh y},\qquad \tanh y+\tanh(s-y)=\frac{\sinh s}{\cosh y\cosh(s-y)},
\end{equation}
the generating function \eqref{eq:genfun}, integrated against a power of $a={\rm artanh}\,\tau$, becomes
\begin{equation}
\int_{-1}^1d\tau\,\frac{({\rm artanh}\,\tau)^j}{\coth s-\tau}=\int_{-\infty}^\infty dy\,y^j\big[\tanh y-\tanh(y-s)\big]\equiv\mathcal I_j(s).
\end{equation}
The integrand decays exponentially, since the bracket vanishes as $y\to\pm\infty$. Differentiating,
\begin{equation}
\partial_s\mathcal I_j(s)=\int dy\,y^j\sech^2(y-s)=\int dy\,(y+s)^j\sech^2y ,
\end{equation}
which is a polynomial of degree $j$ in $s$. Together with $\mathcal I_j(0)=0$, this shows that $\mathcal I_j$ is a polynomial of degree $j+1$ in $s=1/z$; for example,
\begin{equation}
\mathcal I_0=2s,\qquad \mathcal I_1=s^2,\qquad \mathcal I_2=\frac{\pi^2}6s+\frac23s^3 .
\end{equation}
Its expansion in $z^{-1}$ therefore stops at $z^{-j-1}$, and comparing with \eqref{eq:genfun} gives $\int d\tau\,p_i\,a^j=0$ for $i>j$.

\paragraph{Normalization, Eq.~\eqref{eq:andreev}.} Replacing the rows $\tau^i$ of the moment matrix $\mathbb V_{ij}=\int d\tau\,\tau^i a^j$ by the monic biorthogonal polynomials $p_i(\tau)=\tau^i+\dots$ does not change its determinant. By \eqref{eq:biorthpoly} the new matrix is upper triangular, so
\begin{equation}
\det\mathbb V=\prod_{i=0}^{N-1}\int d\tau\,p_i\,a^i .
\end{equation}
The dual polynomials \eqref{eq:qdual} have the leading term $q_i(a)=\frac{i+1}2\,a^i+\dots$ and satisfy $\int d\tau\,p_iq_i=1$. Since $p_i$ is orthogonal to all lower powers of $a$, this gives $\int d\tau\,p_i\,a^i=\frac2{i+1}$, and hence
\begin{equation}
\det\mathbb V=\prod_{i=0}^{N-1}\frac2{i+1}=\frac{2^N}{N!}\qquad\text{for every }N.
\end{equation}

\paragraph{The recurrence, Eq.~\eqref{eq:recurrence}.} Using the inclusion/exclusion principle, we write 
\begin{align}
\tau=\coth(1/z)-\big(\coth(1/z)-\tau\big)
\, , 
\end{align}
multiply \eqref{eq:genfun} by it, and compare the coefficients of $z^{-i-1}$.

\paragraph{The plateau, Eq.~\eqref{eq:szego}.} Let $f(\mathcal J)$ be the matrix of multiplication by $f(\tau)$ in the basis $p_i$. For a polynomial $f$ of degree $d$, it coincides with the Toeplitz matrix of the symbol \eqref{eq:symbol} except in its first $d$ rows. The covariance of two linear statistics in a biorthogonal ensemble is
\begin{equation}
\Cov_0(X_f,X_g)=\sum_{i<N\le k}f(\mathcal J)_{ik}\,g(\mathcal J)_{ki}.
\end{equation}
It only involves entries with $k-i\le d$, a finite sum near the diagonal at index $N$. For $N>d$ this sum is $N$-independent and equals $\sum_kkF_kG_{-k}$; the sum stops at $k=d$, the highest positive power of $F(z)$. The vanishing of the higher cumulants for Toeplitz recurrence matrices is the combinatorial theorem of \cite{Breuer:2013,Lambert:2015}.

\paragraph{Evidence for the Hankel covariance, Eq.~\eqref{eq:hankel}.}
\begin{itemize}
\item For odd $a$, $b$ both statistics are polynomials. Equation \eqref{eq:szego} reproduces \eqref{eq:hankel} exactly (symbolically) for all odd $a,b\le5$; for example,
\begin{equation}
\Var_0(\Psi_5)=\frac{88448}{4095}\,\pi^{12}=H(10).
\end{equation}
\item For even $a$ or $b$, the plateau values agree with \eqref{eq:hankel} to 40 digits for all pairs with $a,b\le8$ and $N=10$--14.
\item For non-polynomial test functions the plateau is approached as $N\to\infty$ rather than reached at finite $N$. For $f(u)=g(u)=1/(1+u^2)$, with cosine transform $\hat f=\e^{-t}$, the prediction of \eqref{eq:BESform} is $\frac12\big[\frac14-\frac19\big]$. It is approached with deviations $2.0\times10^{-4}$, $3.8\times10^{-5}$ and $6.4\times10^{-6}$ at $N=16$, $20$ and $24$, and the third cumulant decays similarly.
\end{itemize}

\paragraph{The Bessel-charge covariance, Eq.~\eqref{eq:CovKI}.} Symbolically, \eqref{eq:CovKI} follows from \eqref{eq:hankel} for all $i,j\le4$ through $g^{10}$.

\section{Proofs of the exact identities}
\label{app:exactproofs}

In this appendix we prove the statements of Sect.~\ref{sec:crosscoupling}; the script \texttt{check\_mode\_identities.py} (App.~\ref{app:numerics}) verifies them numerically: the symmetry and the first row of the coupling \eqref{eq:Mexact}, the two mode identities \eqref{eq:twoidentities}, and the determinant identities \eqref{eq:detid} used in Sect.~\ref{sec:constant}.

\paragraph{Notation.} We introduce the diagonal matrix $\mathbb P\equiv\mathbb D\mathbb Q$, whose even and odd blocks are
\begin{equation}
\mathbb P_{\rm e}=\mathbb Q_{\rm e},\qquad \mathbb P_{\rm o}=-\mathbb Q_{\rm o},
\end{equation}
the projectors $\Pi_{\rm e}$, $\Pi_{\rm o}$ on even and odd indices, and the matrix
\begin{equation}
\mathbb S\equiv\mathbb P\,\K,\qquad \mathbb S_{ij}=(-1)^i\,i\cdot2j\,(-1)^{j(i+1)}\,\mathbb I_{ij}.
\end{equation}

\paragraph{Symmetry and first row of $\mathbb M$.} The matrix $\mathbb S$ is symmetric, since $(-1)^{i+j(i+1)}=(-1)^{j+i(j+1)}$, i.e., $i+ij+j=j+ij+i$. Hence $\mathbb Q\mathbb D\K^n$ is symmetric for every $n$, and so is $\mathbb Q\mathbb D(1+\K)^{-1}$. This proves that $\mathbb M$ is symmetric. Its first row follows from
\begin{equation}
\big[\mathbb Q\mathbb D(1+\K)^{-1}\big]_{1j}=-R_j .
\end{equation}

\paragraph{Dictionary.} In block form (even, odd) we have 
\begin{align}
\mathbb S=2\mathbb Q\,\Sigma\,\mathbb Q 
\qquad\text{with}\qquad
\Sigma=\begin{pmatrix}\mathbb I_{\rm ee}&-\mathbb I_{\rm eo}\\-\mathbb I_{\rm oe}&-\mathbb I_{\rm oo}\end{pmatrix}
\end{align}
hence
\begin{equation}
\mathbb I=\mathbb Q^{-1}\big(\Pi_{\rm e}\mathbb S\Pi_{\rm e}-\tfrac12\mathbb S\big)\mathbb Q^{-1}\equiv\mathbb Q^{-1}\mathbb B\,\mathbb Q^{-1}.
\end{equation}
The quantities entering the mode identities translate as follows. With $\mathbb G\equiv(\mathbb P+\mathbb S)^{-1}$, which is symmetric,
\begin{equation}
1+\K=\mathbb P^{-1}(\mathbb P+\mathbb S),\qquad G_{\rm cusp}=\mathbb P_{11}\mathbb G_{11}=-\mathbb G_{11},\qquad R=(1+\K^T)^{-1}e_1=\mathbb P\,\mathbb G\,e_1 .
\end{equation}
The octagon kernel involves the parity-block-diagonal part $\mathbb S_{\rm bd}\equiv\Pi_{\rm e}\mathbb S\Pi_{\rm e}+\Pi_{\rm o}\mathbb S\Pi_{\rm o}$:
\begin{equation}
\K_{\rm oct}=\K+\mathbb D\K\mathbb D=\mathbb P^{-1}\big(\mathbb S+\mathbb D\mathbb S\mathbb D\big)=2\,\mathbb P^{-1}\mathbb S_{\rm bd},\qquad G_{\rm oct}=-\big[(\mathbb P+2\mathbb S_{\rm bd})^{-1}\big]_{11}.
\end{equation}
Finally, the mode matrix \eqref{eq:Npm} and the hole tilt read
\begin{equation}
\mathbb N_+=2\mathbb Q\mathbb D\,\mathbb G\,\mathbb P=2\,\mathbb P\,\mathbb G\,\mathbb P,\qquad \mathbb L=8\,\mathbb Q_{\rm e}(\mathbb Q_{\rm e}+2\mathbb S_{\rm ee})^{-1}\mathbb Q_{\rm e}.
\end{equation}
With $r=-4gR$, the identities \eqref{eq:twoidentities} to be proven become
\begin{equation}
2R^T(\mathbb I^{-1}-\mathbb N_+)^{-1}R=G_{\rm cusp}-G_{\rm oct},\qquad 2R^T(\mathbb I^{-1}-\mathbb L+\mathbb N_+)^{-1}R=1-G_{\rm cusp} .
\label{eq:toprove}
\end{equation}

\paragraph{Symmetric mode.} In the dictionary, $\mathbb I^{-1}-\mathbb N_+=\mathbb Q\big[\mathbb B^{-1}-2\mathbb D\mathbb G\mathbb D\big]\mathbb Q$, so that
\begin{equation}
R^T(\mathbb I^{-1}-\mathbb N_+)^{-1}R=e_1^T\,\mathbb G\,\big[\mathbb Z-2\mathbb G\big]^{-1}\mathbb G\,e_1,\qquad \mathbb Z\equiv\mathbb D\mathbb B^{-1}\mathbb D .
\end{equation}
The resolvent identity
\begin{equation}
\mathbb G(\mathbb Z-2\mathbb G)^{-1}\mathbb G=\tfrac12\Big[\big(\mathbb G^{-1}-2\mathbb Z^{-1}\big)^{-1}-\mathbb G\Big]
\end{equation}
follows from $\mathbb Z(\mathbb Z-2\mathbb G)^{-1}\mathbb G=\mathbb G+2\mathbb G(\mathbb Z-2\mathbb G)^{-1}\mathbb G$. It gives
\begin{equation}
2R^T(\mathbb I^{-1}-\mathbb N_+)^{-1}R=\big[(\mathbb G^{-1}-2\mathbb D\mathbb B\mathbb D)^{-1}\big]_{11}-\mathbb G_{11}.
\end{equation}
The matrix in the first term is block-diagonal in parity,
\begin{equation}
\mathbb G^{-1}-2\mathbb D\mathbb B\mathbb D=\mathbb P+\mathbb S-2\Pi_{\rm e}\mathbb S\Pi_{\rm e}+\mathbb D\mathbb S\mathbb D=\mathbb P+2\Pi_{\rm o}\mathbb S\Pi_{\rm o},
\end{equation}
and its odd block coincides with that of $\mathbb P+2\mathbb S_{\rm bd}$. Since the index $1$ is odd,
\begin{equation}
\big[(\mathbb P+2\Pi_{\rm o}\mathbb S\Pi_{\rm o})^{-1}\big]_{11}=\big[(\mathbb P+2\mathbb S_{\rm bd})^{-1}\big]_{11}=-G_{\rm oct},
\end{equation}
and the left-hand side of the first identity in \eqref{eq:toprove} equals $G_{\rm cusp}-G_{\rm oct}$. $\square$

\paragraph{Antisymmetric mode.} We introduce the even-block matrix $\mathbb E\equiv(\mathbb Q_{\rm e}+2\mathbb S_{\rm ee})^{-1}$ and
\begin{equation}
\mathbb B'\equiv\mathbb D\mathbb B\mathbb D=\frac12\begin{pmatrix}\mathbb S_{\rm ee}&\mathbb S_{\rm eo}\\\mathbb S_{\rm oe}&-\mathbb S_{\rm oo}\end{pmatrix},\qquad \mathbb Z'\equiv\mathbb B'^{-1}-8\mathbb E .
\end{equation}
Then
\begin{equation}
\mathbb I^{-1}-\mathbb L+\mathbb N_+=\mathbb Q\,\big[\mathbb B^{-1}-8\mathbb E+2\mathbb D\mathbb G\mathbb D\big]\,\mathbb Q,\qquad
R^T(\mathbb I^{-1}-\mathbb L+\mathbb N_+)^{-1}R=e_1^T\,\mathbb G\,[\mathbb Z'+2\mathbb G]^{-1}\mathbb G\,e_1 .
\end{equation}
The resolvent identity with the opposite sign gives
\begin{equation}
2R^T(\mathbb I^{-1}-\mathbb L+\mathbb N_+)^{-1}R=\mathbb G_{11}-\big[\Omega^{-1}\big]_{11},\qquad \Omega\equiv\mathbb P+\mathbb S+2\mathbb Z'^{-1}.
\end{equation}
Woodbury's identity \cite{Woodbury:1950}, applied to the even-block perturbation, gives
\begin{equation}
\mathbb Z'^{-1}=\mathbb B'+8\,\mathbb B'\Pi_{\rm e}\big(\tfrac18\mathbb E^{-1}-\mathbb B'_{\rm ee}\big)^{-1}\Pi_{\rm e}\mathbb B',\qquad \tfrac18\mathbb E^{-1}-\mathbb B'_{\rm ee}=\tfrac18\big(\mathbb Q_{\rm e}-2\mathbb S_{\rm ee}\big).
\label{eq:woodbury}
\end{equation}
With $\mathbb W\equiv(\mathbb Q_{\rm e}-2\mathbb S_{\rm ee})^{-1}$ this becomes
\begin{equation}
\mathbb Z'^{-1}=\mathbb B'+2\begin{pmatrix}\mathbb S_{\rm ee}\\\mathbb S_{\rm oe}\end{pmatrix}\mathbb W\begin{pmatrix}\mathbb S_{\rm ee}&\mathbb S_{\rm eo}\end{pmatrix}.
\end{equation}
Using $1+2\mathbb W\mathbb S_{\rm ee}=\mathbb W\mathbb Q_{\rm e}$ and $\mathbb Q_{\rm e}+2\mathbb S_{\rm ee}\mathbb W\mathbb Q_{\rm e}=\mathbb Q_{\rm e}\mathbb W\mathbb Q_{\rm e}$, we find
\begin{equation}
\Omega=\begin{pmatrix}\mathbb Q_{\rm e}\mathbb W\mathbb Q_{\rm e}&2\mathbb Q_{\rm e}\mathbb W\mathbb S_{\rm eo}\\2\mathbb S_{\rm oe}\mathbb W\mathbb Q_{\rm e}&\mathbb P_{\rm o}+4\mathbb S_{\rm oe}\mathbb W\mathbb S_{\rm eo}\end{pmatrix}.
\label{eq:Omega}
\end{equation}
The Schur complement \cite{Zhang:2005schur} of the even block is
\begin{equation}
\mathbb P_{\rm o}+4\mathbb S_{\rm oe}\mathbb W\mathbb S_{\rm eo}-4\mathbb S_{\rm oe}\mathbb W\mathbb S_{\rm eo}=\mathbb P_{\rm o}.
\end{equation}
Therefore $[\Omega^{-1}]_{11}=1/\mathbb P_{11}=-1$, and the left-hand side of the second identity in \eqref{eq:toprove} equals $\mathbb G_{11}+1=1-G_{\rm cusp}$. $\square$

\paragraph{Where the constants of the hole tilt enter.} The cancellation in the Schur complement relies on the second relation in \eqref{eq:woodbury}, i.e., on $\frac18\mathbb E^{-1}-\mathbb B'_{\rm ee}\propto\mathbb Q_{\rm e}-2\mathbb S_{\rm ee}$. This requires both the normalization $8$ and the tilt $c=2$ of the hole tilt matrix $\mathbb L$.

\paragraph{The determinant identities \eqref{eq:detid}.} We write
\begin{equation}
\det(1\pm\mathbb C\mathbb M)=\frac{\det(\mathbb A\pm\mathbb M)}{\det\mathbb A},\qquad \mathbb A=\mathbb I^{-1}-\tfrac12\mathbb L,\quad \mathbb A+\mathbb M=\mathbb I^{-1}-\mathbb N_+,\quad \mathbb A-\mathbb M=\mathbb I^{-1}-\mathbb L+\mathbb N_+,
\end{equation}
and use the dictionary above. Three determinants are needed.
\begin{enumerate}
\item Since $\frac12\mathbb L=4\,\mathbb Q\,\mathbb E\,\mathbb Q$ and $\mathbb E$ acts on the even block,
\begin{equation}
\det\mathbb A=\det(\mathbb Q)^2\det(\mathbb B^{-1}-4\mathbb E)=\frac{\det(\mathbb Q)^2}{\det\mathbb B}\det\!\big(1_{\rm e}-2\mathbb S_{\rm ee}\mathbb E\big)=\frac{\det(\mathbb Q)^2\det\mathbb Q_{\rm e}}{\det\mathbb B\,\det(\mathbb Q_{\rm e}+2\mathbb S_{\rm ee})}.
\end{equation}
\item For the symmetric mode, using $\det(\mathbb B'^{-1}-2\mathbb G)=\det\mathbb G\,\det(\mathbb G^{-1}-2\mathbb B')/\det\mathbb B$ and $\mathbb G^{-1}-2\mathbb B'=\mathbb P+2\Pi_{\rm o}\mathbb S\Pi_{\rm o}$,
\begin{equation}
\det(\mathbb A+\mathbb M)=\det(\mathbb Q)^2\,\frac{\det\mathbb G\,\det\mathbb Q_{\rm e}\,\det(\mathbb P_{\rm o}+2\mathbb S_{\rm oo})}{\det\mathbb B}.
\end{equation}
The ratio to the first determinant is
\begin{equation}
\frac{\det(\mathbb A+\mathbb M)}{\det\mathbb A}=\det\mathbb G\,\det(\mathbb P+2\mathbb S_{\rm bd})=\frac{\det(1+\K_{\rm oct})}{\det(1+\K)},
\end{equation}
where we used $\det(\mathbb P+2\mathbb S_{\rm bd})=\det\mathbb P\,\det(1+\K_{\rm oct})$ and $\det\mathbb G\,\det\mathbb P=1/\det(1+\K)$. This proves the first identity.
\item For the antisymmetric mode,
\begin{equation}
\det(\mathbb A-\mathbb M)=\det(\mathbb Q)^2\det(\mathbb Z'+2\mathbb G)=\det(\mathbb Q)^2\det\mathbb Z'\,\det\mathbb G\,\det\Omega .
\end{equation}
From \eqref{eq:Omega}, $\det\Omega=\det(\mathbb Q_{\rm e})^2\det\mathbb W\det\mathbb P_{\rm o}$, and
\begin{equation}
\det\mathbb Z'=\frac{\det(1_{\rm e}-4\mathbb S_{\rm ee}\mathbb E)}{\det\mathbb B}=\frac1{\det\mathbb W\,\det(\mathbb Q_{\rm e}+2\mathbb S_{\rm ee})\,\det\mathbb B}.
\end{equation}
The ratio to the first determinant is
\begin{equation}
\frac{\det(\mathbb A-\mathbb M)}{\det\mathbb A}=\det\mathbb G\,\det\mathbb Q_{\rm e}\,\det\mathbb P_{\rm o}=\det\mathbb G\,\det\mathbb P=\frac1{\det(1+\K)} ,
\end{equation}
which proves the second identity.
\end{enumerate}

\section{Numerical confirmation of the exact solution}
\label{sec:numconf}

In this appendix we confirm numerically the central result of Sect.~\ref{sec:crosscoupling}, namely that the coupling \eqref{eq:Mexact} solves 
the two-channel problem, independently of the algebraic proof of App.~\ref{app:exactproofs}, and we show that natural alternatives to it fail. 
We evaluate both sides of the mode identities \eqref{eq:twoidentities} at finite coupling, with the Gram matrix $\mathbb I_{ij}(g)$ computed 
by direct quadrature and the charges truncated at $j\le J$.

\noindent The results, with 50-digit quadrature, are:
\begin{center}
\begin{tabular}{llll}
\toprule
$g$ & $J$ & $\Var_{T_0}(Q_+)/{\rm target}-1$ & $\Var_{T_0}(Q_-)/{\rm target}-1$\\
\midrule
$0.1$ & 12 & $<10^{-20}$ & $<10^{-20}$\\
$0.3$ & 14 & $<10^{-20}$ & $<10^{-20}$\\
$0.5$ & 18 & $2.7\times10^{-51}$ & $0$\\
\bottomrule
\end{tabular}
\end{center}
Natural alternatives fail at $g=0.5$:
\begin{center}
\begin{tabular}{lll}
\toprule
replacing $\mathbb N_+$ by & $\Var_{T_0}(Q_+)$ ratio & $\Var_{T_0}(Q_-)$ ratio\\
\midrule
$2\mathbb Q(1+\K)^{-1}$ (no $\mathbb D$) & $2.03$ & $0.47$\\
$2\mathbb Q\mathbb D$ (no kernel) & $0.86$ & $1.56$\\
$2\mathbb Q\mathbb D(1+\K_{\rm oct})^{-1}$ (octagon kernel) & $1.04$ & $0.92$\\
\bottomrule
\end{tabular}
\end{center}

\section{The polygamma sector}
\label{sec:polygamma}

In this appendix we analyze the Born covariances of the polygamma statistics $\Psi_{2m}$ and $E$, which are not polynomials in $\tau$ and are therefore not covered by the Toeplitz argument of Sect.~\ref{sec:plateau}. The results are summarized in Sect.~\ref{sec:polysummary}. We first set up the multiplication matrices, then derive closed forms for the dual polynomials and for all matrix elements, and finally isolate the step that remains open. The numerical statements can be reproduced with the script \texttt{check\_polygamma\_sector.py} (App.~\ref{app:numerics}).

\paragraph{Multiplication matrices.} For any statistic $g$ we define its matrix in the biorthogonal basis,
\begin{equation}
(\mathcal G_g)_{ij}=\int_{-1}^1d\tau\,p_i(\tau)\,g(\tau)\,q_j(a),\qquad a={\rm artanh}\,\tau ,
\end{equation}
where $q_j$ are the dual polynomials. The covariance \eqref{eq:detcov} then becomes
\begin{equation}
\Cov_0(X_f,X_g)=\sum_{i<N\le j}(\mathcal G_f)_{ij}(\mathcal G_g)_{ji}.
\label{eq:covGG}
\end{equation}
For a polynomial $f$, $\mathcal G_f=f(\mathcal J)$ is Toeplitz up to finitely many rows (Sect.~\ref{sec:toeplitz}). For polygamma statistics we find numerically, to 40 digits and for all rows beyond the first few, two properties.
\begin{enumerate}[label=(\roman*)]
\item \emph{The lower part is exactly Toeplitz}, $(\mathcal G_g)_{i,i-k}=G_{-k}$ for $k\ge0$, with the coefficients of the symbol
\begin{equation}
G(z)=\tfrac12\Big[\psi^{(n)}\Big(\frac{i}{\pi z}\Big)+\psi^{(n)}\Big(1-\frac{i}{\pi z}\Big)\Big]\qquad\text{for }g=\psi^{(n)} .
\label{eq:polysymbol}
\end{equation}
This is the analytic continuation of $\psi^{(n)}$ under $\tau=\tanh\pi u=\coth(1/z)$, which maps $\frac12+iu\mapsto\frac i{\pi z}$. For example, for $g=\psi^{(2)}$,
\begin{equation}
G_0=-2\zeta_3,\qquad G_{-2}=1.26075297\dots,\qquad G_{-4}=-0.31055087\dots,
\end{equation}
all matching the matrix diagonals; $G_0$ is the bulk density. The same holds for $g=E$.
\item \emph{The upper part is not Toeplitz.} Its diagonals are rational multiples of $\pi^d$ that depend on the row index. For instance,
\begin{equation}
(\mathcal G_{\psi^{(2)}})_{i,i+2}=\frac{2\pi^2}{i+1},\qquad(\mathcal G_{\psi^{(2)}})_{i,i+4}=-\frac{(i+2)\pi^4}6,\qquad(\mathcal G_E)_{i,i+2}=\frac{(i+2)\pi^2}{12},
\end{equation}
the last being the entry of the recurrence matrix of the dual variable $a$.
\end{enumerate}

\paragraph{Consequences.}
\begin{itemize}
\item \emph{Mixed pairs.} If $f$ is a polynomial (hyperbolic statistic) and $g$ a polygamma, the sum \eqref{eq:covGG} involves only the upper part of $\mathcal G_f$, which is finite and Toeplitz, and the lower part of $\mathcal G_g$, which is Toeplitz by property~(i). Hence, as for polynomials,
\begin{equation}
\Cov_0(X_f,X_g)=\sum_kk\,F_kG_{-k}.
\end{equation}
With \eqref{eq:polysymbol} this reproduces $H(a+b)$ for all odd $a$ and even $b$ with $a,b\le6$, checked to 30 digits; e.g., $\Cov_0(\Psi_1,\Psi_2)=-12\zeta_5$. The odd--even covariances therefore follow from the Toeplitz structure, modulo property~(i).
\item \emph{Polygamma pairs.} For two polygammas the sum \eqref{eq:covGG} pairs the non-Toeplitz upper part of one matrix with the Toeplitz lower part of the other. The symbol formula alone gives zero for these pairs, while the true plateau value is $H(a+b)\ne0$. The entire even--even covariance therefore comes from the non-Toeplitz upper part. Its entries grow with the row index, so the sum over $j$ is not a finite window and must be resummed.
\end{itemize}

\paragraph{Dual polynomials.} The dual biorthogonal polynomials turn out to be remarkably simple,
\begin{equation}
q_j(a)=\frac1\pi\,{\rm Im}\Big[\Big(a+\frac{i\pi}2\Big)^{j+1}\Big]=\frac1\pi\,\sin\!\Big(\frac\pi2\partial_a\Big)\,a^{j+1},
\label{eq:qdual}
\end{equation}
normalized so that $\int_{-1}^1d\tau\,p_i(\tau)\,q_j({\rm artanh}\,\tau)=\delta_{ij}$. To see this, we introduce the transform
\begin{equation}
T[q](s)\equiv\int_{-1}^1d\tau\,\frac{q({\rm artanh}\,\tau)}{\coth s-\tau}=\int_{-\infty}^\infty dy\,q(y)\big[\tanh y-\tanh(y-s)\big].
\end{equation}
By \eqref{eq:genfun}, biorthogonality is equivalent to $T[q_j](s)=s^{j+1}$. For an exponential, $q=\e^{\nu y}$ with $|{\rm Re}\,\nu|<2$, differentiating in $s$ and using $\int dy\,\e^{\nu y}\sech^2y=\pi\nu/\sin(\pi\nu/2)$ gives
\begin{equation}
T[\e^{\nu y}](s)=\frac{\pi\big(\e^{\nu s}-1\big)}{\sin(\pi\nu/2)} .
\label{eq:Tnu}
\end{equation}
Hence, on polynomials,
\begin{equation}
T[q](s)=\int_0^sd\sigma\,(\mathcal Dq)(\sigma),\qquad \mathcal D=\frac{\pi\partial}{\sin(\frac\pi2\partial)} .
\end{equation}
The condition $T[q_j]=s^{j+1}$ becomes $\mathcal Dq_j=(j+1)\sigma^j$, whose polynomial solution is \eqref{eq:qdual}.

\paragraph{Matrix elements.} Every matrix element of a statistic in the biorthogonal basis is a single integral. For any statistic $g(y)$ of polynomial growth, with $y={\rm artanh}\,\tau=\pi u$,
\begin{equation}
(\mathcal G_g)_{ij}=\frac1{(i+1)!}\int_{-\infty}^\infty dy\,\sech^2y\;\partial_y^{\,i}\big[g(y)\,q_j(y)\big].
\label{eq:Gelem}
\end{equation}
To derive it, we start from the generating function
\begin{equation}
\sum_iw^{-i-1}\int d\tau\,p_i\,g\,q_j=\int dy\,g(y)\,q_j(y)\big[\tanh y-\tanh(y-s)\big],
\end{equation}
expand
\begin{equation}
\tanh y-\tanh(y-s)=\sum_{n\ge1}\frac{(-1)^{n+1}s^n}{n!}\,\tanh^{(n)}(y),
\end{equation}
read off the coefficient of $s^{i+1}$, and integrate by parts $i$ times. The boundary terms vanish because $\tanh^{(n)}$ decays exponentially for $n\ge1$. We also checked both \eqref{eq:qdual} and \eqref{eq:Gelem} numerically against the LU construction of the biorthogonal basis; \eqref{eq:Gelem} reproduces the matrix entries of $\psi^{(2)}$, Toeplitz and non-Toeplitz alike, to 15 digits.

\paragraph{Operator form.} The exponential statistics $\e^{\lambda y}$ are fully solvable, and this gives a compact way of handling all statistics at once. Combining \eqref{eq:Tnu} with the exponential generating function of the dual polynomials,
\begin{equation}
\sum_j\frac{\nu^{j+1}}{(j+1)!}\,q_j(y)=\frac{\sin(\pi\nu/2)}\pi\,\e^{\nu y},
\end{equation}
which follows from \eqref{eq:qdual}, we find
\begin{equation}
\sum_{i,j\ge0}(\mathcal G_{\e^{\lambda y}})_{ij}\,s^{i+1}\frac{\nu^{j+1}}{(j+1)!}=\frac{\sin(\pi\nu/2)}{\sin(\pi(\lambda+\nu)/2)}\Big(\e^{(\lambda+\nu)s}-1\Big).
\end{equation}
Reading $\e^{s\nu}$ as the identity, multiplication by $\e^{\lambda s}$ and by a function of $\nu$ become the operators $\e^{\lambda s}$ and $R_\lambda(\partial_s)$, with $R_\lambda(\partial)=\sin(\frac\pi2\partial)/\sin(\frac\pi2(\partial+\lambda))$. Since $\e^{\lambda s}R_\lambda(\partial_s)=W^{-1}\e^{\lambda s}W$, we obtain, on power series in $s$ (with $s^{i+1}\leftrightarrow p_i$),
\begin{equation}
\mathcal G_{\e^{\lambda y}}=W^{-1}\,\e^{\lambda s}\,W,\qquad W=\sin\big(\tfrac\pi2\partial_s\big),
\label{eq:Wconj}
\end{equation}
so that multiplication by \emph{any} statistic $g(y)$ acts as $W^{-1}g(s)W$. This is a Heisenberg-type representation. Numerically, it reproduces the matrix of $\e^{0.3y}$ built from the LU construction to 15--18 digits. As a by-product it explains the recurrence of the dual variable: the derivative $\frac{d}{d\lambda}$ at $\lambda=0$ gives entries $\frac i{i+1}$ below and $\frac{(i+2)\pi^2}{12}$ above the diagonal. In this language, the covariance becomes
\begin{equation}
\Cov_0(X_f,X_g)={\rm tr}\big(\tilde P_N\,f\,(1-\tilde P_N)\,g\big),\qquad \tilde P_N=W P_NW^{-1},
\end{equation}
where $f$, $g$ act by multiplication on power series in $s$, and $\tilde P_N$ is the oblique projection onto polynomials of degree $<N$ along ${\rm span}\{{\rm Im}(s+\frac{i\pi}2)^n\}_{n>N}$.

\paragraph{Why $z=\frac12$ is special.} For $h(s)=\psi^{(n)}(\frac12+\frac{is}\pi)$ the two half-period shifts in $W$ differ by a pure pole,
\begin{equation}
h\big(s-\tfrac{i\pi}2\big)-h\big(s+\tfrac{i\pi}2\big)=\psi^{(n)}\big(1+\tfrac{is}\pi\big)-\psi^{(n)}\big(\tfrac{is}\pi\big)=(-1)^n\,n!\,\Big(\frac{\pi}{is}\Big)^{n+1}.
\end{equation}
Consequently,
\begin{equation}
W^{-1}hW=\psi^{(n)}\big(1+\tfrac{is}\pi\big)+\frac1{2i}\,W^{-1}\,r\,T_-,\qquad T_\pm=\e^{\pm\frac{i\pi}2\partial_s},
\end{equation}
with $r$ an explicit rational function. The first term, multiplication by a power series, is lower-triangular Toeplitz; this is the mechanism behind property~(i). The second term carries the non-Toeplitz upper part. For a generic argument $z$ the difference of the half-period shifts is not a pure pole. This is consistent with the observation that the $\Psi_n$ statistics sit on an exact plateau, while $\Phi(z)$ of \eqref{eq:Phicov} below, at generic $z$, approaches its limit only as $1/N$.

\paragraph{The pole decomposition, and where it stops.} Let $M_F$ denote the operator of multiplication by a function $F(s)$ on power series in $s$. The shift operators $T_\pm=\e^{\pm\frac{i\pi}2\partial_s}$, with $W=(T_+-T_-)/(2i)$, satisfy
\begin{equation}
T_\pm\,M_F=M_{F(s\pm i\pi/2)}\,T_\pm .
\end{equation}
For any statistic $F(s)$ whose half-shift $F(s-\frac{i\pi}2)$ is regular at $s=0$, this gives
\begin{equation}
W\,M_{F(s-i\pi/2)}=M_F\,W-\frac1{2i}\,M_{\Delta F}\,T_-,\qquad \Delta F(s)=F(s-i\pi)-F(s),
\end{equation}
and therefore, multiplying by $W^{-1}$ from the left,
\begin{equation}
\mathcal G_F=W^{-1}M_FW=M_{F(s-i\pi/2)}+\frac1{2i}\,W^{-1}M_{\Delta F}\,T_- ,
\label{eq:poledecomp}
\end{equation}
and analogously with $T_+$ for the reflected half of a real statistic. For $\psi^{(n)}$ this gives
\begin{equation}
\mathcal G=\tfrac12\big[M_{\psi^{(n)}(1+is/\pi)}+M_{\psi^{(n)}(1-is/\pi)}\big]+\tfrac1{4i}\,W^{-1}\big(M_rT_--M_{\tilde r}T_+\big),\qquad r,\tilde r=(-1)^nn!\big(\tfrac12\pm\tfrac{is}\pi\big)^{-n-1}.
\end{equation}
Built from this formula on power series in $s$, the matrix reproduces every entry of the numerically constructed $\psi^{(2)}$ matrix that we checked, Toeplitz and non-Toeplitz alike. The first term is the lower Toeplitz part; the second generates the upper part.

The obstruction to completing the even--even proof is now precise. The naive sum \eqref{eq:covGG} diverges for two polygammas, because the upper entries grow factorially in $j$. The covariance must instead be taken in its finite form,
\begin{equation}
\Cov_0(X_f,X_g)=\sum_{i<N}\big(\mathcal G_{fg}\big)_{ii}-\sum_{i,k<N}(\mathcal G_f)_{ik}(\mathcal G_g)_{ki},
\end{equation}
which requires the matrix of the \emph{product} statistic $fg$. For a product of two polygammas, \eqref{eq:poledecomp} does not apply directly: the two reflected halves produce poles at $s=0$ in \emph{both} half-shifts, so neither $F(s\mp\frac{i\pi}2)$ is regular. A regularized version of the decomposition, which separates the principal parts at $s=0$ and tracks their action on the finite block, remains to be constructed. The structure above suggests that the even--even covariance $H(a+b)$ arises entirely from these principal parts, i.e., from the pure-pole half-shift identity specific to $z=\frac12$.

\paragraph{Generating-function form of the target.} The Hankel structure \eqref{eq:hankel} is equivalent to a compact statement. For the statistic $\Phi(z)=\sum_i{\rm Re}\,\psi(z+iu_i)$, whose $n$-th derivative at $z=\frac12$ is $\Psi_n$,
\begin{equation}
\Cov_0\big(\Phi(z_1),\Phi(z_2)\big)\xrightarrow{N\to\infty}\tfrac12\,\psi'(z_1+z_2),
\label{eq:Phicov}
\end{equation}
since $\frac12\psi^{(a+b+1)}(1)=H(a+b)$. Numerically, at generic points ($z_1+z_2=1.2$, $2$, $4$), the covariance approaches \eqref{eq:Phicov} with $O(1/N)$ corrections ($N=6$, $10$, $14$). At $z_1+z_2=1$ the corrections are exactly $-\psi'(N+1)$, which the recoil cancels. Proving \eqref{eq:Phicov} in a neighbourhood of $z_1=z_2=\frac12$ would establish \eqref{eq:hankel} for all indices at once.

\paragraph{Status.} The polygamma sector thus reduces to two concrete statements: property~(i), which should follow from the generating function \eqref{eq:genfun} applied in the dual index, and a resummation identity for the even--even pairs. With \eqref{eq:qdual} and \eqref{eq:Gelem}, all matrix elements are explicit integrals, so both are finite computations with explicit generating functions. Until they are carried out, \eqref{eq:hankel} for even--even pairs, including $\Var_0(E)$ with the recoil, has been verified numerically but not proven.

\section{Perturbative checks}
\label{sec:checks}

In this appendix we summarize the perturbative evidence behind the construction of Sects.~\ref{sec:dressing}--\ref{sec:exact}. We found the exact solution of Sect.~\ref{sec:crosscoupling} by letting perturbative data choose, and the perturbative checks constrain the construction independently of the proof of App.~\ref{app:exactproofs}; they also show which ingredients each order probes. We obtained all entries in exact arithmetic, with $\pi^2$ and the odd zeta values as independent variables, from the Gaussian representation of Sects.~\ref{sec:born} and \ref{sec:dressing}. We used the hole energy \eqref{eq:epsBES} through $\varepsilon_8$, the cusp anomalous dimension through $g^{18}$ (App.~\ref{app:data}), and charges $K_j$ with $j\le9$.

\subsection{The variance of a channel: $c_{20}$}

We begin with the coefficient
\begin{equation}
c_{20}=\tfrac18\Var_{T_0}(Q)
\end{equation}
of the master formulas \eqref{eq:cumulants}, i.e., the variance of the recoil-dressed energy of a single channel. It is dominated by single-channel physics. With the hole tilt \eqref{eq:holetilt} and the weight \eqref{eq:wfactor}, the prediction agrees with $c_{20}^{\rm oct}$ of \eqref{eq:targets} at every order through $g^{16}$ (eight loops), in every zeta structure:
\begin{itemize}
\item at five loops, the structures $\pi^8$ and $\pi^2\zeta_3^2$ are predicted with no free parameter;
\item at six loops, the $\pi^4\zeta_3^2$ structure fixes the tilt $c=2$. The term $\frac12\mathbb L_{44}K_4^2=16K_4^2$ then cancels a $\zeta_5^2$ mismatch automatically, and the other structures are predicted;
\item at seven and eight loops, all structures are predicted.
\end{itemize}

\subsection{The double logarithm: $c_{11}$}

Before the exact coupling \eqref{eq:Mexact} was found, we matched $c_{11}$ through nine loops with a residual coupling $\mathbb M'$ that was diagonal at leading order, $\mathbb M'_{jj}=2j$, with corrections in the even--even block fitted order by order. The structure of the matching is instructive:
\begin{center}
\begin{tabular}{p{1.1cm}p{5.2cm}p{7.6cm}}
\toprule
loops & what is tested & outcome\\
\midrule
3--4 & energy coupling, $\mathbb M'_{22}=4$ & automatic; the four-loop $\zeta_3^2$ cancels the odd--even mixing\\
5 & $\mathbb M'_{22}=4$, $\mathbb M'_{33}=6$, Bessel corrections & automatic ($\zeta_3\zeta_5$ requires the $g^4$ Bessel term)\\
6 & $\mathbb M'_{22}$ at $O(g^4)$ & fixes $\mathbb M'_{22}=4-12\K_{22}$; $\zeta_5^2$ automatic\\
7 & eight weight-12 structures & five automatic; $\mathbb M'_{22}$ at $O(g^6)$; one residual $\pi^4\zeta_3\zeta_5$, absorbed by $\mathbb M'_{24}$ in the diagonal fit and by the odd--even entries of \eqref{eq:Mexact}\\
8 & twelve weight-14 structures & four automatic, several natural values (e.g., $\mathbb M'_{66}=12$)\\
9 & & pattern-less fitted even--even couplings\\
\bottomrule
\end{tabular}
\end{center}
With the odd--even couplings set to zero, the fitted even--even couplings at $O(g^4)$, in units of $\K_{22}$, were
\begin{equation}
\mathbb M'_{22}-4=-12,\qquad \mathbb M'_{24}=-8,\qquad \mathbb M'_{26}=-28,\qquad \mathbb M'_{28}=-336,\qquad \mathbb M'_{46}=-40,
\end{equation}
with no visible pattern. The exact coupling \eqref{eq:Mexact} explains why: it has \emph{non-zero odd--even entries}, e.g., $\mathbb M'_{23}=-48\zeta_5g^5+\dots$, which the fits had excluded. Through nine loops the octagon cannot distinguish the two parametrizations, but only \eqref{eq:Mexact} has a closed form, and it is exact.

\subsection{A seven-loop example}

To illustrate what ``automatic'' means, consider the structures $\pi^2\zeta_3\zeta_7$ and $\zeta_3\zeta_9$ at $g^{14}$. They test the four-loop hole energy $E_4=\sum_i\varepsilon_4(u_i)$, whose contribution alone is
\begin{equation}
8\zeta_3\,\Cov_0(E_4,\Psi_1)=\tfrac{448}{15}\pi^4\zeta_3\zeta_5-\tfrac{1952}{945}\pi^6\zeta_3^2+320\pi^2\zeta_3\zeta_7+4480\zeta_3\zeta_9 .
\end{equation}
The $\zeta_7$ and $\zeta_9$ parts must be, and are, cancelled by the Bessel tails of the charges and by the seven-loop cusp anomalous dimension.

\section{Perturbative data}
\label{app:data}

In this appendix we collect the perturbative data used in the main text: the single logarithms entering Sect.~\ref{sec:single}, the expansions of $\Gc$, $\Gv$ and $c_{11}^{\rm oct}$ used in the checks of App.~\ref{sec:checks}, and the channel covariances used in Sect.~\ref{sec:threeloop}.

\paragraph{Single logarithms.} The single-log analysis of Sect.~\ref{sec:single} uses the following three-loop data, in the normalization of \eqref{eq:cij}, with
\begin{equation}
\tfrac12\Gv=-12\zeta_3g^4+\big(\tfrac83\pi^2\zeta_3+80\zeta_5\big)g^6+O(g^8)
\end{equation}
from \eqref{eq:Gvexp}. For the heavy--light correlator $\{0,0,K_1-2,K_2-2,0,0\}$, with two heavy bridges in the $s$ channel and a light $t$ channel \cite{Korchemsky:notes,Chicherin:2015edu},
\begin{equation}
c_{10}^{\rm HL}=0\cdot g^4+\tfrac83\pi^2\zeta_3\,g^6+O(g^8),\qquad c_{01}^{\rm HL}=\tfrac12\Gv+O(g^8).
\end{equation}
For the correlators of \cite{Belitsky:2026flux}, Eqs.~(3.17) and (3.19) there,
\begin{align}
c_{10}^{[2,2]}&=-12\zeta_3g^4+\big(\tfrac{16}3\pi^2\zeta_3+80\zeta_5\big)g^6+O(g^8),\nonumber\\
c_{10}^{[K>3,2]}&=-6\zeta_3g^4+\big(4\pi^2\zeta_3+40\zeta_5\big)g^6+O(g^8).
\end{align}

\paragraph{Cusp anomalous dimension.} From the first row of the resolvent, Eq.~\eqref{eq:Rrow},
\begin{align}
\Gc={}&4g^2-\tfrac{4\pi^2}3g^4+\tfrac{44\pi^4}{45}g^6-\big(\tfrac{292\pi^6}{315}+32\zeta_3^2\big)g^8+\big(\tfrac{14192\pi^8}{14175}+\tfrac{64}3\pi^2\zeta_3^2+640\zeta_3\zeta_5\big)g^{10}\nonumber\\
&-\big(\tfrac{547532\pi^{10}}{467775}+\tfrac{256}{15}\pi^4\zeta_3^2+\tfrac{1280}3\pi^2\zeta_3\zeta_5+3264\zeta_5^2+6720\zeta_3\zeta_7\big)g^{12}\nonumber\\
&+\big(\tfrac{61440712\pi^{12}}{42567525}+\tfrac{3008}{189}\pi^6\zeta_3^2+256\zeta_3^4+\tfrac{5248}{15}\pi^4\zeta_3\zeta_5+2176\pi^2\zeta_5^2+4480\pi^2\zeta_3\zeta_7\nonumber\\
&\qquad+69888\zeta_5\zeta_7+75264\zeta_3\zeta_9\big)g^{14}+\dots
\end{align}
The $g^{14}$ and $g^{16}$ terms agree with an independent evaluation.

\paragraph{Virtual anomalous dimension.} From \eqref{eq:GvSol},
\begin{align}
\Gv={}&-24\zeta_3g^4+\big(\tfrac{16}3\pi^2\zeta_3+160\zeta_5\big)g^6-\big(\tfrac{56}{15}\pi^4\zeta_3+\tfrac{80}3\pi^2\zeta_5+1400\zeta_7\big)g^8\nonumber\\
&+\big(14128\zeta_9+\tfrac{560}3\pi^2\zeta_7+\tfrac{832}{45}\pi^4\zeta_5+\tfrac{128}{35}\pi^6\zeta_3+192\zeta_3^3\big)g^{10}+\dots
\end{align}

\paragraph{Octagon double logarithm.} From \eqref{eq:targets},
\begin{align}
c_{11}^{\rm oct}={}&-2g^2+\tfrac{2\pi^2}3g^4-\tfrac{32\pi^4}{45}g^6+\tfrac{272\pi^6}{315}g^8-\tfrac{15872\pi^8}{14175}g^{10}+\tfrac{707584\pi^{10}}{467775}g^{12}\nonumber\\
&-\tfrac{89473024\pi^{12}}{42567525}g^{14}+\tfrac{1903757312\pi^{14}}{638512875}g^{16}-\tfrac{419730685952\pi^{16}}{97692469875}g^{18}+\dots
\end{align}

\paragraph{Channel covariances.} For a channel with two heavy bridges, in the dressed ensemble without the tilt (used in Sect.~\ref{sec:threeloop}),
\begin{align}
\Var(Q)&=\tfrac{8\pi^2}3g^4-\tfrac{128}{45}\pi^4g^6+\tfrac{2984}{945}\pi^6g^8+\dots,\nonumber\\
\Cov(Q,K_2)&=-4\zeta_3g^4+\big(\tfrac43\pi^2\zeta_3+40\zeta_5\big)g^6-\big(\tfrac{56}{45}\pi^4\zeta_3+\tfrac{40}3\pi^2\zeta_5+420\zeta_7\big)g^8+\dots,\\
\Cov(Q,K_3)&=-\tfrac2{45}\pi^4g^5+\dots,\qquad\Cov(Q,K_4)=-4\zeta_5g^6+\dots,\nonumber\\
\Cov(Q,K_5)&=-\tfrac4{945}\pi^6g^7+\dots\nonumber
\end{align}

\section{Numerical methods and verification}
\label{app:numerics}

In this appendix we summarize the numerical methods behind the statements of Sects.~\ref{sec:born}--\ref{sec:exact} and of Apps.~\ref{app:bornproofs}, \ref{sec:numconf} and \ref{sec:polygamma}, and the checks we performed.
\begin{itemize}
\item \textbf{Moments.} We computed the moments
\begin{equation}
\int_{-1}^1d\tau\,\tau^i\,a^j\,f(\tau),\qquad a={\rm artanh}\,\tau,
\end{equation}
with composite Gauss--Legendre quadrature (panels of degree $2^6$ on $[0,18]$ in $u$) at 36--60 digits, for $i<38$ and $j<16$. Born cumulants 
follow from \eqref{eq:detcov} and, for higher orders, from the series expansion of the logarithm of the determinant \eqref{eq:detgen}.
\item \textbf{Dressed cumulants.} We expanded the two-loop dressing in power sums and evaluated it as moments. We checked plateau values 
for $N$ up to 10--14, until they were $N$-independent to working precision.
\item \textbf{Exact arithmetic.} We implemented the Gaussian representation in exact rational arithmetic, with $\pi^2$ and $\zeta_{2k+1}$ as 
independent variables, through $g^{18}$. We identified numerical constants with the PSLQ algorithm \cite{Ferguson:1999pslq}, using 
weight-restricted bases.
\item \textbf{Finite coupling.} We computed the Gram matrix $\mathbb I_{ij}(g)$ by direct quadrature at 50--60 digits. We checked the identities 
\eqref{eq:twoidentities} at $g=0.1$, $0.3$, $0.5$ with truncations $J=12$--18, and for random real symmetric matrices in place of $\mathbb I$.
\end{itemize}
\paragraph{Verification scripts.} The main numerical and symbolic statements of the paper can be reproduced with the self-contained Python scripts 
of the archive \texttt{octagon\_verification.zip}, which accompanies the arXiv submission. Each script prints the computed quantities next to the values 
quoted in the text, so that the statements can be audited independently. They require only \texttt{mpmath} and \texttt{sympy}:
\begin{itemize}
\item \texttt{check\_series.py}: the weak-coupling series of $\Gc$, $\Go$ and $\Gv$ built from the flux-tube kernel, the octagon constant, the 
Reggeization condition \eqref{eq:reggecondition}, the cross-channel determinants and the three-loop hard functions of Sect.~\ref{sec:constant};
\item \texttt{check\_two\_loop\_budget.py}: the fluctuation budget \eqref{eq:budget} and the two-loop table of Sect.~\ref{sec:budget};
\item \texttt{check\_born\_ensemble.py}: the statements of Sect.~\ref{sec:born} and App.~\ref{app:bornproofs};
\item \texttt{check\_polygamma\_sector.py}: the dual polynomials and the multiplication matrices of App.~\ref{sec:polygamma};
\item \texttt{check\_mode\_identities.py}: the exact solution of Sect.~\ref{sec:crosscoupling} and the identities of Apps.~\ref{app:exactproofs} 
and \ref{sec:numconf}, at finite coupling and for random symmetric matrices;
\item \texttt{check\_w\_vs\_smatrix.py}: the relation \eqref{eq:wvsG} between the cross-channel weight and the mirror S-matrix.
\end{itemize}


\begin{thebibliography}{100}

\bibitem{Basso:2015zoa}
B.~Basso, S.~Komatsu and P.~Vieira, \emph{{Structure Constants and Integrable
  Bootstrap in Planar N=4 SYM Theory}},
  \href{https://arxiv.org/abs/1505.06745}{{\tt 1505.06745}}.

\bibitem{Fleury:2016ykk}
T.~Fleury and S.~Komatsu, \emph{{Hexagonalization of Correlation Functions}},
  \href{http://dx.doi.org/10.1007/JHEP01(2017)130}{\emph{JHEP} {\bf 01} (2017)
  130}, [\href{https://arxiv.org/abs/1611.05577}{{\tt 1611.05577}}].

\bibitem{Eden:2016xvg}
B.~Eden and A.~Sfondrini, \emph{{Tessellating cushions: four-point functions in
  N=4 SYM}}, {\emph{JHEP} {\bf 10} (2017) 098},
  [\href{https://arxiv.org/abs/1611.05436}{{\tt 1611.05436}}].

\bibitem{Coronado:2018ypq}
F.~Coronado, \emph{{Perturbative four-point functions in planar $ \mathcal{N}=4
  $ SYM from hexagonalization}},
  \href{http://dx.doi.org/10.1007/JHEP01(2019)056}{\emph{JHEP} {\bf 01} (2019)
  056}, [\href{https://arxiv.org/abs/1811.00467}{{\tt 1811.00467}}].

\bibitem{Coronado:2018cxj}
F.~Coronado, \emph{{Bootstrapping the Simplest Correlator in Planar $\mathcal N
  = 4$ Supersymmetric Yang-Mills Theory to All Loops}},
  \href{http://dx.doi.org/10.1103/PhysRevLett.124.171601}{\emph{Phys. Rev.
  Lett.} {\bf 124} (2020) 171601},
  [\href{https://arxiv.org/abs/1811.03282}{{\tt 1811.03282}}].

\bibitem{Kostov:2019auq}
I.~Kostov, V.~B. Petkova and D.~Serban, \emph{{Determinant formula for the
  octagon form factor in N=4 SYM}}, {\emph{Phys. Rev. Lett.} {\bf 122} (2019)
  231601}, [\href{https://arxiv.org/abs/1903.05038}{{\tt 1903.05038}}].

\bibitem{Belitsky:2019fan}
A.~V. Belitsky and G.~P. Korchemsky, \emph{{Exact null octagon}},
  \href{http://dx.doi.org/10.1007/JHEP05(2020)070}{\emph{JHEP} {\bf 05} (2020)
  070}, [\href{https://arxiv.org/abs/1907.13131}{{\tt 1907.13131}}].

\bibitem{Belitsky:2020oct}
A.~V. Belitsky and G.~P. Korchemsky, \emph{{Octagon at finite coupling}},
  {\emph{JHEP} {\bf 07} (2020) 219},
  [\href{https://arxiv.org/abs/2003.01121}{{\tt 2003.01121}}].

\bibitem{Belitsky:2020szego}
A.~V. Belitsky and G.~P. Korchemsky, \emph{{Crossing bridges with strong
  Szeg\H{o} limit theorem}}, {\emph{JHEP} {\bf 04} (2021) 257},
  [\href{https://arxiv.org/abs/2006.01831}{{\tt 2006.01831}}].

\bibitem{Belitsky:2020qzm}
A.~V. Belitsky, \emph{{Null octagon from Deift-Zhou steepest descent}},
  \href{http://dx.doi.org/10.1016/j.nuclphysb.2022.115844}{\emph{Nucl. Phys. B}
  {\bf 980} (2022) 115844}, [\href{https://arxiv.org/abs/2012.10446}{{\tt
  2012.10446}}].

\bibitem{Caron-Huot:2021usw}
S.~Caron-Huot and F.~Coronado, \emph{{Ten dimensional symmetry of $ \mathcal{N}
  $ = 4 SYM correlators}},
  \href{http://dx.doi.org/10.1007/JHEP03(2022)151}{\emph{JHEP} {\bf 03} (2022)
  151}, [\href{https://arxiv.org/abs/2106.03892}{{\tt 2106.03892}}].

\bibitem{Bork:2022vat}
L.~V. Bork, N.~B. Muzhichkov and E.~S. Sozinov, \emph{{Infrared properties of
  five-point massive amplitudes in $ \mathcal{N} $ = 4 SYM on the Coulomb
  branch}}, \href{http://dx.doi.org/10.1007/JHEP08(2022)173}{\emph{JHEP} {\bf
  08} (2022) 173}, [\href{https://arxiv.org/abs/2201.08762}{{\tt 2201.08762}}].

\bibitem{Belitsky:2022itf}
A.~V. Belitsky, L.~V. Bork, A.~F. Pikelner and V.~A. Smirnov, \emph{{Exact Off
  Shell Sudakov Form Factor in N=4 Supersymmetric Yang-Mills Theory}},
  \href{http://dx.doi.org/10.1103/PhysRevLett.130.091605}{\emph{Phys. Rev.
  Lett.} {\bf 130} (2023) 091605},
  [\href{https://arxiv.org/abs/2209.09263}{{\tt 2209.09263}}].

\bibitem{Belitsky:2023ssv}
A.~V. Belitsky, L.~V. Bork and V.~A. Smirnov, \emph{{Off-shell form factor in $
  \mathcal{N} $=4 sYM at three loops}},
  \href{http://dx.doi.org/10.1007/JHEP11(2023)111}{\emph{JHEP} {\bf 11} (2023)
  111}, [\href{https://arxiv.org/abs/2306.16859}{{\tt 2306.16859}}].

\bibitem{Belitsky:2024agy}
A.~V. Belitsky, L.~V. Bork, J.~M. Grumski-Flores and V.~A. Smirnov,
  \emph{{Three-leg form factor on Coulomb branch}},
  \href{http://dx.doi.org/10.1007/JHEP11(2024)169}{\emph{JHEP} {\bf 11} (2024)
  169}, [\href{https://arxiv.org/abs/2402.18475}{{\tt 2402.18475}}].

\bibitem{Belitsky:2024dcf}
A.~V. Belitsky and L.~V. Bork, \emph{{Off-shell minimal form factors}},
  \href{http://dx.doi.org/10.1007/JHEP07(2025)231}{\emph{JHEP} {\bf 07} (2025)
  231}, [\href{https://arxiv.org/abs/2411.16941}{{\tt 2411.16941}}].

\bibitem{Belitsky:2025bgb}
A.~V. Belitsky, L.~V. Bork, R.~N. Lee, A.~I. Onishchenko and V.~A. Smirnov,
  \emph{{Five W-boson amplitude is equal to near-null decagon}},
  \href{http://dx.doi.org/10.1103/5sf8-fhmt}{\emph{Phys. Rev. D} {\bf 113}
  (2026) 086003}, [\href{https://arxiv.org/abs/2510.16471}{{\tt 2510.16471}}].

\bibitem{Alday:2026cpk}
L.~F. Alday, E.~Armanini, A.~V. Belitsky, K.~H{\"a}ring and A.~Zhiboedov,
  \emph{{Walking Sudakov: From Cusp to Octagon}},
  \href{https://arxiv.org/abs/2605.16034}{{\tt 2605.16034}}.

\bibitem{Belitsky:2026five}
A.~V. Belitsky, L.~V. Bork, R.~N. Lee, A.~I. Onishchenko and V.~A. Smirnov,
  \emph{{Five legs @ three loops}},
  \href{https://arxiv.org/abs/2605.17056}{{\tt 2605.17056}}.

\bibitem{Calisto:2026def}
F.~Calisto, S.~Hegde, M.~Lagares and E.~Mazzucchelli, \emph{{Deformed
  Amplituhedra and Interpolating Anomalous Dimensions on the Coulomb Branch}},
  \href{https://arxiv.org/abs/2610.39052}{{\tt 2610.39052}}.

\bibitem{Bargheer:2025tcw}
T.~Bargheer, A.~Bekov, C.~Bercini and F.~Coronado, \emph{{Higher-Point
  Correlators in N=4 SYM: Ten-Dimensional Null Polygons}},
  \href{https://arxiv.org/abs/2512.19780}{{\tt 2512.19780}}.

\bibitem{Basso:2020xts}
B.~Basso, L.~J. Dixon and G.~Papathanasiou, \emph{{Origin of the Six-Gluon
  Amplitude in Planar $N=4$ Supersymmetric Yang-Mills Theory}},
  \href{http://dx.doi.org/10.1103/PhysRevLett.124.161603}{\emph{Phys. Rev.
  Lett.} {\bf 124} (2020) 161603},
  [\href{https://arxiv.org/abs/2001.05460}{{\tt 2001.05460}}].

\bibitem{Basso:2026null}
B.~Basso, T.~Fleury, E.~Kalu{\c{c}} and D.~Serban, \emph{{Null limit of
  large-charge correlators in planar $\mathcal{N}=4$ Super-Yang-Mills theory}},
   \href{https://arxiv.org/abs/2606.24018}{{\tt 2606.24018}}.

\bibitem{Gubser:2002tv}
S.~S. Gubser, I.~R. Klebanov and A.~M. Polyakov, \emph{{A Semiclassical limit
  of the gauge / string correspondence}}, {\emph{Nucl. Phys. B} {\bf 636}
  (2002) 99--114}, [\href{https://arxiv.org/abs/hep-th/0204051}{{\tt
  hep-th/0204051}}].

\bibitem{Braun:1999te}
V.~M. Braun, S.~E. Derkachov, G.~P. Korchemsky and A.~N. Manashov,
  \emph{{Baryon distribution amplitudes in QCD}},
  \href{http://dx.doi.org/10.1016/S0550-3213(99)00265-5}{\emph{Nucl. Phys. B}
  {\bf 553} (1999) 355--426}, [\href{https://arxiv.org/abs/hep-ph/9902375}{{\tt
  hep-ph/9902375}}].

\bibitem{Belitsky:1999ru}
A.~V. Belitsky, \emph{{Renormalization of twist-three operators and integrable
  lattice models}}, {\emph{Nucl. Phys. B} {\bf 574} (2000) 407--447},
  [\href{https://arxiv.org/abs/hep-ph/9907420}{{\tt hep-ph/9907420}}].

\bibitem{Belitsky:2026flux}
A.~V. Belitsky, \emph{{Flux tube and crossing}},
  \href{https://arxiv.org/abs/2611.39128}{{\tt 2611.39128}}.

\bibitem{Derkachov:2001yn}
S.~E. Derkachov, G.~P. Korchemsky and A.~N. Manashov, \emph{{Noncompact
  Heisenberg spin magnets from high-energy QCD: 1. Baxter Q-operator and
  separation of variables}}, {\emph{Nucl. Phys. B} {\bf 617} (2001) 375--440},
  [\href{https://arxiv.org/abs/hep-th/0107193}{{\tt hep-th/0107193}}].

\bibitem{Belitsky:2011nn}
A.~V. Belitsky, \emph{{OPE for null Wilson loops and open spin chains}},
  \href{http://dx.doi.org/10.1016/j.physletb.2012.02.027}{\emph{Phys. Lett. B}
  {\bf 709} (2012) 280--284}, [\href{https://arxiv.org/abs/1110.1063}{{\tt
  1110.1063}}].

\bibitem{Belitsky:2014rba}
A.~V. Belitsky, S.~E. Derkachov and A.~N. Manashov, \emph{{Quantum mechanics of
  null polygonal Wilson loops}}, {\emph{Nucl. Phys. B} {\bf 882} (2014)
  303--351}, [\href{https://arxiv.org/abs/1401.7307}{{\tt 1401.7307}}].

\bibitem{Chicherin:2015edu}
D.~Chicherin, J.~Drummond, P.~Heslop and E.~Sokatchev, \emph{{All three-loop
  four-point correlators of half-BPS operators in planar $\mathcal{N}=4$ SYM}},
  {\emph{JHEP} {\bf 08} (2016) 053},
  [\href{https://arxiv.org/abs/1512.02926}{{\tt 1512.02926}}].

\bibitem{Eden:2000bk}
B.~Eden, A.~C. Petkou, C.~Schubert and E.~Sokatchev, \emph{{Partial
  non-renormalisation of the stress-tensor four-point function in N=4 SYM and
  AdS/CFT}}, {\emph{Nucl. Phys. B} {\bf 607} (2001) 191--212},
  [\href{https://arxiv.org/abs/hep-th/0009106}{{\tt hep-th/0009106}}].

\bibitem{Heslop:2002hp}
P.~J. Heslop and P.~S. Howe, \emph{{Four point functions in N=4 SYM}},
  {\emph{JHEP} {\bf 01} (2003) 043},
  [\href{https://arxiv.org/abs/hep-th/0211252}{{\tt hep-th/0211252}}].

\bibitem{Nirschl:2004pa}
M.~Nirschl and H.~Osborn, \emph{{Superconformal Ward identities and their
  solution}}, {\emph{Nucl. Phys. B} {\bf 711} (2005) 409--479},
  [\href{https://arxiv.org/abs/hep-th/0407060}{{\tt hep-th/0407060}}].

\bibitem{Usyukina:1993ch}
N.~I. Usyukina and A.~I. Davydychev, \emph{{Exact results for three and four
  point ladder diagrams with an arbitrary number of rungs}}, {\emph{Phys. Lett.
  B} {\bf 305} (1993) 136--143}.

\bibitem{Drummond:2013nda}
J.~Drummond, C.~Duhr, B.~Eden, P.~Heslop, J.~Pennington and V.~A. Smirnov,
  \emph{{Leading singularities and off-shell conformal integrals}},
  \href{http://dx.doi.org/10.1007/JHEP08(2013)133}{\emph{JHEP} {\bf 08} (2013)
  133}, [\href{https://arxiv.org/abs/1303.6909}{{\tt 1303.6909}}].

\bibitem{Beisert:2006ez}
N.~Beisert, B.~Eden and M.~Staudacher, \emph{{Transcendentality and Crossing}},
  {\emph{J. Stat. Mech.} {\bf 0701} (2007) P01021},
  [\href{https://arxiv.org/abs/hep-th/0610251}{{\tt hep-th/0610251}}].

\bibitem{Basso:2010in}
B.~Basso, \emph{{Exciting the GKP string at any coupling}}, {\emph{Nucl. Phys.
  B} {\bf 857} (2012) 254--334}, [\href{https://arxiv.org/abs/1010.5237}{{\tt
  1010.5237}}].

\bibitem{Alday:2010zy}
L.~F. Alday, B.~Eden, G.~P. Korchemsky, J.~Maldacena and E.~Sokatchev,
  \emph{{From correlation functions to Wilson loops}}, {\emph{JHEP} {\bf 09}
  (2011) 123}, [\href{https://arxiv.org/abs/1007.3243}{{\tt 1007.3243}}].

\bibitem{Alday:2013cwa}
L.~F. Alday and A.~Bissi, \emph{{Higher-spin correlators}}, {\emph{JHEP} {\bf
  10} (2013) 202}, [\href{https://arxiv.org/abs/1305.4604}{{\tt 1305.4604}}].

\bibitem{Andreief:1886}
C.~Andr{\'e}ief, \emph{{Note sur une relation entre les int{\'e}grales
  d{\'e}finies des produits des fonctions}}, {\emph{M{\'e}m. Soc. Sci. Phys.
  Nat. Bordeaux (3)} {\bf 2} (1886) 1--14}.

\bibitem{Forrester:2018}
P.~J. Forrester, \emph{{Meet Andr{\'e}ief, Bordeaux 1886, and Andreev, Kharkov
  1882--83}}, {\emph{Random Matrices Theory Appl.} {\bf 8} (2019) 1930001},
  [\href{https://arxiv.org/abs/1806.10411}{{\tt 1806.10411}}].

\bibitem{Szego:1952}
G.~Szeg{\H{o}}, \emph{{On certain Hermitian forms associated with the Fourier
  series of a positive function}}, {\emph{Comm. S{\'e}m. Math. Univ. Lund} {\bf
  Tome suppl{\'e}mentaire} (1952) 228--238}.

\bibitem{Soshnikov:2000}
A.~Soshnikov, \emph{{Central limit theorem for local linear statistics in
  classical compact groups and related combinatorial identities}}, {\emph{Ann.
  Probab.} {\bf 28} (2000) 1353--1370}.

\bibitem{Breuer:2013}
J.~Breuer and M.~Duits, \emph{{Central Limit Theorems for Biorthogonal
  Ensembles and Asymptotics of Recurrence Coefficients}}, {\emph{J. Amer. Math.
  Soc.} {\bf 30} (2017) 27--66}, [\href{https://arxiv.org/abs/1309.6224}{{\tt
  1309.6224}}].

\bibitem{Lambert:2015}
G.~Lambert, \emph{{Limit theorems for biorthogonal ensembles and related
  combinatorial identities}}, {\emph{Adv. Math.} {\bf 329} (2018) 590--648},
  [\href{https://arxiv.org/abs/1511.06121}{{\tt 1511.06121}}].

\bibitem{Freyhult:2009my}
L.~Freyhult and S.~Zieme, \emph{{The virtual scaling function of AdS/CFT}},
  {\emph{Phys. Rev. D} {\bf 79} (2009) 105009},
  [\href{https://arxiv.org/abs/0901.2749}{{\tt 0901.2749}}].

\bibitem{Fioravanti:2009xt}
D.~Fioravanti, P.~Grinza and M.~Rossi, \emph{{Beyond cusp anomalous dimension
  from integrability}}, {\emph{Phys. Lett. B} {\bf 675} (2009) 137--145},
  [\href{https://arxiv.org/abs/0901.3161}{{\tt 0901.3161}}].

\bibitem{Basso:2011rc}
B.~Basso and A.~V. Belitsky, \emph{{Luescher formula for GKP string}},
  {\emph{Nucl. Phys. B} {\bf 860} (2012) 1--86},
  [\href{https://arxiv.org/abs/1108.0999}{{\tt 1108.0999}}].

\bibitem{Basso:2013aha}
B.~Basso, A.~Sever and P.~Vieira, \emph{{Space-time S-matrix and Flux-tube
  S-matrix II. Extracting and Matching Data}}, {\emph{JHEP} {\bf 01} (2014)
  008}, [\href{https://arxiv.org/abs/1306.2058}{{\tt 1306.2058}}].

\bibitem{Belitsky:2014sla}
A.~V. Belitsky, \emph{{Nonsinglet pentagons and NMHV amplitudes}}, {\emph{Nucl.
  Phys. B} {\bf 896} (2015) 493--554},
  [\href{https://arxiv.org/abs/1407.2853}{{\tt 1407.2853}}].

\bibitem{Sherman:1950}
J.~Sherman and W.~J. Morrison, \emph{{Adjustment of an inverse matrix
  corresponding to a change in one element of a given matrix}}, {\emph{Ann.
  Math. Statist.} {\bf 21} (1950) 124--127}.

\bibitem{Korchemsky:notes}
G.~P. Korchemsky, \emph{{unpublished notes}},  2018.

\bibitem{Freyhult:2007pz}
L.~Freyhult, A.~Rej and M.~Staudacher, \emph{{A Generalized Scaling Function
  for AdS/CFT}}, {\emph{J. Stat. Mech.} {\bf 0807} (2008) P07015},
  [\href{https://arxiv.org/abs/0712.2743}{{\tt 0712.2743}}].

\bibitem{Belitsky:2026cb}
A.~V. Belitsky, \emph{{Coulomb branch at strong coupling}},
  \href{https://arxiv.org/abs/2612.02031}{{\tt 2612.02031}}.

\bibitem{Basso:2017jwq}
B.~Basso and L.~J. Dixon, \emph{{Gluing Ladder Feynman Diagrams into
  Fishnets}}, {\emph{Phys. Rev. Lett.} {\bf 119} (2017) 071601},
  [\href{https://arxiv.org/abs/1705.03545}{{\tt 1705.03545}}].

\bibitem{Jiang:2026boot}
X.~Jiang, \emph{{Notes on the bootstrap of four-point conformal integrals}},
  \href{https://arxiv.org/abs/2607.11645}{{\tt 2607.11645}}.

\bibitem{Woodbury:1950}
M.~A. Woodbury, \emph{{Inverting modified matrices}},  Memorandum Report~42,
  Princeton University, Statistical Research Group, 1950.

\bibitem{Zhang:2005schur}
F.~Zhang, ed., \emph{{The Schur Complement and Its Applications}}, vol.~4 of
  \emph{Numerical Methods and Algorithms}.
\newblock Springer, New York, 2005.

\bibitem{Ferguson:1999pslq}
H.~R.~P. Ferguson, D.~H. Bailey and S.~Arno, \emph{{Analysis of PSLQ, an
  integer relation finding algorithm}}, {\emph{Math. Comp.} {\bf 68} (1999)
  351--369}.

\end{thebibliography}
\end{document}